\documentclass[11pt]{article}
\usepackage[T1]{fontenc}
\usepackage[utf8]{inputenc}
\usepackage{lmodern,amsmath,amssymb,amsthm,mathtools,natbib}

\usepackage[margin=1in]{geometry}
\usepackage{setspace}
\usepackage[colorlinks=true,linkcolor=blue,citecolor=blue,urlcolor=blue]{hyperref}
\usepackage[nopatch=footnote]{microtype}
\hypersetup{pdftitle={Optimal Insurance with Persistent Private Information: Welfare and Finite-Horizon Approximation},pdfauthor={Ted Loch-Temzelides}}
\numberwithin{equation}{section}
\newtheorem{theorem}{Theorem}[section]
\newtheorem{proposition}[theorem]{Proposition}
\newtheorem{lemma}[theorem]{Lemma}
\newtheorem{corollary}[theorem]{Corollary}
\theoremstyle{plain}
\newtheorem{definition}[theorem]{Definition}
\theoremstyle{remark}

\newcommand{\E}{\mathbb E}
\newcommand{\PP}{\mathbb P}
\newcommand{\ind}{\mathbf 1}
\newcommand{\F}{\mathcal F}

\title{Optimal Insurance with Persistent Private Information:\\
Welfare and Finite-Horizon Approximation}
\author{Ted Loch-Temzelides\\ Rice University}
\date{November 2026}
\begin{document}
\maketitle

\vspace{1.9cm}

\begin{abstract}
\noindent We characterize optimal insurance in a continuous-time Atkeson--Lucas economy with persistent private tastes using a recursive representation of reporting incentives. With unrestricted reporting and any finite irreducible Markov taste process, we construct bounded, globally incentive-compatible contracts of finite duration that respect the resource constraint at a.e. date and approximate infinite-horizon optimal welfare. Any feasible, incentive-compatible continuation can be started at the horizon of any finite-horizon optimum. As the horizon grows, every feasible, incentive-compatible extension recovers the same optimal truthful allocation, consumption, and continuation utility in discounted norms. This implies substantial flexibility over long-run consumption. Even with resource exhaustion at a.e. date, individual consumption can converge a.s. to any common level between zero and the unit endowment. We demonstrate that, holding other primitives fixed, optimal welfare weakly increases with the switching speed $s$. The gain over autarky is $O(s)$ as $s\downarrow 0$. The loss relative to full information is $O(1/s)$ as $s\to\infty$, with a matching lower bound when the highest taste can change directly to every other. With binary tastes and only upward misreports, an implementation of the exact optimum exhibits asymptotic immiseration.
\end{abstract}

\vspace{1cm}

\begingroup\small
\noindent\textit{Keywords:} dynamic insurance, persistent private information,
global incentive compatibility, recursive contracts, finite-horizon approximation, recursive integral representation method.

\par\smallskip
\noindent\textit{JEL classification:} D82, D86, E21.

\noindent\textit{Use of Al tools.} We began using AI tools for this paper in October 2026, when we already had a complete first draft containing versions of the main theorems and their proofs. We then used OpenAl's ChatGPT and prompted the tool to improve on the estimates in our technical results. Most of the new results are in the technical Appendices. The claims proposed by AI needed substantial repeated revisions. We checked and revised the statements and proofs to include missing arguments and expanded explanations. We verified all formal results in the paper ourselves. In addition, we used AI to edit the text and to improve exposition. Refine.ink was used to check the paper for consistency and clarity. We take full responsibility for all remaining errors.
\par\endgroup

\newpage

\section{Introduction}
\label{sec:introduction}

Consider two economies with the same endowment and the same cross-sectional distribution of consumption needs at every date. They differ only in how long an individual's consumption need persists. A planner who observes needs attains the same welfare in both economies. When consumption needs are private, persistence affects the terms on which an agent will exchange future consumption for consumption today. How does persistence affect the value of insurance and what does a contract's approximately optimal lifetime welfare imply for consumption far in the future?

We study a continuous-time version of the insurance economy of \citet{AL}, with any finite irreducible Markov process for private tastes and reporting in either direction. Theorem~\ref{th:immval} shows that finite-horizon optimal contracts approximate optimal lifetime insurance whatever feasible, incentive-compatible continuation the planner starts at the horizon. Reports today can be disciplined by rewards arbitrarily far in the future. We construct bounded contracts of finite duration that preserve global reporting incentives, satisfy the resource constraint at a.e. date, and approach infinite-horizon optimal welfare. Starting a new contract at the horizon then preserves the earlier incentives because earlier reports have no effect on what the agent can obtain thereafter. As the horizon grows, every feasible, incentive-compatible extension converges to the same optimal truthful allocation in discounted norms, even when the continuation differs at every horizon.

How different can those continuations be? If each agent has a unit endowment and the planner exhausts the aggregate unit endowment at a.e. date, individual consumption can converge a.s. to \textit{any} prescribed common level between zero and one. These bounds are sharp. At one, every agent can consume the endowment from the horizon onward. At zero, consumption and continuation utility can both become permanently zero in finite time a.s. The interior levels combine a common allocation with additional consumption for a declining fraction of agents.

Holding the endowment, the distribution of tastes, and all other primitives fixed, optimal welfare weakly increases when all taste transition rates rise in the same proportion. This comparison holds for every pair of positive switching speeds (Proposition~\ref{prop:switching-monotonicity}). Compare two economies that differ only in the speed of taste changes, with every transition rate higher by the same proportion in the second economy. Measured in units of taste turnover, the taste process has the same law in both economies. Each such unit spans less calendar time in the second economy, so at their common discount rate less discounting occurs between any two dates on this time scale. Fix an allocation rule that is feasible and induces truthful reporting under slow switching. A planner facing fast switching can use this rule to design a contract based entirely on the agent’s own reports. At each date, the planner applies the rule to the reports since each of several starting dates and combines the resulting allocations in utility units. The weight assigned to each allocation declines with time since its start, exactly offsetting the lighter discounting under fast switching. Truthful reporting therefore remains optimal. The weights sum to at most one, so convexity of resource costs ensures feasibility. As the interval between starting dates shrinks, welfare approaches the value of the original rule under slow switching.

Our economy involves a continuum of ex ante identical agents. Each privately observes a taste coefficient that follows a stationary finite-state Markov chain. A common parameter scales the transition intensities while preserving the distribution of tastes at every date. For consumption $c\geq0$, flow utility is the taste coefficient times the utility index $c^{1/l}$, where $l>1$. When the units are clear, we refer to $c^{1/l}$ simply as the allocation. Promised utility is the conditional expected discounted utility the contract delivers under truthful reporting from the date in question onward. The planner maximizes expected lifetime utility subject to the aggregate endowment at each date.\footnote{In particular, how much lifetime utility to give each initial type is part of the allocation problem.} The planner commits to a contract based on reported histories, and agents can condition their reports on their entire private history and on private randomizations.

To characterize insurance under unrestricted reporting, we keep track of what each possible true type can obtain after the same reported history. The current report determines which type must receive its promised utility. For each other type, the contract must bound the payoff from all future reporting strategies. Our \textit{recursive integral representation method} (RIRM) builds on the continuation-utility equations in \citet{Zhang2009}. We integrate the bounds up to the first reported change. At a fixed resource price, Theorem~\ref{th:inner-cost-solution} identifies the least cost of implementation as the least Bellman fixed point above the resource cost bound. Lemma~\ref{lem:regular-report-comparison} extends the bound to all admissible strategies. Under truth-telling, the expected discounted future promise tends to zero, so the contract delivers the utility initially promised. Resource prices then connect this individual calculation to the allocation of the aggregate endowment. At given prices, the planner chooses both the initial utility vector and the least costly continuation after each initial report. A vector that is attractive as insurance can be expensive to deliver because each of its components also constrains what the other initial reports can offer. At the aggregate level, the planner's value is the infimum over price paths of the value of the endowment plus the individual objective. We show that, along every minimizing price sequence, the utility indices under truthful reporting converge in discounted $L^l$ to the planner's unique optimum.\footnote{This construction allows for the use of individual contracts whose aggregate consumption deviates from the endowment before taking the limit, with this discrepancy disappearing in the limit.}

History dependence of the contract permits a strict welfare gain over autarky at every positive switching speed. The size of the gain is $O(s)$ as the switching speed $s$ tends to zero, and optimal consumption approaches the individual endowment. As switching becomes rapid, an explicit contract gives a full-information welfare loss of $O(1/s)$. Given the same reports before the current date, a higher report gives more consumption now and lowers the growth rate of future allocations for as long as the agent maintains that report. Occasional imitation of the highest taste gives a matching lower bound if that taste can change directly to every other. The $O(1/s)$ bound is consistent with exact clearing and a range of long-run outcomes. In particular, Corollary~\ref{cor:fast-immiseration} gives explicit contracts under which consumption and continuation utility converge to zero exponentially a.s.\ or remain bounded away from zero at late dates.

A restriction on reporting has a further implication for the exact optimum. With two tastes, suppose that a low-need agent may report either low or high need,
whereas a high-need agent must report high need.\footnote{This can happen if a low-need report
requires evidence that only a low-need agent can provide. For
example, consider a home-care program that classifies a patient as needing assistance after medical treatment until the patient submits medical
clearance for independent living. A patient who has recovered can
submit the clearance or withhold it. A patient who still needs
assistance cannot obtain a valid clearance.} An implementation of the exact optimum then has consumption and continuation utility converging to zero a.s.\ (Theorem~\ref{th:immiseration}). As discussed in \citet[Section~6.3]{BKL2025}, financing consumption from each date's endowment can give the marginal cost of a promise positive drift. We track this marginal cost together with the saving from relaxing the low type's payoff bound after a high report. A combination of the two is a non-negative supermartingale. Local Mackey convergence of prices bounds remaining expenditure, and the low type's option to report high rules out a positive limit for marginal cost. With unrestricted reports, a low report must also control what a high type can obtain. The cancellation in the one-sided proof then ceases to follow from our continuation equations.

The paper proceeds as follows. After the related literature, Section \ref{sec:model} describes the economy. Sections \ref{sec:finite-optimality} and~\ref{sec:inner-solution} characterize optimal dynamic insurance. Section \ref{sec:general} compares welfare across switching speeds, and Section \ref{sec:immiseration} establishes the finite-horizon approximation of the optimum and its implications for long-run consumption. An exact result for the exact binary optimum under binary shocks and one-sided reporting is also provided. The Appendix contains the technical arguments and proofs.

\subsection{Related literature}
\label{sec:literature}

\citet{AL} studied how a planner allocates a sequence of endowments when idiosyncratic tastes are private. In their independent-shock economy, assigning different continuation utilities across reports provides the incentive to reveal current needs truthfully. The resulting variation in future consumption has distributional consequences even though agents are ex ante identical. We retain their continuum and the resource constraint at each date. The same reporting rules are available at every positive switching speed. Persistence changes the distribution of tastes, conditional on the current taste, and hence the returns to these rules and the incentive constraints that may bind.

\citet{Green} and \citet{SpearSrivastava} established the role of continuation utility as a state in dynamic incentive problems. \citet{Phelan1991} introduced a separate continuation constraint after a false report in a model with persistent private shocks. \citet{FP2000} developed this threat-keeping condition alongside truthful promise keeping in a recursive formulation of repeated agency. \citet{GTWerquin2016} develop a vector formulation of recursive contracts. In our continuous-time economy, an agent who misreported at entry can maintain that report for a time and then change it. Their bound must therefore cover both the utility from consumption during that interval and the continuation payoff they can obtain thereafter. \citet{Zhang2009} uses a single vector to tracks truthful promises and threat utilities. Along any reporting strategy, he integrates the true type’s equation, charges reductions to that type regardless of its report, and uses the successor’s continuation vector to value the transition. Here, the integral Bellman operator stops at the first truthful transition in the cost calculation. Iteration from the lower bound on resource cost selects its least fixed point above that bound. The same cost bound verifies delivery of promises without assuming bounded promised utilities, while Lemma~\ref{lem:regular-report-comparison} covers irregular reports.

\citet{Battaglini2005} studied long-term contracting by a monopolist with a consumer whose valuations follow a Markov process. The dependence of future terms on past information is likewise essential there. Our welfare question asks how much insurance a common endowment can finance over an entire population. \citet{Williams} and \citet{Kapicka2013} developed approaches to persistent private information based on how continuation utility responds to the private state. In the examples of \citet{Williams}, distortions vanish as the private state approaches independence. In our economy, Proposition~\ref{th:gen-lower} also bounds from below the loss that any globally incentive-compatible contract must incur at high switching speeds when the highest taste can change directly to every other taste. A first-order approach can reduce the size of a contracting problem when its conditions for global validity hold. \citet{BKS} put focus on two features of the verification of reporting incentives in the model of \citet{Williams}. First, an agent who must report an endowment no greater than its true level can understate it for a time and then resume truthful reporting. If each reported increment must also be no greater than the true increment, the gap created by an earlier understatement can only widen or remain constant. The second restriction therefore excludes a deviation permitted by the first. Second, under an infinite horizon, the verification argument must include the discounted continuation payoff that remains when the horizon of the calculation tends to infinity. Our RIRM accounts for both issues by bounding payoffs from successive report changes and controlling the discounted promise outstanding when the calculation stops.\citet{temzelides2001payments} and \citet{clayton_schaab_2025} applied dynamic optimal contracting to the study of payment systems and central banking. \citet{GTW2006} discuss how changes in the timing of consumption yield optimality conditions in a private-information economy. \citet{AS2006} studied how efficient history-dependent allocations can be implemented by taxes on wealth and labor income. \citet{Sannikov2008} used promised utility in a continuous-time model to characterize incentives in a hidden-action problem with observable output. \citet{CPT2018} developed a dynamic programming approach to principal--agent problems in continuous time. In our setting the observable history consists of the agent's own reports. The compensator of the true taste process enters the promise equations, and the option to change a report enters through the utility bounds at a common history. \citet{ITM} developed an integral transformation method for models that involve linear-in-state dynamics and linear state dependence of payoffs. In that context, intertemporal optimization reduces to a sequence of temporal problems. Our RIRM is applied recursively after changes in a report. The agent's true taste can change at a different time and keeping track of which coordinate realizes a reduction at such a change is essential for the sign of the integrated incentive inequality. In this recursion the state equations are linear in the continuation bounds, and the cost at the next report change depends on the vector delivered there. This dependence links choices across successive report histories. 

\citet{BKL2025} establish immiseration in probability with persistent
private endowments under regularity conditions, with a.s. convergence
in the binary case. An agent in their model can conceal part of an
endowment. Our Theorem~\ref{th:immiseration} treats two private tastes under the analogous one-sided reporting restriction, with consumption financed by the endowment at each date. We use the recursive Lagrangian approach of \citet{MM2019} to retain the multiplier on the low type's incentive constraint. Positive power utility also permits zero consumption, so the proof covers histories at which the truthful promise reaches zero.\citet{GH2020,GH2026} study how a principal can allocate an indivisible good when an agent's private value is persistent and money is unavailable. Future access to the good provides the incentive to reveal current value. In our economy the planner chooses the quantity delivered and must finance every such promise out of the date's endowment.

\section{The economy and the full-information benchmark}
\label{sec:model}

Time is continuous and the horizon is infinite. A continuum of ex ante identical agents consumes a single non-storable good with aggregate endowment equal to one at each date. An agent privately observes a stationary Markov chain $I$ on $E=\{1,\ldots,n\}$, $n\geq2$. Its generator is $G=sQ=(g_{ij})$, where $Q=(q_{ij})$ is irreducible and $s>0$ scales the transition rates. Let $\pi$ denote its invariant probability row vector. The individual chains are independent, and cross-sectional integrals equal expectations under their stationary law $\PP_s$. We use $\E$ to denote expectation under this law and $\E_i$ for expectation conditional on $I_0=i$.

Let $a=c^{1/l}$, with $l>1$, be the utility index associated with consumption $c\geq0$. Delivering $a$ requires $a^l$ units of the good and gives an agent in state $i$ flow utility $\theta_i a$, where the taste coefficients $\theta_i$ satisfy: $0<\theta_1<\cdots<\theta_n$, and $\pi\theta=1$. Agents and the planner discount at the common rate $r>0$. Let $\rho(t):=re^{-rt}$, $dm(t):=\rho(t)\,dt$, and $d\nu_s:=dm\,d\PP_s$. For fixed $s$ we will abbreviate $\PP_s$ and $\nu_s$ by $\PP$ and $\nu$, respectively.\footnote{Unless another measure is specified, $\|a\|_l=(\int |a|^l\,d\nu)^{1/l}$.}

A social planner commits to a non-negative measurable contract. At date $t$, let $h=(t,R_{[0,t)})$ be the history before the current report, and let $a_j^h$ be the utility index assigned if the agent reports $j$. Thus $a^R(t)=a_{R_t}^h$ along a report path $R$.\footnote{We will use superscripts for reported histories and subscripts for current reports. When the path is fixed, we may suppress it and use a time subscript.} Reports may depend on the entire private history and on independent private randomizations. A reporting strategy is an $E$-valued process that is progressively
measurable with respect to the completed, right-continuous filtration
generated by the agent's taste history and independent private randomization. Admissible strategies allow measurable choices of continuation strategies at stopping times. A reported history at a finite date $t$ is \emph{regular} if the
recorded reports form a right-continuous, piecewise constant path
with finitely many changes. All other reported histories are
\emph{irregular}. A reporting strategy $R$ is \emph{regular} if, conditional on each
initial type, almost every path $t\mapsto R_t$ is right-continuous and
piecewise constant, with only finitely many changes on every bounded
interval. On reported histories with these properties, the allocation
is jointly Borel measurable in the date and the reported history. Let $\omega$ denote a realization of the taste path and the agent's
independent private randomization, and let $\PP_i$ denote their joint
law conditional on $I_0=i$. For each initial type $i$ and every
admissible reporting strategy $R$, we require the allocation
$(t,\omega)\mapsto a^R(t,\omega)$ to be measurable with respect to
the completion of the product $\sigma$-algebra under $m\otimes\PP_i$. The same requirement applies from each fixed regular continuation history. Thus $J_i(a,R)$ is defined as a non-negative integral even when $R$ is irregular. Later, we will employ an implementation that assigns zero once the reported history is irregular. Lemma~\ref{lem:regular-report-comparison} verifies measurability of this version up to a product-null set, preserves its truthful allocation, and weakly lowers deviation payoffs. Appendix~\ref{app:inner} gives the Borel representation and concatenation of regular histories. Reports are unrestricted except where the binary upward-reporting constraint is explicitly imposed.

For an initial type $i$ and reporting strategy $R$, let:
\[
 J_i(a,R):=\E_i\int_0^\infty \theta_{I_t}a^R(t)\,dm(t),
 \ w_i(a):=J_i(a,I),\ and \ W(a):=\sum_i\pi_iw_i(a).
\]
Global incentive compatibility requires:
\begin{equation}\label{eq:ic}
 J_i(a,R)\leq w_i(a),\ \text{for every $i$ and every admissible $R$.}
\end{equation}
Let $a_t=a^I(t)$ be the allocation under truth-telling. The planner solves:
\begin{equation}\label{eq:planner}
 V_{s,l}=\sup_{a\geq0}\left\{W(a):
       a\text{ satisfies \eqref{eq:ic}},
       \E a_t^l\leq1\text{ for a.e. }t\right\}.
\end{equation}
The vector $w(a)=(w_i(a))_{i\in E}$ is determined by the corresponding allocation. Under autarky each agent consumes the unit endowment and ex ante welfare is one.

Under full information, the planner observes each agent's current taste
and allocates the unit endowment to maximize expected flow utility at
each date. Let $F$ denote full-information welfare, and $a_i^{\mathrm{FI}}$ be the optimal
utility index for an agent with taste $i$.
Applying H\"older's inequality with $q:=l/(l-1)$ gives the welfare bound
and identifies the allocation that attains it:
\begin{equation}\label{eq:gen-firstbest}
 F=\left(\sum_i\pi_i\theta_i^q\right)^{1/q},
 \ a_i^{\mathrm{FI}}=\left(\frac{\theta_i}{F}\right)^{1/(l-1)}.
\end{equation}
Since tastes are distinct and $\pi\theta=1$, strict convexity of
$x\mapsto x^q$ implies $F>1$. For utility indices $x,y\geq0$, the
difference between the resource cost at $x$ and its linear approximation
at $y$ is given by the \textit{Bregman divergence}:
$B_l(x,y):=x^l-y^l-ly^{l-1}(x-y)$. The next proposition uses this divergence to derive a lower bound on the welfare loss relative to full information.

\begin{proposition}\label{prop:gen-exist}
An optimum $a^*$ exists, is unique in $L^l(\nu_s)$, and satisfies $\E(a_t^*)^l=1$ for a.e. $t$. Every feasible $a$ satisfies:
\begin{equation}\label{eq:gen-bregman}
 F-W(a)\geq \frac Fl\,\E\int_0^\infty B_l(a_t,a_{I_t}^{\mathrm{FI}})\,dm(t),
\end{equation}
with equality at $a^*$.
\end{proposition}

\begin{proof}
Let $\mathcal C$ denote the $L^l(\nu)$ processes implemented along truthful histories by non-negative contracts satisfying \eqref{eq:ic}. Lemma~\ref{lem:fixed-cone} demonstrates that the subset satisfying the date-by-date resource constraints is weakly compact.
The linear functional $W$ is weakly continuous, so it attains
its maximum. The closure argument in Lemma~\ref{lem:fixed-cone} gives an implementation against
all reporting strategies, including singular report laws.

Let $a_t=a^I(t)$ be the truthful allocation under
a feasible contract. Suppose the set of dates with unused resources,
$S=\{t\geq 0:\E[a_t^l]<1\}$, has positive $m$-measure. Set
$z_t=1-(\E[a_t^l])^{1/l}$ for $t\in S$, and $z_t=0$ otherwise.
For every report history $R$, let $\widetilde a^R(t)=a^R(t)+z_t$.
Since $z_t$ is deterministic, every reporting strategy of an initial
type $i$ gains the same expected utility,
$\E_i\int_0^\infty \theta_{I_t}z_t\,dm(t)$. Thus, $\widetilde a$
preserves incentive compatibility. For each $t\in S$, Minkowski's inequality gives:
\[
 \bigl(\E[(a_t+z_t)^l]\bigr)^{1/l}
 \leq \bigl(\E[a_t^l]\bigr)^{1/l}+z_t=1.
\]
Hence, $\widetilde a$ is feasible. By stationarity and the normalization
$\E[\theta_{I_t}]=1$, the ex ante welfare gain is given by
$\int_S z_t\,dm(t)>0$. It follows that every optimum exhausts the
endowment at $m$-a.e. date.

If two optimal truthful
processes differed on a set of positive product measure, by strict convexity, their
average would have resource slack on a positive-measure set of
dates. The same potential improvement proves uniqueness.

Let $a_I^{\mathrm{FI}}$ denote the process $t\mapsto a_{I_t}^{\mathrm{FI}}$. Since $(a_i^{\mathrm{FI}})^{l-1}=\theta_i/F$ and $\|a_I^{\mathrm{FI}}\|_l^l=1$, we have:
\[
 \E\int B_l(a,a^{\mathrm{FI}})dm=\|a\|_l^l-1+\frac lF\{F-W(a)\}.
\]
Feasibility implies the weak inequality, and resource exhaustion gives
equality at the optimum.
\end{proof}

Expression~\eqref{eq:gen-bregman} converts a utility comparison into a bound on consumption distortions that will be useful in what follows. A feasible contract with welfare close to $F$ must be close to $a_I^{\mathrm{FI}}$. To turn a profitable deviation at full information into a quantitative
lower bound on the welfare loss, we must also control its payoff when
the truthful allocation changes. Lemma~\ref{lem:gen-imitation} supplies
that control for a deviation whose report law is absolutely continuous
with respect to the truthful law on each finite horizon.

\section{Resource prices and optimal insurance}
\label{sec:finite-optimality}

Following \citet{AL}, we assign a
price to the consumption good at each date and use these prices to
evaluate individual insurance contracts. A \emph{deterministic
resource-price path} is a non-negative Borel measurable function
$p:[0,\infty)\to[0,\infty)$. Its value $p(t)$ is a candidate
Lagrange multiplier on the date-$t$ resource constraint,
$\E[a_t^l]\leq 1$. Prices are expressed in welfare units relative to
the discount measure $dm(t)=re^{-rt}\,dt$. Thus, the planner values an
aggregate consumption stream $c(t)$ at
$\int_0^\infty p(t)c(t)\,dm(t)$. In the component-planning approach of \citet{AL}, a planner takes
intertemporal prices as given and minimizes the cost of delivering
a specified utility subject to incentive compatibility. We use prices
in the same way to compute the cost of delivering a vector of
utilities, one for each initial taste. Since consumption at date $t$ draws on
the same aggregate endowment, the price $p(t)$ is common
to all report histories. At these prices, our utilitarian
planner also chooses the initial utility vector.

Let $\mathcal C$ denote the set of truthful allocations implemented
by globally incentive-compatible contracts, as in the proof of
Proposition~\ref{prop:gen-exist}. Fix $0<\zeta<1/l$ and consider
bounded price paths satisfying $p(t)\geq\zeta$ for $m$-a.e. $t$. At a given price path $p$, the individual objective
$\mathcal J_p(a)$ is given by expected utility less the value of the
consumption assigned by the contract.\footnote{For every $a\in\mathcal C$, the original expenditure integral equals $\|p^{1/l}a\|_l^l$, regardless of the representatives of $a$ and $p$. Multiplication by $p^{1/l}$ is bounded and linear on $L^l(\nu)$, so weak lower semicontinuity of the norm makes expenditure weakly lower semicontinuous. Welfare $W$ is linear and weakly continuous. Thus the original individual payoff is itself weakly upper semicontinuous for every admissible price, and this representation preserves its value at every allocation.} Let $H(p)$ denote its
maximum over $\mathcal C$. The planner's dual objective $D(p)$
adds to this maximum the value of the unit endowment available at
each date. Thus,
\begin{align}
 \mathcal J_p(a)
   &= W(a)-\E\int_0^\infty p(t)a_t^l\,dm(t), \notag\\
 H(p)
   &= \sup_{a\in\mathcal C}\mathcal J_p(a), \ and \
 D(p)=\int_0^\infty p(t)\,dm(t)+H(p).
 \label{eq:fixed-dual}
\end{align}
For every feasible allocation, the value of aggregate consumption
is at most the value of the endowment. Hence $D(p)$ is an upper
bound on attainable welfare.
A price path in $L^\infty(m)$ is defined up to equality
$m$-a.e. We choose a bounded Borel measurable representative,
so that $p(t)$ is specified at every
date. Any two such representatives give the same discounted resource
cost for every contract.\footnote{The penalty associated with the price floor also preserves the planner's maximizer. As shown in Lemma~\ref{lem:fixed-regularization}, when $l\zeta<1$, a deterministic addition to the allocation strictly increases $W(a)-\zeta\|a\|_l^l$ if aggregate consumption falls short of the endowment on a set of positive $m$-measure. Thus, every maximizer exhausts the endowment, as does the welfare optimum. On such allocations the penalized objective equals $W(a)-\zeta$.}

The next Proposition shows that the planner's maximum
welfare equals the infimum of $D(p)$ over admissible resource
prices and that, along every minimizing price sequence, the optimal
individual allocations converge in $L^l(\nu)$ to the planner's
unique truthful allocation.

\begin{proposition}\label{th:fixed-duality}
Each price path $p\in L^\infty(m)$ with $p\geq\zeta$ has a unique individual maximizer $a^p$ in $\mathcal C$. In addition,
\begin{equation}\label{eq:fixed-strong-duality}
 V_{s,l}=\inf_{p\in L^\infty(m),\,p\geq\zeta}D(p).
\end{equation}
For every sequence with $D(p_j)\to V_{s,l}$,
\begin{equation}\label{eq:fixed-recovery}
 a^{p_j}\longrightarrow a^* \quad\text{in }L^l(\nu).
\end{equation}
\end{proposition}

Following the component-planning approach of \citet{AL}, we call the
planner who chooses an incentive-compatible contract for one agent
at given resource prices the \emph{individual planner}.
At the aggregate optimum $a^*$, the duality gap $D(p)-V_{s,l}$
equals the gain in the individual planner's objective from choosing
$a^p$ in place of $a^*$. Equation~\eqref{eq:fixed-dual-error}
uses this gain to bound the discrepancy between the two allocations. The individual maximizer satisfies:

\begin{equation}\label{eq:fixed-homogeneity}
 W(a^p)=l\E\int p(t)(a_t^p)^ldm(t), \ and \
 H(p)=(l-1)\E\int p(t)(a_t^p)^ldm(t).
\end{equation}

To evaluate the infimum in \eqref{eq:fixed-strong-duality}, it
suffices to consider price paths of the form:
\[
 p(t)=\zeta+\sum_{k=1}^{J_p}\gamma_k\ind_{(u_k,v_k)}(t),
 \
 \gamma_k\geq0,\ u_k,v_k\in\mathbb Q,\ and \ 0\leq u_k<v_k,
\]
where $J_p$ is finite. At every admissible price,

\begin{equation}\label{eq:fixed-dual-error}
 \zeta\,\E\int B_l(a_t^*,a_t^p)\,dm(t)\leq D(p)-V_{s,l}.
\end{equation}

\begin{proof}
Let $F=\|\theta_{I_t}\|_{L^q(\nu)}$ as in \eqref{eq:gen-firstbest}.
Since $p\geq\zeta$, for $a\in\mathcal C$, H\"older's inequality gives:
\[
 \mathcal J_p(a)\leq F\|a\|_l-\zeta\|a\|_l^l.
\]
Since $\mathcal J_p(0)=0$, it suffices to maximize over the weakly
compact convex set $\mathcal C_{\mathrm b}=\mathcal C\cap\{a:\|a\|_l\leq R_{\mathcal C}\}$, where
$R_{\mathcal C}=1+(F/\zeta)^{1/(l-1)}$ is independent of $p$. Weak upper
semi-continuity and strict concavity of $\mathcal J_p$ imply a unique
maximizer, $a^p$. Since $\mathcal C$ is a cone,
$\upsilon\mapsto\mathcal J_p(\upsilon a^p)$ is maximized at
$\upsilon=1$. Welfare scales by $\upsilon$ and resource expenditure
by $\upsilon^l$, so the first-order condition gives
$W(a^p)=l\E\int p(t)(a_t^p)^l\,dm(t)$. Substitution into $H(p)$
yields \eqref{eq:fixed-homogeneity}.

For $\varphi\in L^\infty_+(m)$, define:\footnote{Since $\mathcal L(a,\varphi)=\mathcal J_{\zeta+\varphi}(a)+\int\varphi\,dm$, the same argument as above implies concavity and weak upper semi-continuity in $a$. The dependence on $\varphi$ is affine and norm-continuous.}
\[
 \mathcal L(a,\varphi)
 :=W(a)-\zeta\|a\|_l^l
  +\int\varphi(t)\bigl(1-\E[a_t^l]\bigr)\,dm(t).
\]
Since $m$ has unit mass,
$\max_{a\in \mathcal C_{\mathrm b}}\mathcal L(a,\varphi)=D(\zeta+\varphi)-\zeta$. Therefore:\footnote{Since $\mathcal C_{\mathrm b}$ is weakly compact and convex and
$L^\infty_+(m)$ is convex, the minimax equality follows from \citet[Corollary~3.3, p.~174]{Sion}.}
\[
 \inf_{p\geq\zeta}D(p)-\zeta
 =\max_{a\in \mathcal C_{\mathrm b}}\inf_{\varphi\in L^\infty_+(m)}\mathcal L(a,\varphi).
\]
Since $\|a\|_l\leq1$, every feasible $a$ belongs to $\mathcal C_{\mathrm b}$. For such
$a$, the inner infimum is attained at $\varphi=0$ and equals
$W(a)-\zeta\|a\|_l^l$. If the resource constraint fails on a set of positive $m$-measure,
the inner infimum is $-\infty$.\footnote{Since $\rho$ is the density
of $m$, the integrable function $g(t)=\rho(t)(\E[a_t^l]-1)$ is
positive on a set of positive Lebesgue measure. By the Lebesgue
differentiation theorem, this set contains a point at which the
averages of $g$ over shrinking intervals converge to a positive
value. Hence, $g$ has positive integral on some interval. By
continuity of the integral in its endpoints, we may choose that
interval $(u,v)$ with $u,v$ rational. Taking
$\varphi=n\ind_{(u,v)}$ subtracts $n\int_u^v g(t)\,dt$ from the
objective at $\varphi=0$, which implies the assertion as $n\to\infty$.}
By Lemma~\ref{lem:fixed-regularization}, the right-hand side equals
$V_{s,l}-\zeta$, which proves \eqref{eq:fixed-strong-duality}. The same argument applies when
$\varphi$ ranges over finite non-negative linear combinations of these
interval indicators.

Finally, $a^*$ exhausts the endowment. The variational inequality
at $a^p$ in the direction $a^*-a^p$ and the definition of $B_l$ give:
\[
 D(p)-V_{s,l}
 =\mathcal J_p(a^p)-\mathcal J_p(a^*)
 \geq \E\int p(t)B_l(a_t^*,a_t^p)\,dm(t),
\]
which proves \eqref{eq:fixed-dual-error}. Applying Lemma~\ref{lem:power-cost-bounds}
to $a^*$ and $a^p$ and using the uniform bound
$\|a^*+a^p\|_l\leq1+R_{\mathcal C}$ gives \eqref{eq:fixed-recovery}.
\end{proof}

\section{Recursive characterization and global incentives}
\label{sec:inner-solution}

Here we employ the RIRM to characterize, given a resource-price path, the least cost of delivering a promised utility to the truthful type
while bounding what each other type can obtain through future reports.
Whenever this cost is finite, a recursive contract attains it, and
the RIRM verifies both delivery of the truthful promise and the payoff
bound for every admissible reporting strategy. The planner then
chooses how to distribute utility across initial types. We derive approximations,
based on finitely many report changes, that recover the planner's allocation.

Fix a Borel measurable price path $p$ with $0<\zeta\leq p\leq\bar{p}<\infty$. At date $t$, after report $j$ has been entered, the state includes a
vector $u\in\mathbb R_+^n$ of continuation utility bounds indexed by the
agent's true taste. The component $u_j$ is the continuation utility
promised to a type-$j$ agent who reports truthfully thereafter. For
$i\ne j$, $u_i$ is an upper bound on the continuation utility a type-$i$
agent can obtain under any subsequent reporting strategy. Let $A_j^h$ be the continuation contract after reported history $h$ and entry report $j$. For any continuation contract $A$, let $U_{ij}(A)$ be the supremum of the expected payoffs to true type $i$ over strategies retaining entry report $j$. The contract $A=A_j^h$ must deliver $J_j(A,I)=u_j$ under truth-telling and satisfy $U_{ij}(A)\leq u_i$, for every $i$. Let $\widetilde C_j(t,u)$ denote the infimum of expected discounted resource cost conditional on true type $j$ over contracts satisfying these requirements. While the
report remains $j$, consumption and the continuation utility bounds
depend only on the elapsed time $v$. For each true taste $i$ at date
$t+v$, the bound $x_i(v)$ is an upper bound on the expected utility
the agent can obtain through future reports. If $i=j$, truthful
continuation delivers exactly $x_j(v)$. Let $I_n$ be the identity matrix. For an entry vector $u$ and report $j$, let $\mathcal A_j(u)$ denote the set of admissible continuation plans defined in the following.

\begin{definition}\label{def:inner-plans}
A plan $(a,x,K)\in\mathcal A_j(u)$ consists of a non-negative locally integrable allocation $a$, a non-negative right-continuous vector $x$ of locally bounded variation, and a right-continuous vector $K$ with non-decreasing, locally finite coordinates. Set $K(0-)=0$. A triple $(a,x,K)$ with the regularity properties above
belongs to $\mathcal A_j(u)$ if and only if $K_j\equiv0$,
$0\leq K(0)\leq u$, and the continuation utility bounds satisfy
\begin{equation}\label{eq:inner-state}
 x(v)=u+\int_0^v\bigl\{(rI_n-G)x(z)-r\theta a(z)\bigr\}\,dz-K(v),
 \qquad v\geq0.
\end{equation}
\end{definition}

While the report remains $j$, the $j$th coordinate of $x$ gives
the utility still owed to a truthful agent. For $i\ne j$, an increase
in $K_i$ lowers type $i$'s continuation utility bound, either at
entry or while the report remains unchanged. If the report changes
at elapsed time $v$, the vector $x(v)$ gives the entry bounds for
the new report. Under truthful reporting, this change occurs at the
first taste transition. The operator below minimizes the expected
discounted sum of consumption expenditure up to that transition and
continuation cost in the new state.

\begin{definition}\label{def:inner-cost-operator}
Let $\widehat C=(\widehat C_k)_{k\in E}$ be a vector of non-negative
Borel measurable continuation cost functions. Starting at date $t$
with true taste and report $j$ and entry bounds $u$, define
$(\mathcal B_p\widehat C)_j(t,u)$ as the infimum, over plans in
$\mathcal A_j(u)$, of the expected discounted cost of consumption
up to the first taste transition and continuation thereafter, with
the continuation cost at the transition given by $\widehat C$.
\end{definition}

\noindent\emph{Remark.}
Let $\lambda_j=-g_{jj}=\sum_{k\ne j}g_{jk}$. The probability that
taste $j$ persists for at least $v$ units of time is
$e^{-\lambda_j v}$, and the density of a first transition to $k\ne j$
at elapsed time $v$ is $e^{-\lambda_j v}g_{jk}$. Discounting both
costs to date $t$ gives:
\begin{equation}\label{eq:inner-Bellman}
 (\mathcal B_p\widehat C)_j(t,u)
 =\inf_{(a,x,K)\in\mathcal A_j(u)}
   \int_0^\infty e^{-(r+\lambda_j)v}
   \left[rp(t+v)a(v)^l+
   \sum_{k:g_{jk}>0}g_{jk}\widehat C_k(t+v,x(v))\right]\,dv .
\end{equation}

Each application of the operator accounts for expenditure up to the next taste transition under truthful reporting. After any finite number of transitions, some promised utility may still be owed. We use a lower bound on the cost of delivering that utility as the terminal cost, so each finite iteration gives a lower bound on the full cost of the contract. The same bound later helps verify promise keeping. Under the recursive contract, the expected discounted utility still owed tends to zero as the number of transitions grows. Let $A_v$ denote
the utility index under truthful reporting, conditional
on entry in state $j$, and let $\theta_{\max}:=\max_i\theta_i$ and $\kappa:=\zeta/\theta_{\max}^l$.
When the contract delivers $u_j$, the price floor $p\geq\zeta$ and
H\"older's inequality under the unit-mass discount measure $m$ give:
\begin{equation}\label{eq:inner-initial-bound}
 \E_j\int_0^\infty p(t+v)A_v^l\,dm(v)
 \geq \zeta\,\E_j\int_0^\infty A_v^l\,dm(v)
 \geq \kappa u_j^l.
\end{equation}
Using this bound as the terminal cost, define:
\begin{equation}\label{eq:inner-iteration}
 C_j^0(t,u):=\kappa u_j^l, \
 C^{N+1}:=\mathcal B_p C^N,\ and \ C:=\sup_{N\geq0}C^N.
\end{equation}
Thus, $C^N$ counts expenditure up to the $N$th truthful transition
and assigns $C^0$ to the remaining promise. By Lemma~\ref{lem:inner-canonical}, every finite-cost
implementing contract induces an admissible plan at a.e.
truthful history. Thus, each $C^N$
is a lower bound on implementation cost.
Theorem~\ref{th:inner-cost-solution} demonstrates that these bounds
increase to the exact continuation cost. Its proof also uses
\eqref{eq:inner-initial-bound} to show that, under the resulting
finite-cost contract, the expected discounted promise remaining
at the $N$th truthful transition tends to zero. 

\subsection{The least cost of implementing a promised utility}\label{proof:th:inner-cost-solution}

The cost in \eqref{eq:inner-Bellman} is evaluated under truthful
reporting. Conditional on entry in state $j$, the next report change
occurs when the agent's taste first leaves $j$, so only the
transition rates out of $j$ enter the cost calculation. The continuation
bounds in \eqref{eq:inner-state} must also account for an agent who
maintains report $j$ while the true taste is $i$. If that taste changes
from $i$ to $k$ and the report remains $j$, the relevant bound changes
from $x_i$ to $x_k$. Thus, the equation for $x_i$ uses the transition
rates out of $i$, and the vector of bounds depends on every row
of $G$. Theorem~\ref{th:inner-cost-solution} shows that iterating
\eqref{eq:inner-Bellman} from the terminal lower bound yields the least
cost of delivering the truthful promise subject to these bounds.

\begin{theorem}\label{th:inner-cost-solution}
Whenever the cost is finite, a measurable recursive contract attains it. At every entry state,
\begin{equation}\label{eq:inner-cost-exact}
 C_j(t,u)=\widetilde C_j(t,u).
\end{equation}
$C$ is component-wise jointly Borel measurable and it is convex, lower semi-continuous, and homogeneous of degree $l$ in $u$. It is the least non-negative Borel measurable solution above $C^0$ of:
\begin{equation}\label{eq:inner-fixedpoint}
 C=\mathcal B_p C.
\end{equation}
\end{theorem}

To see how the RIRM verifies incentives, fix the true entry type $i$ and a
regular continuation reporting strategy. Let $A_v$ and $X_v$ be its
induced allocation and continuation-bound vector at elapsed
time $v$. Let $L_v$ denote the cumulative discounted reductions in the realized
true type's bound, including reductions at report changes. Integrating
\eqref{eq:inner-state} along the reporting strategy gives:
\begin{equation}\label{eq:inner-global-itm}
 e^{-rv}X_{v,I_v}+\int_0^v re^{-rz}\theta_{I_z}A_z\,dz
       =u_i+M_v-L_v ,
\end{equation}
where $M$ is a zero-mean martingale generated by true taste transitions. In \eqref{eq:inner-global-itm}, incurred reductions lower the total utility obtainable from the entry history. The payoff inequality extends to every admissible strategy because its
payoff is bounded above by the supremum of payoffs over regular reporting
strategies, by Lemma~\ref{lem:regular-report-comparison}. To prove equality under truth-telling we also need to show that utility assigned to the future is eventually delivered.

\begin{proof}
By Lemma~\ref{lem:inner-operator}, $C^N\uparrow C\leq\widetilde C$.
As a countable supremum, $C$ is jointly Borel measurable and, for
each fixed $t$, convex and lower semi-continuous in $u$. It inherits
homogeneity of degree $l$ from the iterates. Order preservation gives
$\mathcal B_p C\geq\sup_N\mathcal B_p C^N=C$.

\smallskip

\emph{The Bellman equation and attainment.}
Fix an entry state $(t,j,u)$ with $b=C_j(t,u)<\infty$. Let
$\Phi_j^{\widehat C}(t;y)$ denote the objective in \eqref{eq:inner-Bellman}
at plan $y$ with continuation costs $\widehat C$. For $N\geq0$, let:
\[
 S_N=\{y\in\mathcal A_j(u):\Phi_j^{C^N}(t;y)\leq b\}.
\]
Each $S_N$ is nonempty because the minimum equals
$C_j^{N+1}(t,u)\leq b$. Each is compact in the topology of weak
convergence of allocations and vague convergence of loss measures,
by the compactness argument in the proof of Lemma~\ref{lem:inner-operator}. Since $C^N$ increases in
$N$, the sets $S_N$ are decreasing and have a common element
$y$. Monotone convergence gives
$\Phi_j^C(t;y)=\lim_N\Phi_j^{C^N}(t;y)\leq b$.
Together with $\mathcal B_p C\geq C$, this proves equality and
attainment at every finite-value state. At an infinite-value state,
the same inequality becomes an equality. Finally, any non-negative Borel measurable
fixed point $\widehat C\geq C^0$ satisfies
$\widehat C=\mathcal B_p^N \widehat C\geq C^N$, for every $N$. Thus, $\widehat C\geq C$.

\smallskip

\emph{Construction of the contract.}
Fix the entry report $j$. By the proof of Lemma~\ref{lem:inner-operator},
the set of feasible triples $(t,u,y)$ is Borel, and each
finite-iteration objective $\Phi_j^{C^N}$ is Borel on this set.
Since $\Phi_j^{C^N}\uparrow\Phi_j^C$ by monotone convergence,
$\Phi_j^C$ is Borel as well. Thus the feasible triples satisfying
$\Phi_j^C(t;y)=C_j(t,u)<\infty$ form a Borel set.
For each $(t,u)$ of finite value, the plans satisfying this equality
are precisely those in the nonempty compact intersection
$\bigcap_{N\geq0}S_N$ established above. By the Arsenin-Kunugui theorem, we can then choose a minimizing plan as a Borel measurable
function of the entry date $t$ and the incoming bounds $u$. At entry and at each subsequent report change, the
continuation $A_j^h$ uses the selected plan for the current date,
report $j$, and incoming bound vector at history $h$. We set consumption and bounds to
zero upon reaching an infinite-value successor or a finite
accumulation of report changes, and use the zero continuation on
irregular histories specified in Lemma~\ref{lem:regular-report-comparison}.
On histories with exactly $m$ changes by a given date, the allocation
and bounds are Borel measurable functions of that date and the $m$ change times
and reports, by finite composition of the selection and evaluation
maps. These histories form a countable family of Borel sets as $m$
varies. The resulting contract is measurable and depends only on
reports observed to date.

Under truthful reporting, the Bellman equality at each finite-value
entry gives a finite conditional expectation for the discounted
continuation cost at the next transition. The successor therefore
has finite value a.s. Induction gives this conclusion at
every truthful transition. Since the true transition rates are
bounded, truthful histories have a.s. finitely many
transitions on each bounded interval.

\smallskip

\emph{Global incentive compatibility.}
Fix a true entry type $i$ and a regular reporting strategy that
retains the initial report $j$. Let $A$ and $X$ denote the induced
allocation and the vector of continuation bounds.
Let $\mathcal K$ denote the vector of cumulative reductions in the
continuation bounds, including reductions at entry and at resets. Summing \eqref{eq:inner-path-budget} over
successive reporting intervals cancels the intermediate entry
vectors and gives:
\[
 e^{-rv}\pi X_v+\int_0^v re^{-rz}A_z\,dz
 +\int_{[0,v]}e^{-rz}\pi\,d\mathcal K_z=\pi u .
\]
A regular strategy makes finitely many report changes on each bounded interval a.s. All three terms are non-negative, so $e^{-rv}X_{v,h}\leq\pi u/\pi_h$ for each $h$. The integrals of $A$ and $d\mathcal K_h$ are bounded on bounded intervals, uniformly in the number of report changes.

For $h\ne k$, let $\widetilde N_{hk}$ denote the count of true
transitions from $h$ to $k$ minus its compensator
$\int_0^v\ind_{\{I_{z-}=h\}}g_{hk}\,dz$. Admissibility preserves
these intensities in the joint filtration of tastes and reports.
With $X_{0-}=u$, define:
\[
 \begin{aligned}
 M_v&:=\sum_{h\ne k}\int_0^v e^{-rz}
       (X_{z-,k}-X_{z-,h})\,d\widetilde N_{hk}(z),\\
 L_v&:=\sum_h\int_{[0,v]}e^{-rz}
       \ind_{\{I_z=h\}}\,d\mathcal K_h(z).
 \end{aligned}
\]
The product rule applied to $e^{-rv}X_{v,I_v}$ gives
\eqref{eq:inner-global-itm}. The compensator of the taste changes
cancels the $-GX$ term in \eqref{eq:inner-state}. If the taste changes at the same instant $z$ that the bounds are
reduced, we account for the two changes separately. Holding the bounds
fixed at $X_{z-}$, the taste change moves the agent from component
$I_{z-}$ to component $I_z$. The loss recorded in $L_v$ is
the reduction in the bound for the new taste $I_z$. The discounted state bound implies that the
integrands in $M$ are bounded. Since transition intensities are bounded,
$M$ is a square-integrable martingale on every bounded interval.
Taking expectations in \eqref{eq:inner-global-itm} and using
$L_v\geq0$ and $X_{v,I_v}\geq0$ gives:
\[
 \E_i\int_0^v\theta_{I_z}A_z\,dm(z)\leq u_i .
\]
Monotone convergence extends this bound to the agent's lifetime payoff. The contract pays zero on irregular histories. Lemma~\ref{lem:regular-report-comparison} extends this payoff bound to every
admissible strategy that retains the entry report.

\smallskip

\emph{Delivery of the promised utility at minimum cost.}
Under truthful revelation, the loss measure of the current type between
transitions is zero. Conditional on each entry history, the selected plan
is fixed and its cumulative losses have at most countably many jump times.
The next taste transition has a conditional density, so it avoids these times a.s. At that transition the new plan's
entry reduction preserves the newly truthful coordinate, since
$K_k\equiv0$ for a plan entered with report $k$. Thus $L=0$ a.s. along truthful histories.

Let $\tau_N$ be the $N$th true transition time after entry and let $X_{\tau_N}$
be the incoming bound vector before any entry reduction at that transition. For each of the first $N$ truthful taste transitions, we apply the Bellman
equality and the one-transition promise identity
\eqref{eq:inner-onejump-promise} conditional on the history at the
start of the corresponding interval. The law of iterated expectations
then yields:
\[
 \begin{aligned}
 b&=\E_j\!\left[\int_0^{\tau_N}p(t+z)A_z^l\,dm(z)
       +e^{-r\tau_N}C_{I_{\tau_N}}(t+\tau_N,X_{\tau_N})\right],\\
 u_j&=\E_j\!\left[\int_0^{\tau_N}\theta_{I_z}A_z\,dm(z)
       +e^{-r\tau_N}X_{\tau_N,I_{\tau_N}}\right].
 \end{aligned}
\]
Since $C_h(t,w)\geq\kappa w_h^l$, the first equality gives the
cost bound required by Lemma~\ref{lem:inner-terminal}. Letting $\bar\lambda=\max_h(-g_{hh})$, its terminal
estimate gives:
\[
 \E_j[e^{-r\tau_N}X_{\tau_N,I_{\tau_N}}]
 \leq (b/\kappa)^{1/l}
       \left(\frac{\bar\lambda}{r+\bar\lambda}\right)^{N/q}
 \longrightarrow 0.
\]
As $\tau_N\uparrow\infty$ a.s., monotone convergence in the
two running integrals gives truthful utility $u_j$ and expected cost
at most $b$. Thus, the contract satisfies all the continuation
requirements defining $\widetilde C_j(t,u)$. Its cost lies between
$\widetilde C_j(t,u)$ and $b=C_j(t,u)\leq\widetilde C_j(t,u)$, proving
equality and attainment. In the case where $C_j(t,u)=+\infty$, equality 
follows from $C\leq\widetilde C$.
\end{proof}

\subsection{Insurance across initial types}
At given resource prices, the planner chooses the initial promised
utilities to maximize expected welfare net of the cost of delivering
them. For each initial type $i$, global incentive compatibility requires that
the promised utility $w_i$ weakly exceed the supremum of type $i$'s
expected discounted utility over all reporting strategies with initial
report $j$, for every $j\ne i$.
\begin{proposition}\label{th:inner-unrestricted}
At each admissible price path,
\begin{equation}\label{eq:inner-H-exact}
 H(p)=\max_{w\in\mathbb R_+^n}
       \left\{\pi w-\sum_j\pi_j C_j(0,w)\right\}.
\end{equation}
Every maximizing vector is implemented by a globally incentive-compatible contract attaining $H(p)$.
\end{proposition}

\begin{proof}[Proof of Proposition~\ref{th:inner-unrestricted}]

For any globally incentive-compatible contract, let $w=(w_i)_{i\in E}$
denote the vector of initial promised utilities, where $w_i$ is type
$i$'s expected discounted lifetime utility under truthful reporting. Since an agent of type $i$ can choose initial report $j$ and then any future strategy, conditional cost given initial true
type $j$ must be at least $\widetilde C_j(0,w)=C_j(0,w)$.
This gives the upper bound in \eqref{eq:inner-H-exact}. Conversely,
select an attaining continuation contract after each possible
initial report, using any vector $w$ with finite weighted cost.
Truthful reporting by type $i$ yields $w_i$ after initial report
$i$, whereas any initial report and continuation strategy of
that type yields at most $w_i$. Averaging over initial types, the contract delivers expected welfare
$\pi w$ at an expected resource cost of $\sum_j\pi_j C_j(0,w)$.

By Theorem~\ref{th:inner-cost-solution}, each $C_j(0,\cdot)$ is
lower semi-continuous. Hence, $w\mapsto\pi w-\sum_j\pi_j C_j(0,w)$ is upper semicontinuous on $\mathbb R_+^n$ because its first term is continuous and each weight $\pi_j$ is positive. Since $C_j(0,w)\geq\kappa w_j^l$ and $l>1$, this objective tends to $-\infty$ as $\|w\|\to\infty$. It is zero at $w=0$, so it attains a
finite maximum. For each maximizing vector $w$, the selected continuation contracts
together form a globally incentive-compatible contract that delivers
$w_i$ to each initial type $i$ under truthful reporting and attains $H(p)$.
\end{proof}

\subsection{Recovering the planner's allocation}

We begin by bounding the planner's value by stopping each individual problem after
finitely many taste transitions and minimizing over a growing set of
resource-price paths. At a fixed price path $p$, consider the individual problem up to the
$N$th truthful taste transition, valuing the outstanding promise at
that transition by the lower bound $C^0$. The resulting individual
value is:
\begin{equation}\label{eq:inner-HN}
 H_N(p)=\max_{w\geq0}
 \left\{\pi w-\sum_j\pi_j C_j^N(0,w)\right\}.
\end{equation}
Let $p^1,p^2,\ldots$ enumerate the paths equal to $\zeta$ plus a
finite non-negative rational linear combination of indicators of
bounded intervals with non-negative rational endpoints. At stage $N$,
select the smallest index attaining the minimum:
\[
 \overline V_N:=\min_{1\leq k\leq N}
       \left\{\int p^k\,dm+H_N(p^k)\right\},
\]
and choose a maximizing initial vector and minimizing continuation plans at that price. Let $a^N$ be the truthful allocation resulting from a contract that uses these plans until the $N$th reported change and assigns zero thereafter.

\begin{corollary}
\label{cor:inner-recovery}
At every admissible price path $p$, $H_N(p)\downarrow H(p)$.
The selected upper bounds and truthful allocations satisfy:
\[
 \overline V_N\downarrow V_{s,l},
 \qquad
 \|a^N-a^*\|_{L^l(\nu_s)}\longrightarrow0.
\]
For each initial type, the largest expected utility gain from
deviating under the selected contract tends to zero.
\end{corollary}

\begin{proof}
By Lemma~\ref{lem:truncated-initial}, $H_N(p)\downarrow H(p)$ for
every admissible price path $p$. Thus, $\overline V_N$ decreases
with $N$, since each term in the minimum decreases and the set of
prices over which the minimum is taken expands. For each fixed $k$,
and for every $N\geq k$,
\[
 V_{s,l}\leq \overline V_N\leq \int p^k\,dm+H_N(p^k).
\]
Letting $N\to\infty$ gives
$V_{s,l}\leq\lim_N\overline V_N\leq D(p^k)$, for every $k$.
The rational-price approximation in the proof of part (1) of
Theorem \ref{th:enumerated-recovery} gives
$\inf_k D(p^k)=V_{s,l}$, thus, $\overline V_N\downarrow V_{s,l}$.

At the selected price, the maximizing initial vector and its
continuation plans attain the truncated objective. Let $A^N$ be
the contract that follows these plans until the $N$th reported
change and assigns zero thereafter. By part~(2) of
Theorem~\ref{th:enumerated-recovery}, the expected gain from any
deviation by initial type $i$ is at most $\varepsilon_{N,i}$.
Since truth-telling gives zero gain and $\varepsilon_{N,i}\to0$,
the supremum of these gains tends to zero. Part~(4) of the same
theorem gives $a^N\to a^*$ in $L^l(\nu_s)$ for the truthful
allocations of these contracts.
\end{proof}

\section{The welfare cost of persistence}
\label{sec:general}

How does the persistence of private tastes affect the welfare gain
from insurance over autarky and the welfare loss relative to full
information? The i.i.d.\ benchmark of \citet{AL} simplifies the
incentive problem because all current types face the same distribution
of future tastes, whereas persistence allows agents with different
current tastes to value the same continuation contract differently. Here we investigate the effects of varying the speed $s$ holding the generator $Q$, tastes, preferences, and resources fixed. The invariant distribution $\pi$ and the full-information allocation are common to all the economies compared below. Proposition~\ref{prop:switching-monotonicity} ranks optimal welfare at any two positive speeds. The bounds below quantify how welfare approaches autarky and full information at the two extremes.

The first result asserts the role of conditioning on past histories. If a report affects only current consumption, all types prefer a
report that yields the largest current allocation. When today's
report also affects future consumption, types differ in how much
future consumption they are willing to give up for an increase
today. Proposition~\ref{th:gen-history} shows that the planner can use
this difference to improve strictly on autarky at every positive
transition speed.

\begin{proposition}\label{th:gen-history}
At every $s>0$, $V_{s,l}>1$. A feasible globally incentive-compatible contract depending only on calendar time and the current report has welfare at most one.
\end{proposition}

The proof of the Proposition is in \hyperref[proof:section-five-history]{Appendix~\ref*{app:welfare}}.
It constructs a history-dependent contract with a first-order welfare gain
and a second-order resource cost, and shows that when past reports are
ignored, incentive compatibility forces all reports to yield the same
consumption at almost every date. The next proposition studies the limit case as transitions become infrequent. An agent can imitate another initial type by privately simulating
a taste process that starts in that type's state and reporting its
successive realizations. They then receive the same distribution
of consumption as the type they imitate, but value that consumption
according to their own tastes. As $s\downarrow0$, their initial
taste persists with probability approaching one over any fixed
horizon. Proposition~\ref{th:gen-slow} uses the incentive constraints
against these deviations to show that the welfare gain over autarky
is $O(s)$, optimal consumption converges to the unit endowment, and
each type's initial promised utility converges to their own taste
coefficient.

\begin{proposition}\label{th:gen-slow}
As $s\downarrow0$, $V_{s,l}-1=O(s)$. The optimal utility index converges to one in $L^l(\nu_s)$, consumption converges to one in $L^1(\nu_s)$, and the optimal initial utility of type $i$ converges to $\theta_i$ for every $i$.
\end{proposition}

The proof of the Proposition is in \hyperref[proof:section-five-slow]{Appendix~\ref*{app:welfare}}.
It weights the incentive constraints against imitating other initial types
to bound both the welfare gain over autarky and the distance of optimal
consumption from the unit endowment as taste changes become rare. Note that while consumption converges to the unit endowment across agents, the initial utilities converge to their respective taste coefficients. In a highly persistent economy two types can receive almost identical consumption streams and place different values on them. When transitions are frequent, the effect of today's taste on future tastes dissipates quickly. At any given reported history, the contract below assigns current consumption in the full-information proportions. A higher report gives more consumption immediately and reduces the subsequent growth rate of the allocation while that report is maintained. The planner can choose those rates so that truth-telling is optimal and the welfare loss is $O(s^{-1})$.

\begin{proposition}\label{th:gen-upper}
For every irreducible $Q$, the full-information welfare loss satisfies $0\leq F-V_{s,l}=O(s^{-1})$ as $s\to\infty$.
\end{proposition}

The proof of the Proposition is in \hyperref[proof:section-five-upper]{Appendix~\ref*{app:welfare}}.
It links higher current consumption to slower growth of future allocations
and shows that, when tastes change rapidly, the resulting contract induces
truthful reporting with a welfare loss of at most a constant times the
inverse switching speed. Corollary~\ref{cor:fast-immiseration} shows that contracts attaining
this welfare bound can generate different long-run paths for individual
consumption even when the planner distributes the entire endowment at
every date. Full information is unattainable at every positive switching speed.
An agent can always claim the highest taste, and a constant report of
that taste has positive truthful probability on every bounded interval.
To quantify the loss at high speeds, we instead use a deviation that
reports the highest taste only occasionally. When the highest taste
can change directly to every other, the change in the distribution of
reports is small enough to obtain a matching lower bound.

\begin{proposition}\label{th:gen-lower}
For every irreducible $Q$, $F>V_{s,l}$ at every $s>0$.
If $q_{Hj}>0$ for each $j\ne H$, where $H=n$ is the highest taste,
then, as $s\to\infty$,\footnote{The notation $F-V_{s,l}\asymp s^{-1}$ indicates that the welfare loss
is of the same asymptotic order as $s^{-1}$. Specifically, there
exist constants $0<c\leq C<\infty$ and $s_0>0$ such that
$\frac{c}{s}\leq F-V_{s,l}\leq\frac{C}{s},\ \text{for all }s\geq s_0.$}
\begin{equation}\label{eq:gen-sharp}
 F-V_{s,l}\asymp s^{-1}.
\end{equation}
With two tastes, both conclusions also hold for the planner's value
when agents may report only tastes weakly above their true taste.
\end{proposition}

The proof of the Proposition is in
\hyperref[proof:section-five-lower]{Appendix~\ref*{app:welfare}}.
It shows how far an allocation must depart from full information to
deter occasional imitation of the highest taste and obtains the matching
lower bound from the fact that the welfare loss is at least a constant
times the square of that distance.

The preceding bounds describe welfare at very low and very high switching
speeds. The following proposition compares the planner's welfare at any two positive speeds.

\begin{proposition}\label{prop:switching-monotonicity}
Fix the economic primitives, including the baseline generator $Q=(q_{ij})_{i,j\in E}$.
Under unrestricted reporting, $V_{s_1,l}\leq V_{s_2,l}$ whenever
$0<s_1<s_2$.
\end{proposition}

The proof is in
\hyperref[proof:switching-monotonicity]{Appendix~\ref*{app:welfare}}.
Faster switching lowers the discount rate per unit of taste turnover. At regular intervals, the planner can reapply a slow-switching allocation rule using only reports from that date onward. Gradually reducing the weight on each application offsets the difference in discounting and preserves incentives. As the intervals shorten, welfare approaches what the rule delivers under slow switching while the allocation respects the endowment at each date.

\section[Efficiency and long-run consumption]{\texorpdfstring{\textbf{Efficiency and long-run consumption}}{Efficiency and long-run consumption}}
\label{sec:immiseration}

Theorem~\ref{th:immval} shows that with unrestricted reports any feasible, incentive-compatible contract can follow a finite-horizon optimum. All feasible, incentive-compatible extensions recover the same infinite-horizon optimum in discounted norms, even though there can be indeterminacy regarding the optimal long-run consumption levels. We first establish a property of the exact optimum under the binary one-sided restriction (Theorem~\ref{th:immiseration}). We conclude with explicit contracts that approach full-information welfare under rapid switching (Corollary~\ref{cor:fast-immiseration}).

\subsection{Optimal immiseration with two tastes}

For Theorem~\ref{th:immiseration} we will assume that the taste has two
states $L<H$, with transition rates $\alpha>0$ from $L$ to $H$ and
$\beta>0$ from $H$ to $L$. We restrict admissible reports to:
\begin{equation}\label{eq:imm-report}
 R_t\geq I_t.
\end{equation}
Thus, while an agent with low taste may report either state, an agent with high taste must report high.\footnote{This is the taste-reporting analogue of
Assumption~3 in \citet{BKL2025}, where an agent may report an endowment
at or below their true endowment.}
The planner chooses initial promised utilities as in Section~\ref{sec:model}. Let $V$ denote the planner's value in this economy, $\bar{a}$ denote the optimal
utility index, and $\bar{c}=(\bar{a})^l$ denote consumption. Let $(\F_t)$ be the completed, right-continuous natural filtration
of $I$, and let $\E_t$ denote conditional expectation given $\F_t$.
Along truthful histories, let $U$ denote the right-continuous version
of the agent's continuation utility,
\begin{equation}\label{eq:imm-U}
 U_t=\E_t\!\int_t^\infty re^{-r(v-t)}\theta_{I_v}\bar{a}_v\,dv .
\end{equation}
The convergence in the following theorem has a cross-sectional implication. In the specified optimal implementation, the fraction consuming more than any fixed positive amount tends to zero, even though mean consumption equals the endowment at a.e.\ date.\footnote{Values of consumption on a countable set of deterministic dates can be changed without affecting any reporting payoff, so the pointwise statement about consumption refers to a specified implementation.}

\begin{theorem}\label{th:immiseration}
Under \eqref{eq:imm-report}, a globally incentive-compatible optimum
exists. Its truthful allocation is unique up to $\nu$-null sets and
satisfies $\E \bar{c}_t=1$ for a.e. $t$. The right-continuous truthful continuation utility is unique up to indistinguishability. There is a globally incentive-compatible implementation of the optimal allocation whose truthful consumption and continuation utility satisfy:
\begin{equation}\label{eq:imm-conclusion}
 \hat c_t\longrightarrow0,\ and \ U_t\longrightarrow 0
 \ \text{a.s. as }t\to\infty .
\end{equation}
\end{theorem}

\begin{proof}[Proof of Theorem~\ref{th:immiseration}]
Lemma~\ref{lem:imm-dual} gives existence and uniqueness of the truthful
allocation $\bar{a}$ in $L^l(\nu)$, as well as resource exhaustion. At each bounded price in the minimizing sequence, part~(2) of
Lemma~\ref{lem:imm-canonical} gives an implementation of the
individual optimum that preserves the truthful allocation a.e.,
assigns zero consumption on irregular reported histories, and
specifies the continuation bounds at every possible change of report.
Let $v$ denote the time elapsed since a high report began. While the
report remains high, $w_H(v)$ denotes the high type's truthful
continuation utility. At the same reported history, the
right-continuous bound $x(v)$ equals the supremum of the low type's
continuation payoffs over all admissible strategies that report $H$
at $v$. Under \eqref{eq:imm-report}, a low report
reveals the agent's taste. Following a high report, our RIRM represents the continuation state
by the pair $(x(v),w_H(v))$, where $v$ is the elapsed time for which
the report has remained high. Let $a(v)$ denote the utility index on this history and $x(0-)$ the
low type's incoming bound. For every $v\geq0$, integrating \eqref{eq:imm-high-state}
gives the two RIRM identities:
\[
\begin{aligned}
 w_H(0)
 &= \int_0^v e^{-(r+\beta)z}
       \bigl[r\theta_H a(z)+\beta x(z)\bigr]\,dz
    +e^{-(r+\beta)v}w_H(v),\\
 x(0-)
 &= \int_0^v e^{-(r+\alpha)z}
       \bigl[r\theta_L a(z)+\alpha w_H(z)\bigr]\,dz
    +e^{-(r+\alpha)v}x(v)
    +\int_{[0,v]}e^{-(r+\alpha)z}\,dK(z).
\end{aligned}
\]
The terms $\beta x(z)$ and $\alpha w_H(z)$ value the continuation
following a change from high to low and from low to high,
respectively. The non-negative measure $dK$ reflects reductions in the
low type's bound, including any reduction at entry. At each approximating price $p_j$, Lemma~\ref{lem:imm-adjoints} gives
the marginal cost $P_j$ of the truthful promise and the marginal saving
$\eta_j$ from relaxing the low type's bound, with $\eta_j=0$ after a low
report. Lemma~\ref{lem:imm-limit} constructs their limiting processes,
$P,\eta$, and proves the following consumption identity at the limiting
price $p\geq\zeta$. We apply the supporting inequalities at each approximating price $p_j$.
At the limiting price $p$, Lemma~\ref{lem:imm-limit} bounds expected
discounted remaining expenditure by $P_tU_t/l$ and relates the optimal
truthful allocation $\bar a_t$ to the limiting marginal values through:
\[
 lp(t)(\bar{a}_t)^{l-1}=\theta_{I_t}P_t-\theta_L\eta_t
 \qquad \nu\text{-a.e.}
\]
On each finite interval $[0,S]$, let $\mathcal{T}(L^\infty(0,S),L^1(0,S))$
denote the Mackey topology on price paths.\footnote{This is the topology of
uniform convergence on weakly compact subsets of $L^1(0,S)$ under the integral pairing \citep{Mackey1946}.
For an early use of the Mackey topology in economics, see \citet{Bewley1972}.} For fixed $t\leq S<\infty$, local Mackey convergence and strong
convergence of the allocations give convergence in $L^1(\PP)$ of
conditional expenditure through $S$. At the approximating prices,
$l$ times this expenditure is bounded by $P_j(t)U^j_t$. Passing to the limit along the approximating prices on $[t,S]$ gives:
\[
 l\,\E_t\!\left[\int_t^S re^{-r(v-t)}p(v)(\bar a_v)^l\,dv\right]
 \leq P_tU_t .
\]
Letting $S\uparrow\infty$ through the integers and applying conditional
monotone convergence gives $l\Gamma_t\leq P_tU_t$ a.s.\ for a.e.\ $t$.
Thus, the inequality holds simultaneously a.s. on a countable
dense set of dates. Right continuity of $\Gamma$, $P$, and $U$ extends
it to every date on the same event.

For bounded stopping times $\tau\leq\sigma$, the remaining expenditure
at $\tau$ is the sum of the expenditures over $[\tau,\sigma)$ and
$[\sigma,\infty)$, both discounted to $\tau$. Conditional on $\F_\sigma$, the
expenditure from $\sigma$ onward, discounted to $\tau$, has expected
value $e^{-r(\sigma-\tau)}\Gamma_\sigma$. Taking conditional
expectations given $\F_\tau$ and applying the tower property yields
\eqref{eq:imm-cost-stop}.
These bounds control the truthful continuation utility forgone
under the deviation below. Lemma~\ref{lem:imm-limit} also shows that, for $k=\theta_L/\theta_H$,
the process $Y=(P-k\eta)P^{k-1}$, with $Y=0$ at $P=0$,
is a non-negative supermartingale. By the supermartingale convergence theorem, $Y_t$ converges a.s. to a finite limit, $Y_\infty$. Since both taste states recur
infinitely often, the marginal-cost bounds in Lemma~\ref{lem:imm-limit}
then imply:
\[
 P_t\longrightarrow P_\infty:=Y_\infty^{1/k},
 \ \eta_t\longrightarrow0
 \ \text{a.s.}
\]
Suppose $\PP(P_\infty>0)>0$. Fix $\delta,\lambda>0$, and let
$q:=l/(l-1)$, $\gamma:=q-1$, and $d_p(t):=(lp(t))^{-\gamma}$.
By Lemma~\ref{lem:imm-windows}, there are deterministic dates
$t_n\to\infty$ and corresponding positive numbers $\mathcal H_n$ for which for $T\geq T_0$,
the following lower bound holds uniformly in $n$, with constants
$c_D>0$ and $T_0>\delta$:
\[
 \int_\delta^T re^{-ru}d_p(t_n+u)\,du\geq c_D\mathcal H_n.
\]
By Lemma~\ref{lem:imm-zero}, there are $0<b_1<b_2$ and $p_E>0$
such that, for all sufficiently large $n$, the event
\[
 E_n=\{I_{t_n}=L,\ b_1\leq P_{t_n}\leq b_2\}
\]
has probability at least $p_E$.

Fix $n$ and consider the following reporting strategy, $R$. The agent
reports truthfully through $t_n$.\footnote{The reported-history version of $P$
in Lemma~\ref{lem:imm-limit}(1) makes $E_n$ observable at $t_n$.} On $E_n^c$, $R$ prescribes truthful reporting at all
subsequent dates. On $E_n$, an upward misreport is feasible and
$P_{t_n}\geq b_1>0$. In this event, $R$ uses independent private
randomization to initiate a high report at rate $\lambda$ whenever
the taste and report are both low, and to return to a low report at
rate $\beta$ whenever the taste is low and the report is high. At
each true taste transition, $R$ prescribes reporting the new taste.
After the $N$th upward report following $t_n$, the agent ceases to
initiate false high reports. These rules define a single
non-anticipating strategy satisfying \eqref{eq:imm-report}.

Let $z=P_{t_n}$ on $E_n$. At marginal costs $(z,0)$, the flow
gain to a low type reporting high is at least $g\,d_p(t)$, where
$g=\theta_L b_1^\gamma(\theta_H^\gamma-\theta_L^\gamma)>0$.
For each $T\geq T_0$, part~(2) of Lemma~\ref{lem:imm-zero} gives
a cutoff $N(T)$ and a lower bound $d>0$, independent of $T$,
on the conditional probability of such a report at each elapsed
time in $[\delta,T]$. Part~(3) of Lemma~\ref{lem:imm-zero} bounds the error due to changes in marginal
costs along the deviating reports and the truthful continuation
utility forgone. For the ex ante gain $\Delta_{n,T}$ from this deviation, this gives
the following asymptotic lower bound after normalization:
\[
 \liminf_{n\to\infty}
 \frac{e^{rt_n}\Delta_{n,T}}{\mathcal H_n}
 \geq p_E d g c_D-Ce^{-rT/q}.
\] 
Fix $T$ large enough so that the
right-hand side is positive. Since $\mathcal H_n>0$, the deviation is
strictly profitable for all sufficiently large $n$, contradicting
global incentive compatibility. Hence $P_\infty=0$ a.s.

The price floor and \eqref{eq:imm-utility-control} give
$0\leq U_t\leq\theta_H^q(l\zeta)^{-\gamma}P_t^\gamma\to0$ a.s.
By Lemma~\ref{rem:imm-version}, there is an implementing contract
under which, a.s.\ for every $t\geq1$,
\[
 \hat c_t\leq
 \left(\frac{\theta_H}{l\zeta}\sup_{v\in[t-1,t]}P_v\right)^q .
\]
The supremum is taken over the marginal cost $P_v$ along the truthful
path during the preceding unit of time. On every path on which
$P_v\to0$, for each $\varepsilon>0$, there is a time $T$ such that
$P_v\leq\varepsilon$, for all $v\geq T$. Thus,
$\sup_{v\in[t-1,t]}P_v\leq\varepsilon$, for all $t\geq T+1$,
and $\hat c_t\to0$ a.s.

For any two implementations of $\bar a$, Fubini's theorem gives one
event of probability one on which their truthful allocations agree at
a.e. date. On that event their remaining utility integrals agree for
every lower limit, $t$. Their conditional expectations agree a.s. at
each rational date, hence, by right
continuity, at all dates simultaneously. This proves \eqref{eq:imm-conclusion} and
indistinguishability of the truthful continuation utilities.
\end{proof}

It is worth pointing out that the above immiseration proof relies on a cancellation in the low-state drift that the incentive constraints no longer guarantee when a high type can also report low. The restriction on reports enters the drift calculation
at an upward taste transition. At a fixed approximating price, a low report
reveals the taste, so the low continuation has a single promised utility.
While this promise is positive, $Y=P^k$ and $\dot P=\alpha\chi$, where
$\chi$ is the multiplier in Lemma~\ref{lem:imm-adjoints}(1). Between
transitions, $Y$ increases at rate $\alpha k\chi P^{k-1}$. At an upward
transition, $P$ is continuous and $\eta$ becomes $\chi$, so $Y$ falls by
$k\chi P^{k-1}$. Since transitions from $L$ to $H$ occur at rate $\alpha$, the expected
loss in $Y$ from a transition per unit of time exactly offsets its
increase per unit of time while the taste remains low. Thus, $Y$ has
zero drift in state $L$.
If a high type can report low, the low continuation also bounds the
high type's payoff. In \eqref{eq:inner-state} the low-report allocation
enters this second bound with coefficient $-r\theta_H$, so the
marginal saving from relaxing the bound enters the low-state cost
variation. At an upward transition, the high type's successor promise must
now also respect this bound. The scalar minimization in \eqref{eq:imm-A-ode}
that equates the marginal costs on either side of the transition
therefore no longer applies. The unrestricted recursion in
Theorem~\ref{th:inner-cost-solution} supplies no sign for the sum of
the low-state drift and the expected change at that transition.

\subsection[Approximating optimal insurance by finite-horizon contracts]{\textbf{Approximating optimal insurance by finite-horizon contracts}}
\label{sec:immval}

For the remainder of this section, agents may report any state in $E=\{1,\ldots,n\}$, and the taste process has irreducible generator $G$.
Eliminating payments beyond a finite date can change the incentive to misreport before that date. We construct finite-duration contracts that preserve global incentives and feasibility while approaching optimal welfare. This lets us recover the infinite-horizon optimum from finite-horizon optima with any feasible, incentive-compatible continuation. We then characterize the long-run consumption levels consistent with this recovery.

Let $V$ denote the value in \eqref{eq:planner}
and $V_T$ denote the corresponding value on $[0,T)$, with the same discount
measure $m$, endogenous initial promises, and zero terminal payment.
An extension of a contract $B$ on $[0,T)$ agrees with
$B$ at every $t<T$ on every reported history up to and including $t$.
To start a contract $C$ at $T$, measure time from $T$ and apply $C$
to the reports from $T$ onward. We let $\bar a,\bar c,\bar U$ denote the
infinite-horizon optimum's truthful allocation, consumption, and
right-continuous continuation utility, respectively. For the consumption comparison,
let $u_{\rm aut}(i):=\int_0^\infty(e^{Gv}\theta)_i\,dm(v)$ be the
utility from unit consumption forever starting in state $i$.

Fix $s>0$. For $H\in(0,\infty]$, let $\mathcal A_H$
denote the contracts on $[0,H)$ that satisfy the resource constraint
at a.e.\ date and the incentive inequalities \eqref{eq:ic}, with
payoffs evaluated over $[0,H)$. For $H<\infty$, the terminal payoff
is zero. Extending a contract in $\mathcal A_H$ by zero from $H$
onward therefore preserves all reporting payoffs and gives a contract
in $\mathcal A_\infty$.

\begin{theorem}\label{th:immval}
For $T>0$, let $B$ be any optimal contract in
$\mathcal A_T$.
\begin{enumerate}
\item[(1)] For every $\varepsilon>0$, there exist
$H<\infty$ and a bounded contract in $\mathcal A_H$ with welfare at
least $V-\varepsilon$. Consequently, $V_T\uparrow V$ as $T\to\infty$.
Starting any $C\in\mathcal A_\infty$ at $T$ after $B$, using only
reports from $T$ onward, gives an extension in $\mathcal A_\infty$
with welfare $V_T+e^{-rT}W(C)$. It exhausts the endowment at a.e.\
date whenever $C$ does.

\item[(2)] For any $T_j\uparrow\infty$, let $A_j\in\mathcal A_\infty$
extend an optimal contract in $\mathcal A_{T_j}$. Then, $W(A_j)\to V$.
The truthful allocations, consumption, and discounted continuation
utilities converge to their optimal counterparts in the norms of
Lemma~\ref{lem:immval-recovery}.

\item[(3)] Among extensions of $B$ in
$\mathcal A_\infty$ that exhaust the endowment at a.e.\ date, the
attainable common deterministic a.s.\ limits of truthful consumption
are exactly $[0,1]$. Each $c_\infty\in[0,1]$ is attained by an
extension for which:
\[
 U_t-c_\infty^{1/l}u_{\rm aut}(I_t)\longrightarrow0
 \ \text{a.s. as }t\to\infty.
\]
For $c_\infty>0$, both $c_t$ and $U_t$ are bounded away from zero
from $T$ onward. Autarky from $T$ attains $c_\infty=1$.

\item[(4)] For $c_\infty=0$, the extension can be chosen so that
consumption and continuation utility both become permanently zero in
finite time a.s. In this extension, the fraction permanently at zero
by $T+kD$ is $1-\pi_1p^{k-1}$, for every integer $k\geq1$, where
$D>0$ depends only on the primitives and
$p:=\PP(I_D=1\mid I_0=1)=(e^{GD})_{11}$.
\end{enumerate}
\end{theorem}

\begin{proof}
\emph{(1)} Lemma~\ref{lem:fh-grid} approximates the
infinite-horizon optimum using allocations based on finitely many
reports. Lemma~\ref{lem:fh-local} constructs globally incentive-compatible
contracts of finite duration with resource use controlled on any prescribed
initial interval. Averaging finitely many such contracts and rescaling
gives feasibility at a.e.\ date with welfare arbitrarily close to $V$
(Lemma~\ref{lem:fh-density}). In particular, $V_T\uparrow V$.

Keep contract $B$ before $T$ and start contract $C$ at
$T$. Fix an initial type $i$ and condition on $I_T=j$. The taste
process from $T$ on has generator $G$, starts at $j$, and is independent
of the taste history through $T$ and the agent's private randomization
under this conditional law. The agent can therefore use that history
and randomization as private randomization in $C$. The reports from
$T$ onward under any admissible strategy are then an admissible
strategy for $C$ starting in state $j$. The measurability requirement
in Section~\ref{sec:model} applies under each such conditional law
and hence under their finite mixture. Under the conditional law for
state $j$, the expected continuation payoff valued at $T$ is at most
$w_j(C)$, with equality under truth-telling. Reports before $T$ affect neither the distribution of $I_T$ nor the
contract $C$ offered at $T$. For each initial type $i$, the expected
discounted payoff from $T$ onward is therefore at most
$e^{-rT}\E_i[w_{I_T}(C)]$ under any strategy, with equality under
truth-telling. Together with the incentive inequality for $B$ on
$[0,T)$, this implies the incentive inequality over the full horizon. By stationarity, the taste path from $T$ onward has the same law as
the taste path from date zero. The extension therefore has welfare
$V_T+e^{-rT}W(C)$, and its aggregate truthful consumption at $T+v$
equals that under $C$ at $v$. By Lemma~\ref{lem:immval-horizon}, $B$ exhausts the endowment at a.e. date on $[0,T)$.

\smallskip

\noindent\emph{(2)} Any feasible, globally
incentive-compatible extension, $A$, delivers $V_T$ before $T$ and
non-negative utility thereafter. Every such extension therefore satisfies $0\leq V-W(A)\leq V-V_T$,
even when reports before $T$ affect allocations from $T$ onward. Since $V_T\uparrow V$, the welfare loss tends to zero uniformly over
all such extensions. Lemma~\ref{lem:immval-recovery} then gives
convergence of truthful allocations, consumption, and discounted
continuation utilities in the stated norms.

\smallskip

\noindent\emph{(3)} Measure time $v$ from $T$ on.
Let $X_v^R$ be the allocation under reports $R$ in
Lemma~\ref{lem:immval-menu}, with zero assigned on irregular reported
histories. At the dates $T+kD$, $k\geq0$, an agent still receiving this
allocation can report the lowest taste and continue, or report another
taste, receive more consumption initially, and receive zero from the
next such date onward. Lemma~\ref{lem:immval-menu} verifies these
incentives, and Lemma~\ref{lem:regular-report-comparison} gives the
payoff bound for every admissible strategy. Under truth-telling, the agent chooses to exit at the first decision
date at which they report a state other than~$1$. If this occurs at
$T+kD$, set $\sigma=(k+1)D$, so that consumption under this
continuation is zero from $T+\sigma$ onward. Set $\sigma=\infty$ if
the agent reports state~$1$ at every decision date. Both choices give positive allocations until the
next decision. The Markov property therefore gives
$\PP(\sigma>kD)=M_k$, where $M_0=1$ and $M_k=\pi_1p^{k-1}$ for
$k\geq1$. Thus, $\sigma<\infty$ a.s.

To attain a given consumption limit $c_\infty\in[0,1]$, set
$\gamma=(1-c_\infty)^{1/l}$. At date $T+v$, the contract assigns
$\gamma X_v^R+b(v)$ under reports $R$. Lemma~\ref{lem:extension-levels}
gives the deterministic amount $b(v)$ for which
$\E[(\gamma X_v^I+b(v))^l]=1$, so aggregate truthful consumption
equals the endowment. For each initial type, the addition $b(v)$
contributes the same payoff under every reporting strategy. The gain
from any deviation is therefore $\gamma$ times its gain under the
original continuation and remains non-positive. Since $b(v)\geq1-\gamma$, consumption is at least
$(1-\gamma)^l$ and continuation utility at least $\theta_1(1-\gamma)$.
After date $\sigma$, consumption equals $b(v)^l\to c_\infty$. At each fixed
$v$, on $\{\sigma\leq v\}$, the Markov property gives:
\[
 |U_{T+v}-c_\infty^{1/l}u_{\rm aut}(I_{T+v})|
 \leq\theta_n\sup_{w\geq v}|b(w)-c_\infty^{1/l}|\ \text{a.s.}
\]
Since the rationals are countable, the bound holds
simultaneously at every rational $v\geq\sigma$ a.s. For any
$v\geq\sigma$, take rational dates decreasing to $v$. By right continuity of $U$ and $I$, the left-hand
side converges to its value at $v$, and the supremum on the right is bounded above by its value at
$v$. Thus, the bound holds for all $v\geq\sigma$ a.s. Its right-hand
side tends to zero because $b(w)\to c_\infty^{1/l}$ as $w\to\infty$.
When $\gamma=0$, resource exhaustion gives $b(v)=1$ at every date,
so the continuation is autarky.

Conversely, suppose that truthful consumption under a feasible
extension converges a.s.\ to a common constant $c_\infty$. Since
$\E[c_t]\leq1$ at a.e.\ date, we can choose deterministic dates
$t_n\uparrow\infty$ at which this inequality holds. 
Non-negativity and Fatou's lemma then give:
\[
 0\leq c_\infty
 =\E\!\left[\liminf_{n\to\infty}c_{t_n}\right]
 \leq\liminf_{n\to\infty}\E[c_{t_n}]
 \leq1 .
\]

\smallskip

\noindent\emph{(4)} When $c_\infty=0$, we have $\gamma=1$ and $b(v)=0$ for all $v$, so
the continuation assigns $X_v^R$. Under truth-telling, at every date
in $[T,T+\sigma)$ the agent receives positive consumption for the
remainder of the current interval, so continuation utility is also
positive. From $T+\sigma$ onward, all future consumption is zero.
Thus, both consumption and continuation utility become permanently
zero at $T+\sigma$, which is finite a.s. By part~(3), the fraction
for which this has occurred by $T+kD$, $k\geq1$, is:
\[
 \PP(\sigma\leq kD)=1-M_k=1-\pi_1p^{k-1}.
\]
\end{proof}

\subsection[Long-run consumption under rapid switching]{\texorpdfstring{\textbf{Long-run consumption under rapid switching}}{Long-run consumption under rapid switching}}

Under the contract in Proposition~\ref{th:gen-upper}, a higher report
raises current consumption and lowers the growth rate of the allocation
for as long as the agent maintains that report. The contract leaves
some of the endowment unused at sufficiently late dates. While allowing for unrestricted reporting, the following
corollary gives two ways to exhaust the endowment at every date while
preserving the fast-switching welfare bound. Multiplying all allocations
at each date by a common factor preserves the exponential decline of
individual consumption a.s. Adding a common amount in utility units
at each date keeps individual consumption bounded away from zero at
all sufficiently late dates.

\begin{corollary}\label{cor:fast-immiseration}
Fix an irreducible generator $Q$. For all sufficiently large $s/r$, the contract in
\eqref{eq:gen-multiplicative} admits the following two modifications.
Each preserves global incentive compatibility, exhausts the endowment
at every date, and yields a welfare loss relative to full information
of $O(r/s)$ as $s/r\to\infty$.

\begin{enumerate}
\item A deterministic rescaling of the allocation at each date gives
a contract under which truthful consumption, $c_t$, and right-continuous
truthful continuation utility $U_t$, are strictly positive at every
finite date a.s. and satisfy:
\[
 \lim_{t\to\infty}\frac{\log c_t}{t}=-l z_s,\ and \
 \lim_{t\to\infty}\frac{\log U_t}{t}=-z_s
 \ \text{a.s.}
\]
Here, $l z_s>0$ is the eigenvalue of $sQ+l\operatorname{diag}(d)$
with largest real part, where $d$ is given by \eqref{eq:gen-menu}.

\item A deterministic addition in utility units, common to all reports
at each date, strictly raises welfare relative to the original contract.
For each such pair $(r,s)$, there exist $\delta>0$ and $T<\infty$
such that, a.s., $c_t\geq\delta$ and $U_t\geq\delta$, for all $t\geq T$.
\end{enumerate}
\end{corollary}

The proof is in \hyperref[proof:fast-clearing]{Appendix~\ref*{app:welfare}}.
In part (1), the planner rescales all allocations at each date to
exhaust the endowment and verifies global reporting incentives under
the resulting allocation. In part (2), the planner distributes the
unused resources through a report-independent addition in utility
units. For each initial type, the addition raises the expected payoff
from every reporting strategy by the same amount.

The $O(r/s)$ welfare bound also holds uniformly over all common
long-run consumption levels, $c_\infty\in[0,1]$. For a given $(r,s)$,
choose $T$ so that $V_{s,l}-V_T\leq r/s$. Fix an optimum on $[0,T)$
and assign unit consumption under every report on a Borel null set
containing all dates before $T$ at which aggregate truthful consumption
differs from one. This preserves all reporting payoffs and exhausts
the endowment at every date before $T$. For each $c_\infty$, the
continuation constructed in the proof of Theorem~\ref{th:immval}(3)
exhausts the endowment at every date from $T$ onward and gives
$c_t\to c_\infty$ a.s. Each extension delivers welfare at least $V_T$,
so, by Proposition~\ref{th:gen-upper} with time measured in units
$\tau=rt$, its full-information welfare loss is bounded by:
\[
 F-V_T\leq F-V_{s,l}+r/s=O(r/s).
\]
The bound is independent of $c_\infty$.

\section{Conclusion}
\label{sec:conclusion}

We studied a continuous-time version of the insurance economy of \citet{AL} with any finite irreducible Markov process for private tastes. Under unrestricted reporting, bounded contracts of finite duration can attain welfare arbitrarily close to the infinite-horizon optimum while preserving global reporting incentives and respecting the endowment at a.e. date. Any contract satisfying those same constraints can follow a finite-horizon optimum. As the horizon grows, every feasible, incentive-compatible extension recovers the same optimal truthful allocation, consumption, and continuation utility in discounted norms. These limits involve a severe indeterminacy in what agents consume in the long run. Even among extensions that exhaust the endowment at a.e. date, individual consumption can converge a.s. to any prescribed common level between zero and one. In the binary economy with only upward misreports, the marginal-cost argument establishes a property of the exact optimum itself. It admits an implementation under which consumption and continuation utility both converge to zero a.s.

Persistence has an unambiguous welfare effect throughout the unrestricted economy. With the same distribution of needs and resources at every date, a faster transition process weakly raises the value of insurance. As transitions become rare, optimal consumption approaches the individual endowment. As they become frequent, the planner approaches full-information welfare with a loss of order at most $1/s$, and exactly that order if the highest taste can change directly to every other.

\clearpage
\appendix
{\Large\textbf{APPENDIX}\par}

\section{Existence and resource-price duality}
\label{app:duality}

Let $\mathcal H_l$ denote the space of $L^l(\nu)$ classes admitting a progressively measurable representative in the completed right-continuous natural filtration of $I$. For fixed $s$, unless another measure is specified, $L^l$ norms with no subscript refer to $\nu$ in what follows. Let:
\[
 \mathcal C_{\rm res}=\{a\in\mathcal H_l:\E|a_t|^l\leq1
                          \text{ for }m\text{-a.e. }t\}.
\]
Then $V_{s,l}=\sup_{a\in\mathcal C\cap\mathcal C_{\rm res}}W(a)$. The first Lemma describes the feasible set.

\begin{lemma}
\label{lem:fixed-cone}
$\mathcal C$ is a closed convex cone in $\mathcal H_l$.
If $a\in\mathcal C$ and $z\geq0$ is a deterministic element of
$L^l(m)$, then $a+z\in\mathcal C$.
The set $\mathcal C\cap\mathcal C_{\rm res}$ is weakly compact.
\end{lemma}

\begin{proof}
non-negative linear combinations of contracts preserve incentives. Adding
a deterministic $z$ to the utility index adds the same expected utility to
every strategy of a given initial type. To prove closure, let
$a^n\in\mathcal C$ converge to $a$ in $L^l(\nu)$, select implementing
contracts $A^n$, and, if needed, pass to a subsequence converging $\nu$-a.e. along
the truthful path. On every report history let $A=\liminf_n A^n$, with infinite
values replaced by zero. This is a measurable, non-anticipating contract that
implements the limiting truthful allocation once incentives are verified.
For each initial type $i$ and admissible $R$, Fatou's lemma implies:
\[
 J_i(A,R)\leq\liminf_n J_i(A^n,R)
 \leq\lim_n J_i(A^n,I)=J_i(A,I).
\]
The last equality follows from bounded tastes, $\pi_i>0$, and
$L^l(\nu)$ convergence. Convexity and norm closure imply weak closure.

For each $f\in L^\infty_+(m)$ the map
$a\mapsto\|f^{1/l}a\|_l^l$ is weakly lower semi-continuous.
Multiplying the datewise resource constraint $\E|a_t|^l\leq 1$ by
$f(t)$ and integrating gives $\|f^{1/l}a\|_l^l\leq\int f\,dm$,
for every $f\in L^\infty_+(m)$. For the converse, it suffices to
test indicator functions. Indeed, if $D=\{t:\E|a_t|^l>1\}$ had positive
$m$-measure, then choosing $f=\ind_D$ would give
$\int_D \E|a_t|^l\,dm(t)>m(D)$, contradicting the inequality. Thus $\mathcal C\cap\mathcal C_{\rm res}$ is weakly
closed in the unit ball of $\mathcal H_l$.
\end{proof}

The next Lemma discusses regularization by a resource price floor.

\begin{lemma}
\label{lem:fixed-regularization}
The original optimizer $a^*$ is the unique maximizer on
$\mathcal C\cap\mathcal C_{\rm res}$ of $Q_\zeta(a)=W(a)-\zeta\|a\|_l^l$.
The maximum equals $V_{s,l}-\zeta$.
\end{lemma}
\begin{proof}
For the constant price $p=\zeta$, the objective
$Q_\zeta(a)=\mathcal J_p(a)=W(a)-\zeta\|a\|_l^l$ is weakly upper
semicontinuous in the allocation $a$, since $W$ is weakly continuous
and $a\mapsto\|a\|_l^l$ is weakly lower semicontinuous. Hence
$Q_\zeta$ attains its maximum on the weakly compact set
$\mathcal C\cap\mathcal C_{\rm res}$.
For feasible $a$, let $z_t=1-\|a_t\|_{L^l(\PP)}$ on dates at which
the resource constraint holds and zero otherwise.
By Minkowski's inequality, $a+z$ is feasible, and Lemma~\ref{lem:fixed-cone}
preserves implementability. For $0\leq u\leq z_t$,
$\E(a_t+u)^{l-1}\leq\|a_t+u\|_{L^l(\PP)}^{l-1}\leq1$ at feasible dates.
Integrating the marginal resource cost and using $\pi\theta=1$ gives:
\[
 Q_\zeta(a+z)-Q_\zeta(a)\geq(1-l\zeta)\int z_t\,dm(t).
\]
The right-hand side is positive whenever there is slack on a set of positive
$m$-measure. Let $\widehat a$ maximize $Q_\zeta$. Since both $\widehat a$ and the welfare maximizer $a^*$ exhaust resources, their $l$th-power norms equal one. Thus,
\[
 V_{s,l}-\zeta=Q_\zeta(a^*)\leq Q_\zeta(\widehat a)
 =W(\widehat a)-\zeta\leq V_{s,l}-\zeta .
\]
Consequently, $\widehat a$ also maximizes $W$. Thus, the uniqueness in Proposition~\ref{prop:gen-exist} implies $\widehat a=a^*$ in $L^l(\nu)$.
\end{proof}

\begin{lemma}
\label{lem:power-cost-bounds}
For non-negative $f,g\in L^l(\nu)$, we have:
\[
 \begin{aligned}
 \|f-g\|_l^l &\leq \int B_l(f,g)\,d\nu
     &&\text{if } l\geq2,\\
 \|f-g\|_l^2 &\leq \frac{2}{l(l-1)}\|f+g\|_l^{2-l}
                      \int B_l(f,g)\,d\nu
     &&\text{if } 1<l<2.
 \end{aligned}
\]
\end{lemma}
\begin{proof}
For $l\geq2$ and $u,y\geq0$,
$|u^{l-1}-y^{l-1}|\geq|u-y|^{l-1}$. Integrating between $x$ and $y$
and multiplying by $l$ gives $B_l(x,y)\geq|x-y|^l$ for $x,y\geq0$.
Integration at $(x,y)=(f,g)$ gives the first bound.

For $1<l<2$ and $x,y>0$, we apply Taylor's formula with integral remainder
to $z\mapsto z^l$, expanding at $y$ and evaluating at $x$. Since
$(1-t)y+tx\leq x+y$ and $l-2<0$,
\[
 B_l(x,y)
 =l(l-1)(x-y)^2\int_0^1(1-t)\bigl((1-t)y+tx\bigr)^{l-2}\,dt
 \geq \frac{l(l-1)}{2}\frac{(x-y)^2}{(x+y)^{2-l}}.
\]
The bound extends to $x,y\geq0$ by continuity, with the quotient
defined as zero at $x=y=0$. H\"older's inequality with exponents
$2/l$ and $2/(2-l)$ gives:
\[
 \|f-g\|_l^2\leq\|f+g\|_l^{2-l}
                \int\frac{(f-g)^2}{(f+g)^{2-l}}\,d\nu .
\]
Applying the pointwise bound inside the integral proves the second inequality.
\end{proof}

\section{Recursive contracts and incentive verification}\label{app:inner}

Let $\bar\lambda:=\max_j\lambda_j$, $\theta_{\min}:=\min_i\theta_i$, and $\pi_{\min}:=\min_i\pi_i$. All continuation cost calculations start discounting at the entry date. The next Proposition concerns the plan up to a subsequent transition.

\begin{proposition}
\label{prop:inner-RIRM}
Every $(a,x,K)\in\mathcal A_j(u)$ satisfies, for all $v\geq0$, the RIRM identity:
\begin{equation}\label{eq:inner-path-budget}
 e^{-rv}\pi x(v)+\int_0^v re^{-rz}a(z)\,dz
       +\int_{[0,v]}e^{-rz}\pi\,dK(z)=\pi u.
\end{equation}
Consequently, for every coordinate $i$,
\begin{equation}\label{eq:inner-state-bound}
 0\leq x_i(v)\leq e^{rv}\frac{\pi u}{\pi_i}.
\end{equation}
\end{proposition}

\begin{proof}
Fix $(a,x,K)\in\mathcal A_j(u)$. Since $\pi G=0$, multiplying
\eqref{eq:inner-state} by the invariant distribution $\pi$ eliminates
the transition term. Since $\pi\theta=1$, the
Stieltjes product rule on $(0,\infty)$ gives:
\[
 d\bigl(e^{-rz}\pi x(z)\bigr)
 =e^{-rz}\bigl(\pi\,dx(z)-r\pi x(z)\,dz\bigr)
 =-re^{-rz}a(z)\,dz-e^{-rz}\pi\,dK(z).
\]
Integrating over $(0,v]$, at entry, \eqref{eq:inner-state} gives
$x(0)=u-K(0)$, and $K(0-)=0$ makes $K(0)$ the mass of $dK$ at
zero. Including this mass in the integral over $[0,v]$ gives
\eqref{eq:inner-path-budget} for every $v\geq0$.

Both integrals in \eqref{eq:inner-path-budget} are non-negative. Thus,
$e^{-rv}\pi x(v)\leq\pi u$. Since $x(v)\geq0$, each coordinate
satisfies $0\leq\pi_i x_i(v)\leq\pi x(v)$. Dividing by $\pi_i>0$
gives \eqref{eq:inner-state-bound}.
\end{proof}

Lemma~\ref{lem:conditional-selection} gives a measurable choice of
continuation strategies whose payoffs approximate the value at each
reported history. This allows a profitable deviation on a set of histories
of positive probability to be used in the ex ante incentive constraint.

Before the agent chooses the report at date $t$, the reported history
consists of $t$ and the reports on $[0,t)$. After the choice,
the reported history also includes the report at $t$.
For regular histories, each space is a countable disjoint union of
Borel sets of ordered dates indexed by finite report sequences.
It is therefore a standard Borel space, and restriction and extension of
histories are Borel measurable.

Let $D_E:=D([0,\infty),E)$ and let
$\Omega:=D_E\times D_E$, with coordinates $(I,R)$.
This is a standard Borel space. A probability $\Pi$ is a
\emph{compatible reporting law from $i$} if $\Pi(I_0=i)=1$ and
\begin{equation}\label{eq:selection-martingale}
 f(I_t)-f(I_0)-\int_0^t(Gf)(I_v)\,dv
\end{equation}
is a martingale for the joint canonical filtration $(\mathcal F^{I,R}_t)$, for every
$f:E\to\mathbb R$. Denote these laws by $\mathcal P_i$.
Given the reported history before the current report is chosen, the
regular admissible continuation laws for true type $i$ form the set $\mathcal P_i$.
Once the reported history includes the current report $j$, the continuation
must begin with $R_0=j$, so the admissible set is
$\mathcal P_{ij}:=\{\Pi\in\mathcal P_i:\Pi(R_0=j)=1\}$.

\begin{lemma}\label{lem:conditional-selection}
Fix a non-negative Borel measurable non-anticipating contract and an initial true
type $i$. For a regular reported history $h$ ending at date $t$, let
$\mathcal P_i^h=\mathcal P_i$ if the date-$t$ report is still to be
chosen, and let $\mathcal P_i^h=\mathcal P_{ij}$ if $h$ includes
the date-$t$ report $j$. For each continuation path $R$, let $\bar R$
agree with $h$ before $t$ and satisfy $\bar R_{t+v}=R_v$, for $v\geq0$.
Define:
\[
\begin{aligned}
 g^h(I,R) &:= \int_0^\infty re^{-rv}\theta_{I_v}
                  a^{\bar R}(t+v)\,dv,
 \ J^h(\Pi) := \int g^h(I,R)\,d\Pi, \ and \\
 V_i^h &:= \sup_{\Pi\in\mathcal P_i^h} J^h(\Pi).
\end{aligned}
\]
\begin{enumerate}
\item The graph of $h\mapsto\mathcal P_i^h$ is a Borel set, $(h,I,R)\mapsto g^h(I,R)$ is Borel measurable, and $h\mapsto V_i^h$ is upper semianalytic. For every
$\varepsilon>0$ and $0<M<\infty$, there is a universally measurable
selector $h\mapsto \Pi^h\in\mathcal P_i^h$ satisfying
$J^h(\Pi^h)\geq\min\{V_i^h,M\}-\varepsilon$.

\item The laws in $\mathcal P_i^h$ are exactly those induced by
privately randomized, non-anticipating regular reporting strategies
from $h$. Compatibility is preserved under conditioning at joint
stopping times and under continuation by a measurable compatible
kernel that respects the state and report at the stopping time.

\item For every Borel probability $\mu$ on reported histories,
\[
 V_i^h=\operatorname*{ess\,sup}_{K}J^h(K^h)
 \qquad \mu\text{-a.e.},
\]
where $K$ ranges over Borel measurable kernels $h\mapsto K^h$ satisfying
$K^h\in\mathcal P_i^h$. Consequently, if $J^h(K^h)\leq b^h$
$\mu$-a.e. for each such $K$, then outside a single $\mu$-null set,
$J^h(\Pi)\leq b^h$ for every $\Pi\in\mathcal P_i^h$, for any
measurable bound $h\mapsto b^h$.
\end{enumerate}
\end{lemma}

\begin{proof}
\emph{(1)} For each $k\in E$, let $M^k$ be the process in
\eqref{eq:selection-martingale} with $f=\ind_{\{k\}}$. It suffices
to require $\E_{\Pi}\!\left[\ind_C(M_t^k-M_s^k)\right]=0$
for rational $0\leq s<t$ and cylinder events $C$ determined by
$(I_u,R_u)$ at finitely many rational dates $u\leq s$. At rational
$s$, these cylinders generate the joint canonical $\sigma$-field
$\mathcal F^{I,R}_s$ by right continuity of the coordinate paths. The
monotone class theorem extends the identity to every
$C\in\mathcal F^{I,R}_s$. For arbitrary $s<t$, take rational
$s_n\downarrow s$ and $t_n\downarrow t$, with $s_n<t_n$. Since
$\mathcal F^{I,R}_s\subseteq\mathcal F^{I,R}_{s_n}$ and $M^k$ is right-continuous
and bounded on finite intervals, bounded convergence gives the
identity at $s,t$. Linearity yields the claim for every
$f:E\to\mathbb R$. These countably
many tests and the initial-state and report restrictions define Borel sets
of pairs $(h,\Pi)$, which proves the graph assertion. Borel measurability of
contract evaluation and integration of non-negative Borel measurable functions give
joint measurability of $(h,I,R)\mapsto g^h(I,R)$ and $(h,\Pi)\mapsto J^h(\Pi)$. For each $c\in\mathbb R$, the set
$\{h:V_i^h>c\}$ is the projection of the feasible graph intersected
with $\{(h,\Pi):J^h(\Pi)>c\}$, hence is (real) analytic. Applying the measurable selection
theorem of \citet{ShreveBertsekas1979} to $(h,\Pi)\mapsto\min\{J^h(\Pi),M\}$ gives the
desired selector.

\smallskip

\emph{(2)} Independent private randomization and non-anticipation
preserve the true-jump intensities in the joint filtration.
Conversely, fix a compatible law $\Pi$. At entry, the agent uses
private randomization to choose each report $j\in E$ with probability
$\Pi(R_0=j)$. If the reported history already specifies the current
report, $\Pi$ assigns probability one to that report. Conditional on a finite joint history ending
in true state $k$, let $S(v)$ be the probability of no joint jump
through elapsed time $v$, and let $L(dv)$ be the conditional law
of the next jump time restricted to report-only jumps. Since the taste leaves its current state at the prescribed rate, the conditional survival function satisfies:
\[
 -dS(v)=\lambda_k S(v-)\,dv+L(dv).
\]
Thus, $e^{\lambda_k v}S(v)$ is a survival function, allowing mass at
infinity. Draw a prospective report time with this survival function
independently of the next true jump. The earlier event has survival
$S$. Its true-jump measure to state $j\ne k$ is
$S(v-)g_{kj}\,dv$, and its report-only measure is $L(dv)$. At the event time, the agent draws their report from its conditional
distribution under $\Pi$, given the preceding joint history, the elapsed
time, and whether the taste changed. If it did, the agent also
conditions on the newly observed taste.
Regular conditional mark kernels on these standard Borel spaces can be chosen to be jointly measurable in the joint history and $\Pi$. Iteration reproduces $\Pi$, since regular paths
have finitely many jumps on compact intervals. Let $\tau$ be a stopping time for the joint filtration. For each
state $k$, rational $0\leq s<t$, and bounded
$\mathcal F^{I,R}_{\tau+s}$-measurable $Z$, by the optional stopping theorem on $\{\tau<\infty\}$, first restricting the argument to $\{\tau\leq n\}$ and then letting
$n\to\infty$:
\[
 \E_{\Pi}\!\left[Z(M^k_{\tau+t}-M^k_{\tau+s})
       \mid\mathcal F^{I,R}_\tau\right]=0.
 \]
Take $Z$ to be each cylinder
indicator from part~(1), evaluated on the path starting at $\tau$.
Since these tests are countable, the conditional continuation law
satisfies all of them outside a single null set and is therefore
compatible.

Conversely, let a measurable compatible kernel continue the process
from its state and report at $\tau$. For $s<t$, test the increment of
$M^k$ against a bounded $\mathcal F^{I,R}_s$-measurable variable.
The portion up to $\tau$ has expectation zero by the stopped
martingale identity. For the remaining portion, condition on the
history through $\tau$. On $\{\tau\leq s\}$ the test depends on the
continuation only through elapsed time $s-\tau$, and the kernel's
martingale identity applies between $s-\tau$ and $t-\tau$. On
$\{s<\tau<t\}$ the test is already known at $\tau$, and the same
identity applies from entry to $t-\tau$. This proves compatibility.

\smallskip

\emph{(3)} At each $h$, every feasible kernel has payoff at most $V_i^h$.
For the reverse inequality, use the measurable selection result in
part~(1) of the Lemma. For each integer $n\geq1$, taking $M=n$ and
$\varepsilon=1/n$ gives a universally measurable selector
$h\mapsto \Pi_n^h\in\mathcal P_i^h$ such that $J^h(\Pi_n^h)\geq \min\{V_i^h,n\}-\frac{1}{n}$, for every regular reported history $h$.
For fixed $\mu$, let $h\mapsto K_n^h$ be a Borel measurable $\mu$-version of $h\mapsto \Pi_n^h$. Since the feasible graph is a Borel set, $\{h:K_n^h\notin\mathcal P_i^h\}$ is a Borel set
and $\mu$-null. On this set, use truth-telling if no entry report has been fixed. For a fixed entry $j$, use $R_v=j$ until the first true transition and truthful reporting thereafter. This is also admissible under the restriction \eqref{eq:imm-report} at every permitted entry $(i,j)$.

Outside a single $\mu$-null set, $K_n^h=\Pi_n^h$, for every $n$. Thus,
\[
 \min\{V_i^h,n\}-1/n \leq J^h(K_n^h) \leq V_i^h.
\]
Hence, $J^h(K_n^h)\to V_i^h$ in $[0,\infty]$. Since $V_i^h$ bounds every feasible kernel payoff at $h$, this proves the essential-supremum
identity. Any measurable upper bound $b$ on these payoffs therefore
satisfies $V_i^h\leq b^h$ for $\mu$-a.e. $h$. At every such history $h$,
$J^h(\Pi)\leq b^h$, for all $\Pi\in\mathcal P_i^h$.
\end{proof}

Lemma~\ref{lem:conditional-selection} considers regular reporting
strategies. The next Lemma shows why a payoff bound verified for these
strategies also applies to every admissible deviation.

\begin{lemma}\label{lem:regular-report-comparison}
Fix a regular reported history and a non-negative continuation contract,
$A$. Let $\widetilde A$ agree with $A$ on regular reported histories
and assign zero on irregular histories. Under truth-telling the two
contracts give the same allocation a.s., hence, the same expected
utility and expenditure. Under any deviation, replacing $A$ by
$\widetilde A$ weakly reduces expected utility.

Suppose the agent's true type at entry is $i$. Let $\mathcal R$ be the set of admissible
continuation strategies, with $R_0=j$ if the entry report $j$ has
already been made, and let $\mathcal R^{\rm reg}$ be the regular strategies
in $\mathcal R$. For every $H\in(0,\infty]$,
\[
 \sup_{R\in\mathcal R}
 \E_i\int_{[0,H)}\theta_{I_v}\widetilde A^R(v)\,dm(v)
 =
 \sup_{R\in\mathcal R^{\rm reg}}
 \E_i\int_{[0,H)}\theta_{I_v}\widetilde A^R(v)\,dm(v).
\]
The equality also holds under \eqref{eq:imm-report} for every
admissible entry type and report.
\end{lemma}

\begin{proof}
Truthful histories are regular a.s., and assigning zero on irregular
histories can only reduce a non-negative allocation. This proves the
first assertion.

Fix $R\in\mathcal R$. Set $T_0=0$. Whenever $T_m<\infty$, let:
\[
 j_m=R_{T_m},\
 T_{m+1}=\inf\{v>T_m:R_v\ne j_m\}.
\]
Set $\inf\varnothing=\infty$ and keep subsequent times infinite once
infinity is reached. Since $R$ is progressively measurable and $j_m$ is
measurable at $T_m$, each $T_{m+1}$ is a stopping time. If a finite infimum is not attained, the report
at that time is still $j_m$ and the next time repeats.

For $N\geq1$, let $R^N$ agree with $R$ before $T_N$ and, if
$T_N<\infty$, define $R^N_v$ for $v\geq T_N$ to be $R_{T_N}$
under unrestricted reporting and $\max\{R_{T_N},I_v\}$ under
\eqref{eq:imm-report}. Before $T_N$ the report is
$j_m$ on each nonempty interval $[T_m,T_{m+1})$, $m<N$. Thus, $R^N$
is adapted and regular, satisfies the applicable reporting restriction,
and retains the entry report even if $T_N=0$.

Let $T_\infty=\lim_N T_N$. If $t>T_\infty$, the reported history
on $[0,t)$ is irregular. Indeed, a regular history on that interval
has only finitely many changes, each attained at a distinct date,
so the recursively defined times cannot accumulate or repeat before
$t$. Hence, $\widetilde A^R(t)=0$ for $t>T_\infty$. At every date $v<T_N$, the strategies $R$ and $R^N$ generate the
same reported history through $v$, so
$\widetilde A^R(v)=\widetilde A^{R^N}(v)$. Since $R^N$ is regular,
the finite-history representation makes this common allocation
measurable on $[0,T_N)$. The single date $T_\infty$, when
finite, has zero $m$-measure. Nonnegativity and monotone convergence
therefore give:
\[
\begin{aligned}
 \E_i\int_{[0,H)}\theta_{I_v}\widetilde A^R(v)\,dm(v)
 &=\lim_{N\to\infty}
   \E_i\int_{[0,H\wedge T_N)}
          \theta_{I_v}\widetilde A^R(v)\,dm(v)\\
 &\leq \sup_{R'\in\mathcal R^{\rm reg}}
   \E_i\int_{[0,H)}\theta_{I_v}\widetilde A^{R'}(v)\,dm(v).
\end{aligned}
\]
The upper bound is the same for every $R\in\mathcal R$. Taking the
supremum over these strategies shows that the maximal
expected payoff over $\mathcal R$ is at most the supremum over
$\mathcal R^{\rm reg}$. Conversely, every regular strategy is
admissible, so its payoff is bounded by the supremum over $\mathcal R$.
Taking the supremum over regular strategies gives the opposite
inequality, hence the desired equality.
\end{proof}

We employ the continuation notation of Section~\ref{sec:inner-solution}
for $\widetilde A$. When the history $h$ includes the current report
$j$, Lemma~\ref{lem:regular-report-comparison} gives
$V_i^h=U_{ij}(A_j^h)$. For $v>0$, let $h_v$ denote the history after
report $j$ has been maintained for $v$ units of time and before the
report at the new date is chosen, and let $\mu_m$ be the law of the truthful
history through the $m$th taste transition, including the report at that
transition. For $m=0$, we use the history through the initial report.
The initial type is fixed in a continuation problem and has law $\pi$
in the planner's initial problem. At a history ending in $j$, the
conditional density of a transition to $k\ne j$ at elapsed time $v$ is
$e^{-\lambda_jv}g_{jk}$, where $\lambda_j=-g_{jj}$. The joint measure is given by:
\begin{equation}\label{eq:selection-child-law}
 \mu_m(dh)e^{-\lambda_jv}g_{jk}\,dv .
\end{equation}

\begin{lemma}
\label{lem:inner-canonical}
Suppose that under $A$ the entry report equals the true entry state,
the conditional cost of truthful continuation is finite, and
truth-telling is optimal among admissible strategies that retain the
entry report. In what follows, continuation payoffs are those induced
by $\widetilde A$, which agrees with $A$ on regular reported histories
and assigns zero consumption on irregular histories.

For every $m$, at $\mu_m$-a.e. reported history $h$,
let: $t$ be its date, $j$ be the current true state and report, and
$a(v)$ be the utility index along the continuation
with no further report change. There is a non-negative,
right-continuous vector $x$ with the following properties:
\begin{enumerate}
\item The coordinate $x_j(v)$ equals truthful continuation
utility conditional on no true transition before elapsed
time $v$, for every $v\geq0$, and is locally absolutely
continuous. Every other coordinate is locally of bounded
variation.
\item For every finite vector $u$ satisfying
$u_i\geq V_i^h$, for all $i$, and $u_j=V_j^h$, there is a
right-continuous, component-wise non-decreasing, locally finite
$K$, with $K_j\equiv0$ and $K(0)=u-x(0)$, such that
$(a,x,K)\in\mathcal A_j(u)$.
\item For every $k\ne j$ with $g_{jk}>0$, at Lebesgue-a.e. elapsed time $v$, $i\in E$:
\[
 J_k(A_k^{h_v},I)=x_k(v),\ and \
 U_{ik}(A_k^{h_v})\leq x_i(v).
\]
Thus, the continuation after that report is feasible for the
problem defining $\widetilde C_k(t+v,x(v))$.
\end{enumerate}
Fix $\widetilde A$. For each $m$, there is a
single $\mu_m$-null set of entry histories outside which parts~(1)
and~(2) hold. For each history outside this set, there is a single
Lebesgue-null set of elapsed times outside which part~(3) holds for
every $k\ne j$ with $g_{jk}>0$. Both null sets can be chosen
independently of the true type and the admissible continuation
reporting strategy.
\end{lemma}

\begin{proof}
\emph{(1)} Fix $m$. At $\mu_m$-a.e. entry history $h$, conditional
truthful cost is finite. The price floor and H\"older's inequality
then imply finite truthful continuation utility. Since the probability
of no taste transition is bounded away from zero on each bounded
interval, $a\in L^l_{\mathrm{loc}}$ along the continuation with
unchanged report $j$.

Let $T_j(z)$ be truthful continuation utility conditional on no taste
transition before elapsed time $z$. Parts~(1) and~(2) of
Lemma~\ref{lem:conditional-selection} imply that
$T_j(0)=V_j^h$ for $\mu_m$-a.e. $h$. Otherwise, a strict gain on a set
of positive measure would permit a measurable choice of improving
continuations on a positive-measure subset. Following the selected
continuation there and reporting truthfully elsewhere would then violate
incentive compatibility. The same argument applies at an independently
sampled elapsed time with density $e^{-z}$. Let $H_m$ be the truthful entry history at $\tau_m$, $j(h)$ be
the state at entry history $h$, and $Z$ be the independently
sampled elapsed time, with density $e^{-z}$ on $(0,\infty)$.
Conditional on $H_m=h$, the probability of no taste transition in
the next $z$ units of time is $e^{-\lambda_{j(h)}z}$. Hence, for
every measurable set $B$ of entry histories and elapsed times, we have:
\[
 \PP\bigl((H_m,Z)\in B,\ \tau_{m+1}-\tau_m>Z\bigr)
 =\int_B e^{-(1+\lambda_{j(h)})z}\,\mu_m(dh)\,dz .
\]
Since the density is strictly positive for every finite $z>0$, the
joint measure restricted to the event of no intervening transition
has the same null sets as $\mu_m(dh)\,dz$. Thus, for $\mu_m$-a.e. $h$,
$T_j(z)=V_j^{h_z}$ for a.e. $z>0$. In {\bfseries\boldmath what} follows, we fix such a history.

A type-$j$ agent can use private randomization to reproduce the
report-path law of any type-$i$ continuation, respecting the entry
report whenever it is fixed. The induced consumption path has the
same law. Bounding tastes above and below implies:
\begin{equation}\label{eq:inner-type-specific-bound}
 V_i^{h_z}\leq
 \frac{\theta_{\max}}{\theta_{\min}}V_j^{h_z},
 \ and \
 V_i^h\leq
 \frac{\theta_{\max}}{\theta_{\min}}V_j^h .
\end{equation}
In particular, all entry values are finite. Let $V^{h_z}$ and $V^h$
be the vectors of these values over true types. At $h_z$ the agent
may retain report $j$ for another $d>0$ and then choose a continuation
for each possible true state. Taking the supremum over these choices
gives, component-wise,
\begin{equation}\label{eq:inner-delay}
 V^{h_z}\geq
 \int_0^d re^{-ry}e^{Gy}\theta\,a(z+y)\,dy
       +e^{-rd}e^{Gd}V^{h_{z+d}} .
\end{equation}
At entry, each true type $i$ can retain report $j$ over the interval
in \eqref{eq:inner-delay} and then choose a continuation strategy.
Hence $V_i^h$ is at least the $i$th component of the right-hand side
of \eqref{eq:inner-delay} evaluated at $z=0$. Since $(e^{Gd})_{ii}\geq e^{-\lambda_i d}$, the function
$z\mapsto e^{-(r+\lambda_i)z}V_i^{h_z}$ is non-increasing on
$(0,\infty)$ and bounded above by $V_i^h$. Hence, for $z\geq0$,
$x_i(z):=\lim_{y\downarrow z}V_i^{h_y}$
is non-negative, right-continuous, and locally of bounded variation,
with $x_i(0)\leq V_i^h$. For $z>0$, it equals $V_i^{h_z}$ except
at countably many dates.

For each $k$ with $g_{jk}>0$, let $b_k(y)=J_k(A_k^{h_y},I)$ be
utility under truthful revelation after reporting $k$ at elapsed time $y$.
Conditioning on the first subsequent taste transition gives:
\[
 T_j(z)=\int_z^\infty e^{-(r+\lambda_j)(y-z)}
 \left[r\theta_j a(y)+\sum_{k:g_{jk}>0}g_{jk}b_k(y)\right]dy .
\]
The integrand in brackets is non-negative, so $T_j(0)<\infty$
implies that $T_j$ is locally absolutely continuous. Since $T_j$
and $x_j$ agree a.e. and both are right-continuous, they agree
at every $z\geq0$.

\smallskip

\emph{(2)} For an entry vector $u$ as in the statement of the Lemma, let:
\[
 K(v):=u-x(v)+\int_0^v
       \bigl[(rI_n-G)x(y)-r\theta a(y)\bigr]\,dy .
\]
Then $K$ is right-continuous and $K(0)=u-x(0)\geq0$. To see that
$K$ is component-wise non-decreasing, fix $0\leq s<t$. For each
$d>0$, the values in \eqref{eq:inner-delay} can be replaced by
$x(z)$ and $x(z+d)$ for a.e. $z$. Subtracting $e^{-rd}e^{Gd}x(z+d)$ from both sides of
\eqref{eq:inner-delay}, integrating over $z\in[s,t]$, and dividing by $d$ gives:
\[
\begin{aligned}
 \int_s^t \frac{x(z+d)-x(z)}{d}\,dz
 &\leq \frac{I_n-e^{-rd}e^{Gd}}{d}\int_s^t x(z+d)\,dz \\
 &\quad-\frac{1}{d}\int_0^d re^{-ry}e^{Gy}\theta
                      \left(\int_s^t a(z+y)\,dz\right)dy .
\end{aligned}
\]
The left side in the above expression is the difference between the averages of $x$ on
$[t,t+d]$ and $[s,s+d]$, so it tends to $x(t)-x(s)$ by right
continuity. On the right, the matrix quotient tends to $rI_n-G$.
Local integrability of $x$ and $a$ ensures that their integrals
over $[s+y,t+y]$ tend to those over $[s,t]$ as $y\downarrow0$.
Thus, component-wise, we have:
\[
 x(t)-x(s)
 \leq \int_s^t \bigl[(rI_n-G)x(z)-r\theta a(z)\bigr]\,dz .
\]
By the definition of $K$, this implies $K(t)\geq K(s)$.

At $h_z$, a type-$k$ agent can report $k$ and then report truthfully.
Hence $b_k(z)\leq V_k^{h_z}=x_k(z)$, for a.e. $z$. Since $x_j=T_j$,
the first-transition formula in part~(1) gives:
\[
 K_j'(z)=\sum_{k:g_{jk}>0}g_{jk}\bigl[b_k(z)-x_k(z)\bigr]
 \leq0 \ \text{a.e.}
\]
But $K_j$ is locally absolutely continuous and non-decreasing, and
$K_j(0)=u_j-T_j(0)=0$. Thus, $K_j\equiv0$. The definition of $K$
then implies \eqref{eq:inner-state}, so $(a,x,K)\in\mathcal A_j(u)$.

\smallskip

\emph{(3)} Each summand in the formula for $K_j'$ is non-positive
and their sum is zero a.e. Hence, for every $k$ with $g_{jk}>0$, we have:
\[
 J_k(A_k^{h_z},I)=b_k(z)=x_k(z),\ \text{for a.e. }z.
\]
At the same history $h_z$, any true type $i$ can report $k$ and
use any admissible continuation retaining that report. By the
pointwise definition of $V_i^{h_z}$,
$U_{ik}(A_k^{h_z})\leq V_i^{h_z}$, for every $z>0$. Hence,
$U_{ik}(A_k^{h_z})\leq x_i(z)$, for a.e. $z$. Together, these
imply the feasibility of $\widetilde C_k(t+z,x(z))$.

Since
the state space is finite and the value bound already covers every
continuation strategy, the exceptional dates can be chosen jointly for all $i,k$. The right limits defining $x$ may be taken
along rational dates, so they are jointly universally measurable
in $(h,z)$. For $\mu_m$-a.e.\ entry history $h$, the truthful promise identity
and all continuation bounds in part~(3) hold at Lebesgue-a.e.\
elapsed time $z$. By Fubini's theorem, the exceptional pairs $(h,z)$
form a null set under $\mu_m(dh)\,dz$. Since the joint transition
measure in \eqref{eq:selection-child-law} has a density with respect
to this product measure, the next truthful transition falls in that
set with probability zero. Taking the countable union over $m$ shows
that the identity and bounds hold at every truthful transition a.s.
\end{proof}

Lemma~\ref{lem:inner-operator} shows that each step of the cost
recursion admits a measurable choice of minimizing plans whenever
the cost is finite. It also shows that the iterates increase from
the initial lower bound and remain below the cost of any
implementing contract.

\begin{lemma}\label{lem:inner-operator}
For every $j\in E$ and $N\geq0$, the following hold.
\begin{enumerate}
\item[(1)] For each fixed $t$, $C_j^N(t,\cdot)$ is non-negative and
lower semi-continuous. Whenever $C_j^{N+1}(t,u)<\infty$, the infimum
defining it is attained.

\item[(2)] The function $C_j^N$ is jointly Borel measurable in
$(t,u)$. On the set where $C_j^{N+1}$ is finite, a minimizing plan
can be selected as a Borel function of $(t,u)$, with allocation and
state paths jointly Borel measurable in $(t,u,v)$.

\item[(3)] For each fixed $t$, $C_j^N(t,\cdot)$ is convex,
homogeneous of degree $l$ under positive rescaling, and non-increasing
in each $u_i$, with $i\ne j$.

\item[(4)] Recall that $\kappa:=\zeta/\theta_{\max}^{\,l}$, where
$\zeta$ is the resource-price floor and
$\theta_{\max}:=\max_i\theta_i$. Then:
\begin{equation}\label{eq:inner-monotone}
 \kappa u_j^l=C_j^0(t,u)\leq C_j^1(t,u)\leq\cdots
 \leq\widetilde C_j(t,u).
\end{equation}
\end{enumerate}
\end{lemma}

\begin{proof}
Fix $j$. Let $r_j=r+\lambda_j$ and $m_j(dv)=e^{-r_jv}\,dv$.
For parts~(1)--(3), we consider one application of $\mathcal B_p$ to
non-negative, jointly Borel measurable functions $\widehat C_k$ that
are lower semi-continuous in the state argument. We denote the objective
in \eqref{eq:inner-Bellman} by $\Phi_j^{\widehat C}$.

\smallskip

\emph{(1) Lower semi-continuity and attainment.}
We represent $K$ by the vector of locally finite measures $\xi=dK$,
so that $K(v)=\xi([0,v])$. Using $M=rI_n-G$, the state equation gives:
\[
 x(v)=e^{Mv}u
      -r\int_0^v e^{M(v-z)}\theta a(z)\,dz
      -\int_{[0,v]}e^{M(v-z)}\,\xi(dz).
\]
The state is right-continuous and locally of bounded variation.
For $a\geq0$, $\xi\geq0$, and $\xi_j=0$, admissibility is equivalent
to $x(v)\geq0$ for every $v\geq0$. Recall that $\xi_i=dK_i$ is the measure recording reductions in
type $i$'s continuation utility bound. Its atom $\xi_i(\{0\})$
is the reduction at entry, leaving $x_i(0)=u_i-\xi_i(\{0\})$.
Thus, $x_i(0)\geq0$ holds precisely when $\xi_i(\{0\})\leq u_i$.

Fix $t$. For admissible plans with $\pi u\leq M_u$ and
$\Phi_j^{\widehat C}\leq b<\infty$, the price floor and
\eqref{eq:inner-path-budget} imply:
\[
 \|a\|_{L^l(m_j)}^l\leq\frac{b}{r\zeta},\
 \int_{[0,\infty)}e^{-rv}\pi\,\xi(dv)\leq M_u,\ and \
 0\leq x_i(v)\leq e^{rv}M_u/\pi_i .
\]
Thus, if $u^m\to u$ and the objectives are bounded, a subsequence
satisfies $a^m\rightharpoonup a$ in $L^l(m_j)$ and
$\xi_i^m\to\xi_i$ vaguely for every $i$. Here we use reflexivity
of $L^l(m_j)$ and the uniform bounds on the mass of each $\xi_i^m$
on compact intervals. The limits satisfy: $a\geq0$, $\xi\geq0$, and
$\xi_j=0$. Fix $v>0$ such that $\xi_i(\{v\})=0$, for every $i$. Since
$m_j(dz)=e^{-r_jz}\,dz$, each coordinate of
\[
 z\longmapsto
 \ind_{[0,v]}(z)e^{r_jz}e^{M(v-z)}\theta
\]
belongs to $L^{l/(l-1)}(m_j)$. Thus, $a^m\rightharpoonup a$ in
$L^l(m_j)$ implies convergence of the allocation integral in the
state formula. Each entry of the measure kernel
$\ind_{[0,v]}(z)e^{M(v-z)}$ is bounded, has compact support, and
is continuous except possibly at $v$. Since $\xi_i(\{v\})=0$,
vague convergence of $\xi_i^m$ to $\xi_i$ gives convergence of its
integral against this kernel. Together with $u^m\to u$, this proves
$x^m(v)\to x(v)$ component-wise.

Each $\xi_i$ has at most countably many atoms. Hence, $x(v)\geq0$
outside a countable set. For
any $v\geq0$, choose $v_k\downarrow v$ outside that set. Right
continuity then gives $x(v)=\lim_k x(v_k)\geq0$.

Since $p$ is bounded, multiplication by $p(t+\cdot)^{1/l}$ is a
bounded linear map on $L^l(m_j)$. Weak lower semi-continuity of the
norm therefore gives the lower bound for the running cost along the
subsequence. For each $k$ with $g_{jk}>0$, the convergence $x^m(v)\to x(v)$
and lower semi-continuity in the state imply
$\widehat C_k(t+v,x(v))\leq\liminf_m\widehat C_k(t+v,x^m(v))$,
for a.e.\ $v$. Since the continuation costs are non-negative,
Fatou's lemma gives:
\[
 \int_0^\infty \sum_{k:\,g_{jk}>0}
 g_{jk}\widehat C_k(t+v,x(v))\,dm_j(v)
 \leq
 \liminf_{m\to\infty}
 \int_0^\infty \sum_{k:\,g_{jk}>0}
 g_{jk}\widehat C_k(t+v,x^m(v))\,dm_j(v).
\] 
Fix $t$ and let $V(u):=(\mathcal B_p\widehat C)_j(t,u)$. Let
$u^m\to u$. To prove lower semi-continuity, it suffices to consider
$L:=\liminf_m V(u^m)<\infty$. Pass to a subsequence (relabeled by
$m$), along which $V(u^m)$ is finite and converges to $L$. For each
$m$, choose a plan in $\mathcal A_j(u^m)$ with cost at most
$V(u^m)+1/m$. These costs converge to $L$. By the compactness
argument above, there is a further subsequence that converges to a plan in
$\mathcal A_j(u)$, and the lower bounds for the running and
continuation costs imply that its cost is at most $L$. Hence
$V(u)\leq L$.

If $V(u)<\infty$, we can apply the same argument to the constant sequence,
$u^m=u$. The limiting plan has cost at most $V(u)$ and, by
feasibility, at least $V(u)$. It therefore attains the infimum.
Finally, $V(u)\geq0$ because both terms in the objective are
non-negative.

\smallskip

\emph{(2) Measurability and selection.}
Let $q:=l/(l-1)$ and choose a countable norm-dense family
$(\varphi_m)$ in $L^q(m_j)$. We identify $a\in L^l(m_j)$ with its
coordinates $(\int a\varphi_m\,dm_j)_m$ in $\mathbb R^{\mathbb N}$.
These coordinates separate points and, on each closed norm ball,
give a homeomorphism from the weak topology onto a compact image.
The full image is Borel since it is a countable union of such
images. For the measures $\xi_i$, we employ the Polish space of non-negative
locally finite Radon measures on $[0,\infty)$ with the vague topology.
Fix $(t,u)$ and a finite cost bound $b$. By part~(1), every sequence
of feasible pairs $(a,\xi)$ with cost at most $b$ has a subsequence
converging to a feasible pair whose cost is also at most $b$. Since
the product topology is metrizable, this sublevel set is compact.

A jointly Borel representative of $a(v)$ is obtained by taking the
finite limit of $n\int_v^{v+1/n}a(z)\,dz$, where it exists, and zero
elsewhere. Each average is Borel in $(a,v)$, and the Lebesgue
differentiation theorem gives agreement with $a$ a.e. The state
formula is then Borel in $(u,a,\xi,v)$. By right continuity, $x(v)\geq0$, for every $v\geq0$, if and only if
this inequality holds at every non-negative rational, $v$. Since the
reconstructed state is Borel measurable, these countably many
conditions, together with $a\geq0$ and $\xi_j=0$, define a Borel
feasible graph. On this graph, the integrand in
\eqref{eq:inner-Bellman} is non-negative and jointly Borel measurable
in the entry data, the plan, and $v$. Integration over $v$ therefore
yields a Borel measurable objective.

For each rational $b$ and fixed entry data $(t,u)$, the set of feasible plans with cost strictly less than $b$ is the union, over integers $m\geq1$, of the compact sets of plans with cost at most $b-1/m$. Thus, its projection
$\{(t,u)\mid(\mathcal B_p\widehat C)_j(t,u)<b\}$ is Borel.\footnote{This follows from the Arsenin--Kunugui theorem; see
\citep[Theorem~18.18]{Kechris}.} Thus, the
value is jointly Borel measurable. On the finite-value domain, the
minimizing graph is Borel with non-empty compact sections and admits
a Borel selector. Composing the selector with
the allocation and state maps gives paths that are jointly Borel measurable
in $(t,u,v)$.

\smallskip 

\emph{(3) Convexity, homogeneity, and monotonicity.}
If each $\widehat C_k(t,\cdot)$ is convex, a convex combination of
two admissible plans is admissible at the corresponding combination
of their entry vectors. Convexity of the objective then gives
convexity of the value. If each $\widehat C_k(t,\cdot)$ is homogeneous
of degree $l$, multiplication by $\alpha>0$ maps plans at $u$
bijectively onto plans at $\alpha u$ and multiplies their costs by
$\alpha^l$. Finally, an increase in $u_i$ for $i\ne j$ can be
offset by an equal increase in the entry atom $\xi_i(\{0\})$,
leaving $a$, $x$, and the cost unchanged. The value is therefore
non-increasing in $u_i$. Since $C_j^0(t,u)=\kappa u_j^l$, induction
using parts~(1)--(3) proves these assertions for every iterate.
The zero plan also gives $C_j^N(t,0)=0$.

\smallskip

\emph{(4) Bounds on the iterates.}
Since $K_j=0$, integration of the $j$th state equation gives:
\[
 u_j=e^{-r_jT}x_j(T)+
 \int_0^T e^{-r_jv}
 \left(r\theta_j a(v)+\sum_{k\ne j}g_{jk}x_k(v)\right)dv .
\]
By the state bound in part~(1), we have:
$0\leq e^{-r_jT}x_j(T)\leq(\pi u/\pi_j)e^{-\lambda_jT}\to0$.
Consequently,
\begin{equation}\label{eq:inner-onejump-promise}
 u_j=\int_0^\infty e^{-r_jv}
 \left(r\theta_j a(v)+\sum_{k\ne j}g_{jk}x_k(v)\right)dv .
\end{equation}
The weights $re^{-r_jv}\,dv$ on the flow and $g_{jk}e^{-r_jv}\,dv$
on the transitions have total mass one. Applying Jensen's inequality
to \eqref{eq:inner-onejump-promise} and using
$\kappa\theta_j^l\leq\zeta\leq p(t+v)$ yields:
\[
 \kappa u_j^l\leq
 \int_0^\infty e^{-r_jv}
 \left(rp(t+v)a(v)^l+
       \sum_{k:\,g_{jk}>0}g_{jk}\kappa x_k(v)^l\right)dv .
\]
Taking the infimum gives $C^0\leq\mathcal B_p C^0$. Since
$\mathcal B_p$ preserves order, $C^N\leq C^{N+1}$, for every $N$.

For the upper bound, \eqref{eq:inner-initial-bound} gives
$C^0\leq\widetilde C$. Suppose $C^N\leq\widetilde C$ and fix a
finite-cost contract feasible for $\widetilde C_j(t,u)$.
Lemma~\ref{lem:inner-canonical} gives an admissible plan for its
version that assigns zero on irregular histories. At a.e.\ truthful
transition to $k$, the continuation is feasible for
$\widetilde C_k(t+v,x(v))$, so its actual cost is at least
$C_k^N(t+v,x(v))$. Decomposing the contract's cost at the first
truthful transition therefore bounds $C_j^{N+1}(t,u)$ from above
by that cost. For fixed $(t,u,j)$, the preceding argument bounds
$C_j^{N+1}(t,u)$ by the truthful cost of every contract that delivers
$u_j$ and respects the continuation bounds $u_i$, for all $i$.
The infimum of these costs is $\widetilde C_j(t,u)$, so
$C_j^{N+1}(t,u)\leq\widetilde C_j(t,u)$. The inequality still holds in the case where no such contract has
finite cost, since $\widetilde C_j(t,u)=+\infty$.
This proves the induction step. Together with $C^0\leq\widetilde C$
and $C^N\leq C^{N+1}$ for every $N$, it implies
\eqref{eq:inner-monotone}.
\end{proof}

Stopping a recursive contract after a fixed number of report
changes leaves part of the truthful promise undelivered.
Lemma~\ref{lem:inner-terminal} shows that the entry promise equals
the expected discounted utility delivered before the stopping time
plus the expected discounted continuation promise at that time.
It also bounds the latter term as a function of the number of
transitions.

Fix an entry date $t$, a report $j$, and a vector of
continuation utility bounds $u$.
For $C_j^N(t,u)<\infty$, we use the measurable minimizers in
Lemma~\ref{lem:inner-operator} to construct a contract with
$N$ remaining reported transitions. With $m\geq1$ transitions remaining and current report $j$, the
contract implements a plan minimizing $\Phi_j^{C^{m-1}}$. At the
next report change, the current bound vector becomes the entry vector
for the continuation, with $m-1$ transitions remaining. The contract
assigns zero consumption from the first date at which no transitions
remain, the reported history is irregular, or the successor state
has infinite continuation cost. Since the selected plan has finite
expected discounted cost, the conditional probability of reaching
such an infinite-cost state at the next truthful transition is zero.
Let $A_j^N(u)$ be this contract and let $A_v$ be its allocation
at elapsed time $v$ under truth-telling. 

Set $\tau_0=0$, and let $\tau_m$ be the $m$th true transition
after entry. At the stopping time $\tau_N$, $X_{\tau_N}$ denotes the vector of
bounds carried into that date, before the contract assigns zero
continuation. For $N\geq1$, $X_{\tau_N,I_{\tau_N}}$ is the bound
for the agent's true type immediately after the $N$th transition.
For $N=0$, the stopping time is $\tau_0=0$ and $X_{\tau_0}=u$.
The same conventions apply to any recursively assembled sequence of
admissible plans stopped after $N$ transitions. For $N\geq0$, the \emph{truncated contract} is the contract constructed
above from the selected minimizing plans, with consumption set to zero
from the $N$th report change onward, or from entry if $N=0$.

\begin{lemma}\label{lem:inner-terminal}
Fix $N\geq0$ and suppose $C_j^N(t,u)<\infty$. Under truthful
reporting, the truncated contract $A_j^N(u)$ satisfies:
\begin{equation}\label{eq:inner-terminal-cost}
 \E_j\int_0^{\tau_N} re^{-rv}p(t+v)A_v^l\,dv
 +\kappa\,\E_j\!\left[e^{-r\tau_N}X_{\tau_N,I_{\tau_N}}^l\right]
 =C_j^N(t,u).
\end{equation}
The expected discounted utility delivered before $\tau_N$ is
$u_j-d_{N,j}$, where $d_{N,j}$ is the expected discounted promise
still owed to the agent at $\tau_N$ and satisfies:
\begin{equation}\label{eq:inner-terminal-error}
 0\leq d_{N,j}
 :=\E_j\!\left[e^{-r\tau_N}X_{\tau_N,I_{\tau_N}}\right]
 \leq
 \left(\frac{C_j^N(t,u)}{\kappa}\right)^{1/l}
 \left(\frac{\bar\lambda}{r+\bar\lambda}\right)^{N/q}.
\end{equation}
For every true entry type $i$, each admissible reporting strategy
that retains the entry report $j$ gives expected utility at most $u_i$.

More generally, consider any sequence of admissible plans linked
recursively and stopped after $N$ transitions. If the bound for the
agent's actual type is never reduced along the truthful path before
the incoming promise at $\tau_N$ is evaluated, then expected
discounted utility delivered before $\tau_N$ again equals
$u_j-d_{N,j}$. If the left-hand side of
\eqref{eq:inner-terminal-cost} is at most $B<\infty$, the upper
bound on $d_{N,j}$ holds with $B$ in place of $C_j^N(t,u)$.
\end{lemma}

\begin{proof}
For $N=0$, the cost identity is the definition of $C_j^0$.
For $N\geq1$, we condition at the first true transition and use
\eqref{eq:inner-Bellman}. The selected plan has cost
$\mathcal B_p C^{N-1}=C^N$, and its successor has finite
value a.s. We proceed by induction on the number $N$ of transitions remaining.
Conditional on the truthful history through $\tau_1$, the contract
continues at date $t+\tau_1$ in state $I_{\tau_1}$ with incoming
bounds $X_{\tau_1}$ and $N-1$ transitions remaining. By the induction
hypothesis, $C_{I_{\tau_1}}^{N-1}(t+\tau_1,X_{\tau_1})$ equals the
conditional expected cost from $\tau_1$ to $\tau_N$, including the
charge for the promise still owed at $\tau_N$ discounted to
$\tau_1$. Multiplying by $e^{-r\tau_1}$, taking $\E_j$, and adding
expected expenditure before $\tau_1$ gives the left-hand side of
\eqref{eq:inner-terminal-cost} by the tower property. The Bellman
equality identifies this sum with $C_j^N(t,u)$.

The one-transition promise identity
\eqref{eq:inner-onejump-promise} holds for every admissible
plan. Since the continuation bound for the agent’s actual type is never reduced, applying this identity at each successive truthful transition and taking conditional expectations gives:
\[
 u_j=\E_j\int_0^{\tau_N}re^{-rv}\theta_{I_v}A_v\,dv
       +\E_j[e^{-r\tau_N}X_{\tau_N,I_{\tau_N}}].
\]
This calculation holds for every admissible plan.
Let $\beta_{\rm tr}:=\bar\lambda/(r+\bar\lambda)<1$.
Conditional on the history through $\tau_m$, the time
$\tau_{m+1}-\tau_m$ until the next taste change is exponentially
distributed with rate $\lambda_{I_{\tau_m}}$. Thus,
\[
 \E_j\!\left[e^{-r(\tau_{m+1}-\tau_m)}
                  \mid\mathcal F_{\tau_m}\right]
 =\frac{\lambda_{I_{\tau_m}}}{r+\lambda_{I_{\tau_m}}}
 \leq\beta_{\rm tr} .
\]
Since $\tau_m$ is known at the $m$th transition, the tower property
and the preceding conditional bound give:
\[
 \E_j[e^{-r\tau_{m+1}}]
 =\E_j\!\left[e^{-r\tau_m}
   \E_j\!\left[e^{-r(\tau_{m+1}-\tau_m)}
                \mid\mathcal F_{\tau_m}\right]\right]
 \leq \beta_{\rm tr}\,\E_j[e^{-r\tau_m}].
\]
Starting from $\tau_0=0$, induction yields
$\E_j[e^{-r\tau_N}]\leq\beta_{\rm tr}^N$.
For any plans with the stated cost bound $B$, H\"older's
inequality then implies:
\[
 \begin{aligned}
 \E_j[e^{-r\tau_N}X_{\tau_N,I_{\tau_N}}]
 &\leq
 \left(\E_j[e^{-r\tau_N}X_{\tau_N,I_{\tau_N}}^l]\right)^{1/l}
 \left(\E_j e^{-r\tau_N}\right)^{1/q}\\
 &\leq(B/\kappa)^{1/l}\beta_{\rm tr}^{N/q}.
 \end{aligned}
\]
Taking $B=C_j^N(t,u)$ proves
\eqref{eq:inner-terminal-error}. Finally, suppose the agent's true type is $i$ when the continuation
begins, and fix any regular reporting strategy $R$ with $R_0=j$. Let $A$ be the truncated contract. At each change of report, the continuation bound assigned to each type is at most the bound carried forward from the preceding plan. In particular,
at the $N$th reported transition, the contract sets the entire
incoming bound vector to zero. These reductions enter the RIRM
identity \eqref{eq:inner-global-itm} through the non-negative
cumulative discounted loss $L_T$. Since the martingale term has
mean zero at every finite horizon $T$, the RIRM identity gives:
\[
 \E_i\int_0^T re^{-rv}\theta_{I_v}A^R(v)\,dv
 =u_i-\E_i\!\left[e^{-rT}X_{T,I_T}+L_T\right]
 \leq u_i,
\]
where $X_{T,I_T}$ is the non-negative continuation bound for the
agent's true type at $T$, evaluated after any change of plan at
that date. The flow payoff is non-negative, so monotone
convergence as $T\to\infty$ gives $J_i(A,R)\leq u_i$. Since the contract assigns zero consumption on irregular histories,
Lemma~\ref{lem:regular-report-comparison} implies that, for each true
type $i$ and initial report $j$, the supremum of expected utility is
the same over admissible and regular reporting strategies with
$R_0=j$. The bound $u_i$ established for regular strategies therefore
applies to every admissible strategy with that initial report.
\end{proof}

With initial promises chosen optimally in each truncated problem,
Lemma~\ref{lem:truncated-initial} shows that the truncated values
decrease to the individual planner's value. It also bounds the gain
from misreporting uniformly over admissible resource prices.

\begin{lemma} 
\label{lem:truncated-initial}
Fix an admissible resource-price path $p$ and let
$\kappa:=\zeta/\theta_{\max}^l$ be the constant in
\eqref{eq:inner-initial-bound}, where $\zeta$ is the price floor
and $\theta_{\max}:=\max_i\theta_i$. For each $N\geq1$, the maximum
in \eqref{eq:inner-HN} is attained. As the number $N$ of taste
transitions before truncation tends to infinity, $H_N(p)$ decreases
to the value of the infinite-horizon individual problem at the same
price path:
\[
 \lim_{N\to\infty}H_N(p)
 = H(p)
 = \max_{w\in\mathbb R_+^n}
   \left\{\pi w-\sum_j\pi_j C_j(0,w)\right\}.
\]

Let $w^N$ be any maximizing vector in \eqref{eq:inner-HN}, and let
$A^N$ be the contract that assigns the continuation $A_j^N(w^N)$
of Lemma~\ref{lem:inner-terminal} after initial report $j$. Its
allocation $a^N$ under truth-telling satisfies
$\|a^N\|_l^l\leq\kappa^{-1/(l-1)}/\zeta$. For every initial type
$i$ and admissible reporting strategy $R$, we have:
\begin{equation}\label{eq:inner-epsilonIC}
 J_i(A^N,R)-J_i(A^N,I)\leq\varepsilon_{N,i}, \ and \
 \varepsilon_{N,i}:=
 \frac{\kappa^{-1/(l-1)}}{\pi_i^{1/l}}
 \left(\frac{\bar\lambda}{r+\bar\lambda}\right)^{N/q}.
\end{equation}
The allocation bound is uniform in $N$ and $p$. For each initial
type $i$, the bound on the gain from misreporting converges to zero
geometrically as $N\to\infty$, uniformly over admissible price paths
and reporting strategies.
\end{lemma}

\begin{proof}
By Lemma~\ref{lem:inner-operator}, the objective in
\eqref{eq:inner-HN} is upper semi-continuous. Since
$C_i^N(0,w)\geq\kappa w_i^l$ and $\pi_i>0$, for every $i$,
it is coercive and attains its maximum. Since the zero vector gives
value zero, at any maximizer, Jensen's inequality implies:
\[
 \kappa(\pi w^N)^l\leq\kappa\sum_i\pi_i(w_i^N)^l
 \leq\sum_i\pi_i C_i^N(0,w^N)\leq\pi w^N
 \leq\kappa^{-1/(l-1)} .
\]
The maximizing vectors thus lie in a common compact set.
Since $C_i^N\uparrow C_i$, the values $H_N(p)$ decrease and
are bounded below by $H(p)$. Along a convergent subsequence
$w^{N_k}\to\bar w$, lower semi-continuity of $C_i^m(0,\cdot)$
at each fixed $m$ gives:
\[
 \lim_N H_N(p)\leq\pi\bar w-\sum_i\pi_i C_i^m(0,\bar w).
\]
Letting $m\to\infty$ and using \eqref{eq:inner-H-exact}
gives $\lim_N H_N(p)\leq H(p)$.

After any initial report, Lemma~\ref{lem:inner-terminal} bounds
type $i$'s continuation payoff by $w_i^N$. The truthful payoff
is $w_i^N-d_{N,i}$. Since $C_i^N(0,w^N)\leq\kappa^{-1/(l-1)}/\pi_i$, the bound in
\eqref{eq:inner-terminal-error} on the expected discounted promise
remaining after $N$ transitions gives $d_{N,i}\leq\varepsilon_{N,i}$.
Finally, the price floor and \eqref{eq:inner-terminal-cost} give
$\zeta\|a^N\|_l^l\leq\sum_i\pi_i C_i^N(0,w^N)
\leq\kappa^{-1/(l-1)}$.
\end{proof}

Theorem~\ref{th:enumerated-recovery} combines truncation with a
countable family of resource-price paths to derive the planner's
allocation. The gap between the resulting welfare bound and the
planner's value bounds the allocation error. Rounding the price increments on intervals with rational endpoints provides us with a countable family of price paths with the same dual infimum. The theorem then minimizes the truncated dual objective over successively larger finite subsets of this family, obtaining upper bounds that decrease to the planner’s value.

Fix $\zeta$ as in Proposition~\ref{th:fixed-duality} and $J_k<\infty$, and let $p^1,p^2,\ldots$ be all resource-price
paths of the form:
\[
 p^k=\zeta+\sum_{j=1}^{J_k}
       \gamma_{kj}\ind_{(u_{kj},v_{kj})},
 \ k=1,2,\ldots,
\]
The coefficients $\gamma_{kj}$ are
non-negative rational numbers, and the endpoints
$u_{kj},v_{kj}$ are non-negative rational numbers with
$u_{kj}<v_{kj}$. 

For positive integers $N$ and $k$, define:
\[
 D_N(p^k):=\int p^k\,dm+H_N(p^k).
\]
At each stage $N\geq1$, set:
\begin{equation}\label{eq:enumerated-choice}
 \overline V_N:=\min_{1\leq k\leq N}D_N(p^k), \ and \
 k_N:=\min\arg\min_{1\leq k\leq N}D_N(p^k).
\end{equation}

At price $p^{k_N}$ we choose a maximizing initial vector in \eqref{eq:inner-HN} and minimizing plans as in Lemma~\ref{lem:truncated-initial}, and use each plan's outgoing utility bounds as the next plan's entry bounds. Together these attain $H_N(p^{k_N})$ in \eqref{eq:finite-tree-objective}. This objective deducts two costs from the expected initial promise: the discounted expenditure up to the $N$th truthful transition, and the discounted lower bound on the cost of the outstanding promise. Let $A^N$ follow these plans up to the $N$th reported change and pay zero thereafter, and let $a^N$ denote its truthful allocation. For each initial type, the expected discounted utility delivered by
the truncated contract equals the initial promise less the expected discounted
value of the promise still outstanding at
the $N$th truthful transition. Equation~\eqref{eq:inner-terminal-error}
bounds this difference between promised and delivered utility.

\begin{theorem}\label{th:enumerated-recovery}
Let $a^*$ denote the planner's unique truthful optimal allocation. We have the following.
\begin{enumerate}
\item[(1)] The upper bounds satisfy $\overline V_N\downarrow V_{s,l}$.

\item[(2)] For every initial type $i$, the contracts $A^N$ satisfy
the global incentive bounds \eqref{eq:inner-epsilonIC} with errors
$\varepsilon_{N,i}$.

\item[(3)] Let $\tau_N$ be the $N$th true transition time and define
$\widehat a_t^N:=a_t^*\ind_{\{t<\tau_N\}}$. Then:
\begin{equation}\label{eq:enumerated-bregman}
 \zeta\,\E\int_0^\infty B_l(\widehat a_t^N,a_t^N)\,dm(t)
 \leq \overline V_N-V_{s,l}.
\end{equation}

\item[(4)] The truthful allocations satisfy
$\|a^N-a^*\|_{L^l(\nu_s)}\to0$.

\end{enumerate}
\end{theorem}

\begin{proof}
\emph{(1) Convergence of the upper bounds.}
By Proposition~\ref{th:fixed-duality}, the infimum of $D(p)$ over
price paths with finitely many non-negative increments on
intervals with rational endpoints is $V_{s,l}$. Fix such a path $p$
and $\varepsilon>0$. Round its increments upward to rational numbers
so that the sum of the rounding errors is at most $\varepsilon$.
The resulting path, $p^k$, satisfies $p\leq p^k\leq p+\varepsilon$,
including where the intervals overlap. Since $H(p^k)\leq H(p)$, we have:
\[
 D(p^k)=\int p^k\,dm+H(p^k)\leq D(p)+\varepsilon.
\]
Every $p^k$ is admissible, so $\inf_k D(p^k)=V_{s,l}$.

For fixed $k$, Lemma~\ref{lem:truncated-initial} gives
$D_N(p^k)\downarrow D(p^k)$. Thus, $\overline V_N$ decreases, and
$V_{s,l}\leq\overline V_N\leq D_N(p^k)$, for $N\geq k$.
Letting $N\to\infty$ and taking the infimum over $k$ gives
$\overline V_N\downarrow V_{s,l}$.

\smallskip

\emph{(2) Incentive bounds.}
At stage $N$, $A^N$ is the stopped contract induced by the plans maximizing \eqref{eq:finite-tree-objective} at $p^{k_N}$.
Applying Lemma~\ref{lem:truncated-initial} at this price gives,
for every initial type $i$ and every admissible strategy $R$:
\[
 J_i(A^N,R)-J_i(A^N,I)\leq\varepsilon_{N,i}.
\]
The bound is uniform over prices and strategies, and
$\varepsilon_{N,i}\to0$ for each $i$.

\smallskip

\emph{(3) Bound on the allocation error.}
Fix $N$ and an admissible price $p$. Consider plans up to the $N$th
report change, starting from a common vector $w$ after each possible
initial report. For such a collection of plans, $B$, let
$a$ denote its truthful allocation and let $X_{\tau_N,I_{\tau_N}}$ denote the
incoming bound for the true type at $\tau_N$. At price $p$, the individual planner evaluates the collection of plans
$B$ by subtracting two amounts from the expected initial
promise $\pi w$: the expected discounted expenditure on consumption
before $\tau_N$, and the expected discounted charge for the promise
remaining at $\tau_N$. The resulting objective is:
\begin{equation}\label{eq:finite-tree-objective}
 \Phi_{p,N}(B)
 =\pi w-\E\int_0^{\tau_N}p(t)a_t^l\,dm(t)
       -\kappa\,\E\!\left[e^{-r\tau_N}X_{\tau_N,I_{\tau_N}}^l\right].
\end{equation}

Since \eqref{eq:finite-tree-objective} is evaluated under
truth-telling, it suffices at entry and after each of the first
$N-1$ transitions to specify a measurable plan that is admissible
for a.e.\ history under the corresponding truthful law. Specifically, let $\mu_m$ denote the law of the
history through the $m$th truthful transition, with $\mu_0$ induced
by $\pi$. For $m<N$, at $\mu_m$-a.e.\ history $h$ ending in report $j$, 
the plan must belong to $\mathcal A_j(u_m(h))$. At entry, $u_0=w$.
At each subsequent transition, the incoming vector must equal the
vector reached under the preceding plan, a.e.\ under
\eqref{eq:selection-child-law}. At each stage, the plan need only be measurable with respect to the
history $\sigma$-algebra completed under the law of truthful reporting. The representation in
Lemma~\ref{lem:inner-operator} allows Borel versions, and
\eqref{eq:selection-child-law} ensures that modifying a plan on a
$\mu_m$-null set affects no subsequent truthful history with positive
probability.

Every such collection of finite cost satisfies
$\Phi_{p,N}\leq H_N(p)$. To see this, at $\tau_N$ the remaining
charge is $C^0_{I_{\tau_N}}(\tau_N,u_N)$. Suppose that after
$m+1$ transitions the conditional remaining cost is at least
$C^{N-m-1}$, evaluated at the corresponding entry. Conditioning on
the next transition using \eqref{eq:selection-child-law}, adding the
running cost, and applying \eqref{eq:inner-Bellman} gives a
conditional cost of at least $C_j^{N-m}$ at the preceding entry.
Iterating the cost bound back to $m=0$ implies that, conditional on
initial type $j$, the expected discounted cost of the comparison
plan is at least $C_j^N(0,w)$. Averaging over initial types and
subtracting this lower bound from the expected initial promise
$\pi w$ gives:
\[
 \Phi_{p,N}(B)
 \leq \pi w-\sum_{j\in E}\pi_j C_j^N(0,w)
 \leq H_N(p).
\]
The last inequality follows from \eqref{eq:inner-HN}, which defines
$H_N(p)$ as the maximum of the middle expression over all initial
promise vectors.
Lemma~\ref{lem:truncated-initial} supplies a maximizing collection
$B$ with $\Phi_{p,N}(B)=H_N(p)$.

Next, let $\widehat{B}$ be any finite-cost comparison satisfying
these conditions, and denote its allocation and bounds by
$\widehat a$ and $\widehat X$, respectively. Convex combinations of the two
collections are admissible because the state equations and the
conditions linking successive plans are linear, and the truthful
transition laws are independent of the plans. The right derivative
of $\Phi_{p,N}$ at $B$ in the direction
$\widehat{B}-B$ is therefore non-positive.
H\"older's inequality justifies differentiation of both power costs
because the allocations and the bounds at $\tau_N$ have finite
$l$th moments under their respective cost weights. Subtracting the
linear terms in the two power costs gives:
\begin{align}
 H_N(p)-\Phi_{p,N}(\widehat{B})
 &\geq \E\int_0^{\tau_N}p(t)B_l(\widehat a_t,a_t)\,dm(t)
 \notag\\
 &\quad+\kappa\,\E\!\left[e^{-r\tau_N}
 B_l\!\left(\widehat X_{\tau_N,I_{\tau_N}},
                  X_{\tau_N,I_{\tau_N}}\right)\right].
 \label{eq:finite-tree-convexity}
\end{align}

Now take an implementing contract for $a^*$, let $w^*$ be its vector
of initial truthful utilities, and retain its plans up to $\tau_N$.
At each initial report, incentive compatibility gives the bounds
$w^*$, with equality for the truthful type. At subsequent
transitions, parts~(2) and~(3) of Lemma~\ref{lem:inner-canonical}
supply admissible plans with the required incoming bounds.
The right-limit construction gives measurable states under the
completed history laws, and \eqref{eq:inner-state} expresses the cumulative reductions $K(v)$
in terms of the entry vector, the allocation, and the state path.
The associated loss measures $dK$ are therefore measurable functions
of the reported history. Linking these plans at successive transitions defines
$\widehat{B}$, whose allocation under truth-telling is
$\widehat a^N$.

At $\tau_N$, the incoming bound for the true type equals its
conditional truthful continuation utility under the original
contract, a.s. Applying H\"older's inequality to that utility and
using $\kappa\theta_{\max}^l=\zeta\leq p(t)$ gives:
\[
 \kappa\bigl(\widehat X_{\tau_N,I_{\tau_N}}\bigr)^l
 \leq
 \E\!\left[
   \left.\int_{\tau_N}^\infty
   re^{-r(t-\tau_N)}p(t)(a_t^*)^l\,dt
   \right|\mathcal F_{\tau_N}\right].
\]
Discounting to date zero and taking expectations bounds the charge
at $\tau_N$ by the original contract's expected expenditure after
$\tau_N$. Since $\pi w^*=V_{s,l}$ and $a^*$ exhausts the endowment
at a.e.\ date, we have:
\[
 \Phi_{p,N}(\widehat{B})
 \geq V_{s,l}-\E\int_0^\infty p(t)(a_t^*)^l\,dm(t)
 =V_{s,l}-\int_0^\infty p(t)\,dm(t).
\]
Setting $p=p^{k_N}$ in \eqref{eq:finite-tree-convexity}, we have that the second
term on the right is non-negative, the first has $p\geq\zeta$, and
both $a^N$ and $\widehat a^N$ vanish from $\tau_N$ onward. Since
$\int p^{k_N}\,dm+H_N(p^{k_N})=\overline V_N$, the preceding
inequality gives \eqref{eq:enumerated-bregman}.

\smallskip

\emph{(4) Strong convergence of the truthful allocations.}
By parts~(1) and~(3),
$\E\int_0^\infty B_l(\widehat a_t^N,a_t^N)\,dm(t)\to0$.
Moreover, Lemma~\ref{lem:truncated-initial} implies that
$\|a^N\|_{L^l(\nu_s)}^l\leq\kappa^{-1/(l-1)}/\zeta$, uniformly
in $N$, Feasibility implies $\|\widehat a^N\|_{L^l(\nu_s)}\leq1$.
Lemma~\ref{lem:power-cost-bounds}, therefore, implies that
$\|a^N-\widehat a^N\|_{L^l(\nu_s)}\to 0$, for every $l>1$.
Since $\tau_N\uparrow\infty$ a.s., the dominated convergence theorem gives:
\[
 \|\widehat a^N-a^*\|_{L^l(\nu_s)}^l
 =\E\int_0^\infty (a_t^*)^l\ind_{\{t\geq\tau_N\}}\,dm(t)
 \longrightarrow0.
\]
(4) then follows by the triangle inequality.

\end{proof}

\section{Welfare bounds and allocation distortions}\label{app:welfare}

\phantomsection\label{proof:section-five-history}

A report that gives the agent more consumption today also reduces what the agent receives later. Because tastes are persistent, the current taste affects how the agent values today’s reward relative to the resulting reduction in promised utility. The proposed construction chooses the size of each reduction so that every type finds it optimal to report truthfully.

\begin{proof}[Proof of Proposition~\ref{th:gen-history}]
Fix $s>0$. Starting from autarky, we construct a change in the utility index
for which the welfare gain is first order, while the
additional resources required at each date are at most second order.
A report changes current consumption and affects future consumption,
with the latter effect decaying at rate $\delta>0$. Let $r_\delta:=r+\delta$.
For an agent currently of type $i$, the value of the adjustment depends
on the following average of expected future tastes, weighted by the
discounted size of the adjustment at each date:
\[
 \omega_i:=r_\delta\int_0^\infty e^{-r_\delta v}\E_i[\theta_{I_v}]\,dv,
 \ \omega=r_\delta(r_\delta I_n-sQ)^{-1}\theta .
\]
The matrix expression follows from $\E_i[\theta_{I_v}]=(e^{sQv}\theta)_i$.
In particular, $\omega_i>0$ and, by stationarity, $\pi\omega=\pi\theta=1$.

Let $\vartheta_i:=\theta_i/\omega_i$ stand for type $i$'s valuation of current
consumption relative to the future adjustment. To establish a strict welfare gain over autarky, it suffices to
exhibit one feasible, incentive-compatible adjustment that raises
welfare. Before subtracting stationary means, let $x$ denote the
current adjustment in utility units and $g(x)$ the coefficient of
the corresponding future reduction. Type $i$ ranks reports by
$\vartheta_i x-g(x)$. Choosing $g'(x)=x$ and normalizing $g(0)=0$
gives $g(x)=x^2/2$. The marginal payoff $\vartheta_i-x$ then changes
sign from positive to negative at $x=\vartheta_i$, so assigning this
adjustment to report $i$ makes truthful reporting optimal.
For report $j$, define the current adjustment $f_j$ and the
coefficient $g_j$ of the future adjustment by:
\[
 f_j:=\vartheta_j-\sum_k\pi_k \vartheta_k,\ and\
 g_j:=\tfrac12 \vartheta_j^2-\tfrac12\sum_k\pi_k \vartheta_k^2 .
\]
Subtracting the stationary means preserves report rankings and gives
$\pi f=\pi g=0$. For a report history $R$, the
total adjustment $Y_t$ consists of the current adjustment $f_{R_t}$
and the contribution $X_t$ of past reports given by:
\[
 \dot{X}_t=-\delta X_t-r_\delta g_{R_t},\ X_0=0,\ and \ Y_t=f_{R_t}+X_t .
\]
Thus, $X_t=-r_\delta\int_0^t e^{-\delta(t-u)}g_{R_u}\,du$. Substituting this
expression into discounted utility and using Fubini's theorem gives:
\begin{equation}\label{eq:gen-additive-itm}
 \E_i\int_0^\infty\rho(t)\theta_{I_t}Y_t\,dt
 =\E_i\int_0^\infty\rho(t)
           \{\theta_{I_t}f_{R_t}-\omega_{I_t}g_{R_t}\}\,dt .
\end{equation}
Tastes and report coefficients are bounded, and conditional on
the agent's information at date $t$, the expected taste $v$ units later
is $(e^{sQv}\theta)_{I_t}$. The identity therefore holds for every
admissible reporting strategy. When the true type is $i$, the difference
in the integrand between reports $i$ and $j$ equals
$\omega_i(\vartheta_i-\vartheta_j)^2/2\geq0$. Truthful reporting thus maximizes expected
discounted utility from the adjustment for every initial type.

Under truth-telling, stationarity and $\pi f=\pi g=0$ give $\E Y_t=0$ at each
date. To compute the welfare gain, observe that for each $i$ the
$\pi$-weighted mean of $\theta_i f_j-\omega_i g_j$ over $j$ is zero.
Averaging the preceding payoff difference over $j$ and then over $i$
therefore gives the welfare gain per unit of the adjustment:
\[
 \Delta_W:=\E\int_0^\infty\rho(t)\theta_{I_t}Y_t\,dt
   =\tfrac12\sum_{i,j}\pi_i\pi_j\omega_i(\vartheta_i-\vartheta_j)^2 .
\]
If the ratios $\vartheta_i$ were constant, $\pi\theta=\pi\omega=1$ would make
their common value one. Then $\theta=\omega$ and the equation for
$\omega$ would imply $Q\theta=0$. Irreducibility would then imply that $\theta$
is constant, contradicting the strict ordering of tastes. Hence $\Delta_W>0$.

In autarky, a uniformly bounded perturbation with mean zero at each
date changes aggregate resource use only to second order and the formula for $X_t$ gives
$\sup_{t,R}|Y^R(t)|<\infty$. Since $x\mapsto x^l$ has bounded
second derivative near one, Taylor's theorem gives (uniformly in $t$):
\[
 \E[(1+eY^I(t))^l]
 =1+le\,\E[Y^I(t)]+O(e^2)=1+O(e^2).
\]
Thus, a single adjustment of order $e^2$ suffices to satisfy all
date-by-date resource constraints. Consider the contract $a^e$ with the following allocation on path $R$:
\[
 N_{\rm res}(e):=\sup_{t\geq0}\bigl(\E[(1+eY^I(t))^l]\bigr)^{1/l},
 \
 a^R(t;e):=\frac{1+eY^R(t)}{N_{\rm res}(e)} .
\]
For all sufficiently small $e>0$, the contract is positive on every
report path and satisfies $\E[(a^I(t;e))^l]\leq1$ at each date.
The common baseline and positive scale preserve the ranking of
the reporting strategies in \eqref{eq:gen-additive-itm}.
Since $N_{\rm res}(e)=1+O(e^2)$, welfare satisfies:
\[
 W(a^e)=\frac{1+e\Delta_W}{N_{\rm res}(e)}=1+e\Delta_W+O(e^2).
\]
The strict first-order gain $\Delta_W>0$ therefore implies $V_{s,l}>1$.

Finally, consider a feasible, globally incentive-compatible contract
that depends only on the date and current report. Let $a_j(t)$ be its
utility index at date $t$ after report $j$. Fix distinct types $i,j$ and a bounded
interval $[u,v)$. Consider the strategy that reports $j$ whenever the
true type is $i$ during $[u,v)$ and reports truthfully otherwise.
This strategy depends only on the date and the current taste and
changes reports only at true transitions or at the two endpoints. Since the deviation affects
consumption only at dates in $[u,v)$ when $I_t=i$, averaging the
incentive inequalities over initial types and using stationarity gives:
\[
 \pi_i\theta_i\int_u^v \rho(t)\bigl[a_j(t)-a_i(t)\bigr]\,dt\leq0 .
\]
Feasibility implies $a_k(t)\leq\pi_k^{-1/l}$, for every $k$ at a.e. $t$, so the integrand is locally integrable.  Since $\pi_i\theta_i>0$, the locally integrable function
$\rho(t)[a_j(t)-a_i(t)]$ has non-positive average on every bounded
interval. By the Lebesgue differentiation theorem, this function is
non-positive a.e. Since $\rho(t)>0$, it follows that
$a_j(t)\leq a_i(t)$ a.e. Interchanging $i$ and $j$ gives the reverse
inequality, hence $a_i(t)=a_j(t)$ a.e.
There are finitely many
types, so at a.e. date they all receive a common allocation
$a_t$. Since all types receive the same utility index, feasibility
requires $a_t^l\leq1$, hence $a_t\leq1$, for $m$-almost every $t$.
Finally, since the mean taste is $\pi\theta=1$ and $m$ has unit mass, we have
$W(a)=\int_0^\infty a_t\,dm(t)\leq1$.
\end{proof}

The proof combines the incentives to imitate each initial type with resource feasibility.

\phantomsection\label{proof:section-five-slow}
\begin{proof}[Proof of Proposition~\ref{th:gen-slow}]
Fix a feasible, incentive-compatible allocation $a$, and let
$\theta_i^{\rm av}(t):=\E_i[\theta_{I_t}]=(e^{sQt}\theta)_i$. An agent of initial
type $i$ can report an independent copy of the taste process started
in state $j$. Under this deviation, consumption has the truthful law
of type $j$ and is independent of the agent's true taste process.
Incentive compatibility therefore implies:
\[
 w_i(a)\geq\int_0^\infty \theta_i^{\rm av}(t)\E_j[a_t]\,dm(t),
 \ \text{for every }i,j.
\]
We weight these inequalities so that the coefficient on consumption
equals one for every type at entry. Let $E_-:=\{i:\theta_i<1\}$ and
$E_+:=\{j:\theta_j>1\}$. Since $\pi\theta=1$ and tastes are
non-constant,
\[
 D_*:=\sum_{i\in E_-}\pi_i(1-\theta_i)
     =\sum_{j\in E_+}\pi_j(\theta_j-1)>0.
\]
For $(i,j)\in E_-\times E_+$, let:
\[
 \upsilon_{ij}:=
 \frac{\pi_i(1-\theta_i)\pi_j(\theta_j-1)}{D_*\theta_i},
\]
and set all other weights to zero. Define:
\begin{align}
 \sigma_i&:=1+\pi_i^{-1}\sum_j\upsilon_{ij},\
 \varsigma_i:=\pi_i^{-1}\sum_k\upsilon_{ki},\notag\\
 \varrho_t^{s}&:=\sigma_{I_0}\theta_{I_t}
       -\pi_{I_0}^{-1}\sum_k\upsilon_{kI_0}\theta_k^{\rm av}(t),\ and \
 K_s:=\E\int_0^\infty(\varrho_t^{s}-1)^2\,dm(t).
 \label{eq:gen-slow-weights}
\end{align}
Adding the weighted incentive slacks to $W(a)=\sum_i\pi_iw_i(a)$
and conditioning on $I_0$ gives:
\begin{equation}\label{eq:gen-slow-dual}
 W(a)\leq \E\int_0^\infty \varrho_t^{s}a_t\,dm(t).
\end{equation}
The weights satisfy
$\theta_i\sum_j\upsilon_{ij}-\sum_k\theta_k\upsilon_{ki}
=\pi_i(1-\theta_i)$, so $\varrho_0^{s}=1$ in every initial state.
Stationarity gives
$\E\theta_{I_t}=1$, and each $\upsilon_{ij}$ contributes
$\upsilon_{ij}\theta_i^{\rm av}(t)$ to both terms in $\E \varrho_t^{s}$. Thus, $\E \varrho_t^{s}=1$ at every date.

We apply \eqref{eq:gen-slow-dual} to the optimal truthful allocation
$a^{*,s}$ at switching speed $s$. Using \eqref{eq:gen-slow-dual} and resource exhaustion, Lemma~\ref{lem:slow-estimates} gives
\eqref{eq:gen-slow-bounds}. The first two estimates bound the welfare gain and
the expected divergence by constant multiples of $K_s$. The third
gives $K_s=O(s)$. Hence, $V_{s,l}-1=O(s)$ and
$\E\int B_l(a_t,1)\,dm(t)=O(s)$.

Feasibility gives $\|a\|_l\leq1$, so the triangle inequality yields
$\|a+1\|_l\leq2$. Applying Lemma~\ref{lem:power-cost-bounds} with
$f=a$ and $g=1$ therefore gives:
\[
 \|a-1\|_l^{\max\{2,l\}}
 \leq c_l^{\rm slow}\,\E\int_0^\infty B_l(a_t,1)\,dm(t),
\]
where $c_l^{\rm slow}$ depends only on $l$. Hence, $\|a-1\|_l\to0$.
H\"older's inequality then gives
$\|a^l-1\|_1\leq l\|a+1\|_l^{l-1}\|a-1\|_l\to0$.
Finally, the bound on $|\theta_i^{\rm av}(t)-\theta_i|$ in
Lemma~\ref{lem:slow-estimates} gives, for each initial type $i$,
\[
 |w_i^{*,s}-\theta_i|
 \leq \theta_n\pi_i^{-1/l}\|a-1\|_l
      +\int_0^\infty |\theta_i^{\rm av}(t)-\theta_i|\,dm(t)
 \leq \theta_n\pi_i^{-1/l}\|a-1\|_l+(\theta_n-\theta_1)s\max_h(-q_{hh})/r.
\]
Both terms vanish as $s\downarrow0$, proving the asserted limit
of initial promised utilities.
\end{proof}

Given the same past reports, reporting a higher taste gives the agent more consumption today but lowers the growth rate of the allocation in utility units. Maintaining the higher report over an interval therefore leaves the agent with less consumption later for the same subsequent reports. The proof chooses the growth rates so that, when tastes switch sufficiently rapidly, each type prefers the combination of current consumption and promised utility it receives by reporting truthfully.

\phantomsection\label{proof:section-five-upper}
\begin{proof}[Proof of Proposition~\ref{th:gen-upper}]
Let $a_i^{\mathrm{FI}}$ denote the full-information utility index and
set $\theta_i^{\rm mid}:=(\theta_i+\theta_{i+1})/2$ for $i<n$. Define:
\begin{equation}\label{eq:gen-menu}
 k_1:=0,\
 k_j:=\sum_{h<j}\theta_h^{\rm mid}
       (a_{h+1}^{\mathrm{FI}}-a_h^{\mathrm{FI}}),\ and \
 d_i:=\frac rF(\pi k-k_i).
\end{equation}
For $i\ne j$, the slope
$(k_i-k_j)/(a_i^{\mathrm{FI}}-a_j^{\mathrm{FI}})$ is a weighted
average of the intervening midpoints, with positive weights
proportional to the increments in the full-information index.
It therefore lies strictly between $\theta_i$ and $\theta_j$.
Since $a_i^{\mathrm{FI}}$ is strictly increasing in $i$, for $i\ne j$ we have:
\begin{equation}\label{eq:gen-menu-margin}
 m_{ij}:=\theta_i(a_i^{\mathrm{FI}}-a_j^{\mathrm{FI}})
          -(k_i-k_j)>0.
\end{equation}
For a report path $R$, past reports determine the scale $Z_t$
applied to the full-information index for the current report. Choose
$z_s$ as in \eqref{eq:gen-eigen} so that
$sQ+l\operatorname{diag}(d)-lz_s I_n$ has dominant eigenvalue zero.
With $M_s$ as in \eqref{eq:gen-resource-factor}, define:
\begin{equation}\label{eq:gen-multiplicative}
 Z_t:=\exp\!\left(\int_0^t(d_{R_v}-z_s)\,dv\right),
 \
 a^R(t):=M_s^{-1/l}Z_t a_{R_t}^{\mathrm{FI}}.
\end{equation}
Under truthful reporting, Lemma~\ref{lem:gen-contract} bounds
$\E_\pi[(Z_t a_{I_t}^{\mathrm{FI}})^l]$ by $M_s$ at every
date, so $\E_\pi[(a^I(t))^l]\leq1$. Lemma~\ref{lem:gen-contract} also gives
$M_s=1+O(s^{-1})$ and $v_i^s=F+O(s^{-1})$, where $v_i^s$ is
type $i$'s truthful utility before rescaling by $M_s^{-1/l}$.

Since $F(d_i-d_j)=-r(k_i-k_j)$, the left-hand side of the incentive
condition \eqref{eq:gen-ic-test} is given by:
\[
 r\theta_i(a_i^{\mathrm{FI}}-a_j^{\mathrm{FI}})
 +(d_i-d_j)v_i^s
 =r m_{ij}+(d_i-d_j)(v_i^s-F).
\]
By \eqref{eq:gen-menu-margin} and the finiteness of the type set, when $s$ is sufficiently
large, this
quantity is strictly positive for all $i\ne j$, and it is zero, for $i=j$. The contract is therefore globally
incentive compatible and delivers welfare $M_s^{-1/l}\pi v^s$.
Comparison with the full-information welfare gives:
\begin{equation}\label{eq:gen-upper}
 0\leq F-V_{s,l}\leq F-M_s^{-1/l}\pi v^s=O(s^{-1}).
\end{equation}
\end{proof}

A constant high report rules out exact attainment of full information.
To bound the loss as the switching speed increases, we compare the
gain from occasional high reports with the allocation changes needed
to deter them.

\phantomsection\label{proof:section-five-lower}
\begin{proof}[Proof of Proposition~\ref{th:gen-lower}]
Fix $s>0$ and let $H=n$. If $V_{s,l}=F$,
Proposition~\ref{prop:gen-exist} and strict convexity in
\eqref{eq:gen-bregman} imply that an optimal contract assigns
$a_{I_t}^{\mathrm{FI}}$ under truth-telling $\nu_s$-a.e. Fix an
integer $m\geq1$. With probability $\pi_H e^{s q_{HH}m}>0$, the
truthful report is constantly $H$ through $m$. On this event its
reported history is identical to that of the strategy $R\equiv H$
at every $t\leq m$. Hence, the allocation under $R\equiv H$ equals
$a_H^{\mathrm{FI}}$ at a.e.\ date in $[0,m]$, and therefore on
$[0,\infty)$, since $m$ is arbitrary. The ex ante gain from this
strategy is $\sum_i\pi_i\theta_i(a_H^{\mathrm{FI}}-a_i^{\mathrm{FI}})>0$. This contradicts \eqref{eq:ic} and
proves strict loss for every irreducible $Q$.

Now assume $q_{Hj}>0$, for all $j\ne H$. Irreducibility implies that there is a
state $k<H$ with $q_{kH}>0$. We use a deviation that occasionally
reports $H$ while in state $k$ and whose report law can be compared
quantitatively with truthful reporting.
Let $S_t$ indicate whether the agent is imitating the highest taste at
date $t$, with $S_0=0$. Let $N^1$ and $N^2$ be independent Poisson processes generated by the
agent's private randomization, with respective intensities $\kappa_s$
and $s d_0$ as specified in Lemma~\ref{lem:gen-imitation}. The pair
$(N^1,N^2)$ is independent of the taste process $I$. If $N^1$ increases by one at date $t$ and, immediately before $t$,
the agent is reporting truthfully ($S_{t-}=0$) and has taste
$I_{t-}=k$, the agent sets $S_t=1$ and reports the highest taste,
$R_t=H$. Let $\sigma:=\inf\{v>t:N^2_v>N^2_t\}$ be the first date after $t$
at which $N^2$ increases. For $t\leq v<\sigma$, the agent keeps
$S_v=1$ and reports $R_v=H$ regardless of changes in taste. At
$\sigma$, the agent sets $S_\sigma=0$ and resumes truthful reporting
with $R_\sigma=I_\sigma$. The joint Markov process has
transitions $(i,u)\to(j,u)$ at rate $s q_{ij}$ for $j\ne i$,
$(k,0)\to(k,1)$ at rate $\kappa_s$, and $(i,1)\to(i,0)$ at rate
$s d_0$, with $d_0$ and $\kappa_s$ defined in
Lemma~\ref{lem:gen-imitation}. The agent reports $R_t=I_t$
when $S_t=0$ and $R_t=H$ when $S_t=1$. This rule is non-anticipating.
The joint process has bounded transition rates, so $R$ is admissible.

Let $G_s(a):=\sum_i\pi_i[J_i(a,R)-w_i(a)]$ be the ex ante gain
from this deviation. At the full-information rule $a^{\mathrm{FI}}$, reporting
$H$ gives a strict flow gain, while $I_t=k$ and $S_t=1$. Global incentive
compatibility requires $G_s(a)\leq0$. Thus, for every feasible incentive-compatible $a$, Lemma~\ref{lem:gen-imitation}
implies: 
\[
 0<G_s(a^{\mathrm{FI}})\leq G_s(a^{\mathrm{FI}})-G_s(a)\leq L_{\bar q}\|a^{\mathrm{FI}}-a\|_{\underline l},
\]
where $\underline l=\min\{2,l\}$, $\bar q=\max\{2,q\}$, and $L_{\bar q}$ is given in
\eqref{eq:gen-deviation-constants}. By Lemma~\ref{lem:gen-welfare-distance},
$F-W(a)\geq c_l G_s(a^{\mathrm{FI}})^2/L_{\bar q}^2$, with $c_l>0$ as in
\eqref{eq:gen-coercivity-constant}. Since this inequality holds for every
feasible incentive-compatible allocation $a$, taking the supremum of
$W(a)$ and applying the lower bound on $G_s(a^{\mathrm{FI}})$ in
Lemma~\ref{lem:gen-imitation} gives:
\begin{equation}\label{eq:gen-lower}
 F-V_{s,l}\geq
 \frac{c_l}{L_{\bar q}^2}
 \left\{\frac{\pi_k\theta_k(a_H^{\mathrm{FI}}-a_k^{\mathrm{FI}})\kappa_s}
        {r+\kappa_s+s(d_0+q_k^{\rm out})}\right\}^2>0.
\end{equation}
The right side of \eqref{eq:gen-lower} is of order $s^{-1}$
as $s\to\infty$, since $\kappa_s\asymp\sqrt{s}$.
For some $C>0$ and all sufficiently large $s$, Proposition~\ref{th:gen-upper} gives the matching upper bound
$F-V_{s,l}\leq C/s$.
Together, the two bounds imply \eqref{eq:gen-sharp}.

When $n=2$, irreducibility gives both required transition rates.
The contract in Proposition~\ref{th:gen-upper} deters deviations in
both directions, so it remains incentive compatible with only upward
misreports. Conversely, the deviation just used reports either the true
taste or $H$ at every date. Every contract satisfying the one-sided
incentive constraints must deter it, so the positive lower bound in
\eqref{eq:gen-lower} applies unchanged. This proves strict loss and
the matching rate also in the binary one-sided economy.
\end{proof}

\phantomsection\label{proof:switching-monotonicity}
\begin{proof}[{Proof of Proposition~\ref{prop:switching-monotonicity}}]
In economy $j\in\{1,2\}$, measure time in units $\tau=s_jt$. The taste
generator is then $Q$ and the discount measure is
$\delta_j e^{-\delta_j\tau}\,d\tau$, where $\delta_j=r/s_j$.
This deterministic change of time preserves admissible reports,
discounted payoffs, and the resource constraint. We let
$d:=\delta_1-\delta_2>0$ and will use the common clock throughout.

Fix $\varepsilon>0$. By Lemma~\ref{lem:fh-density}, the slower economy
admits a bounded, feasible, incentive-compatible contract $A$ of finite
duration with welfare $W\geq V_{s_1,l}-\varepsilon$. For $u\geq0$ and
$\tau\geq u$, let $A_u^R(\tau)$ be the allocation at elapsed time
$\tau-u$ when $A$ starts at $u$ and uses only the reports on $[u,\tau]$.
For $h>0$, start $A$ at dates $kh$, $k=0,1,\ldots$, and for $k\geq1$ let:
\[
 B_h^R(\tau)=\sum_{kh\leq\tau}\omega_k e^{-d(\tau-kh)}A_{kh}^R(\tau),
 \ \omega_0=1,\ \omega_k=1-e^{-dh}.
\]
At every date this is a finite sum. For $A$, we use the construction in the proof of
Lemma~\ref{lem:fh-density}, evaluating each allocation in the average
from the reports at its grid dates, even when the reported history
is irregular. For each deterministic starting date $u$ and each progressively
measurable reporting strategy $R$, by the argument in the proof
of Lemma~\ref{lem:fh-local}, the allocation $A_u^R(\tau)$
is jointly measurable in the date $\tau\geq u$ and the realization
of tastes and private randomization.

At date zero, the total weight is one. Over each interval of length
$h$, the existing weights decline by the factor $e^{-dh}$. At the
next date, $nh$, the contract beginning there receives weight
$1-e^{-dh}$, bringing the total back to one. Thus, for
$\tau\in[nh,(n+1)h)$, the weights sum to $e^{-d(\tau-nh)}\leq1$.
Under truth-telling, stationarity implies, for $kh\leq\tau$:
\[
 \E[(A_{kh}^I(\tau))^l]=\E[(A^I(\tau-kh))^l].
 \]
By the feasibility of $A$, the right-hand side is at most one at a.e. date. This holds simultaneously for all $k$, since the union of the
countably many translates of the exceptional dates is null. Using the
convexity of $x^l$, with any remaining weight assigned to zero, gives, for a.e. date $\tau$:
\[
 \E[(B_h^I(\tau))^l]
 \leq \sum_{kh\leq\tau}\omega_k e^{-d(\tau-kh)}
             \E[(A_{kh}^I(\tau))^l]
 \leq 1.
\]

To verify incentives, fix an initial type $i$ and an admissible
reporting strategy $R$. For the contract beginning at $u=kh$, let
$v=\tau-u$. Since $d=\delta_1-\delta_2$, the decline in its weight
restores the discount rate $\delta_1$ over elapsed time $v$:
\[
 \delta_2 e^{-\delta_2(u+v)}e^{-dv}
 =e^{-\delta_2u}\frac{\delta_2}{\delta_1}\,
       \delta_1 e^{-\delta_1v}.
\]
Conditional on $I_0=i$ and $I_u=j$, future tastes follow the chain
started in state $j$ and are independent of the preceding private
history. Any use of that history in reports from $u$ onward can
therefore be reproduced by private randomization in $A$ starting
from type $j$. Let $w_j(A)$ denote that type's truthful payoff under
$A$ at discount rate $\delta_1$. By \eqref{eq:ic}, the expected payoff
under $R$, discounted to $u$ at rate $\delta_1$, is at most $w_j(A)$,
with equality under truth-telling.

Applying the discount identity to each starting date and summing the
non-negative payoffs using Tonelli's theorem, the expected payoff under
$B_h$ conditional on $I_0=i$ is at most
\[
 \frac{\delta_2}{\delta_1}\sum_{k\geq0}
   \omega_k e^{-\delta_2kh}\E_i[w_{I_{kh}}(A)].
\]
Truth-telling attains this bound for every initial type $i$, so $B_h$
satisfies \eqref{eq:ic}. By Lemma~\ref{lem:regular-report-comparison},
assigning zero on irregular reported histories preserves truthful
payoffs and the bound on every deviation.

By stationarity, $\E[w_{I_{kh}}(A)]=\sum_j\pi_jw_j(A)=W$, at every
starting date $kh$. Averaging the truthful payoff over initial types
and summing the geometric series gives, as $h\downarrow 0$:
\[
 W(B_h)=\frac{\delta_2}{\delta_1}
 \left(1+\frac{1-e^{-dh}}{e^{\delta_2h}-1}\right)W
 \longrightarrow
 \frac{\delta_2}{\delta_1}\left(1+\frac{d}{\delta_2}\right)W=W.
\]
Since $B_h$ is feasible and satisfies \eqref{eq:ic} for every $h>0$,
we thus obtain: $V_{s_2,l}\geq W\geq V_{s_1,l}-\varepsilon$.
Letting $\varepsilon\downarrow0$ proves the claim.
\end{proof}

For the report coefficients in \eqref{eq:gen-menu},
Lemma~\ref{lem:gen-contract} below verifies resource feasibility of the
allocation in \eqref{eq:gen-multiplicative} at every
date and gives a finite set of inequalities sufficient for global
incentive compatibility.

Consider the matrix $sQ+l\operatorname{diag}(d)$, where
$\operatorname{diag}(d)$ has diagonal entries $d_1,\ldots,d_n$
and zeros elsewhere. Let $\lambda_s^{\rm eig}$ be its eigenvalue
with the largest real part. This matrix has non-negative off-diagonal entries and is irreducible. We normalize its positive
right eigenvector $h_s$ by $\pi h_s=1$.
Define:
\begin{align}
 z_s&:=\lambda_s^{\rm eig}/l,\ \widetilde d_i^s:=d_i-z_s,\notag\\
 T_s&:=sQ+l\operatorname{diag}(\widetilde d^s),\ and \
 \widehat Q_s:=\operatorname{diag}(h_s)^{-1}
                       T_s\operatorname{diag}(h_s).
                       \label{eq:gen-eigen}
\end{align}
The matrix $\widehat Q_s$ is a Markov generator. Let
$\widehat\pi_s$ be its invariant distribution and let
$\varpi_{s,i}:=\pi_i h_{s,i}$. Define the finite bound:
\begin{equation}\label{eq:gen-resource-factor}
 M_s:=\max\left\{1,
  \sum_i\widehat\pi_{s,i}\frac{(a_i^{\mathrm{FI}})^l}{h_{s,i}}
  +\|\varpi_s-\widehat\pi_s\|_1
                       \max_i\frac{(a_i^{\mathrm{FI}})^l}{h_{s,i}}\right\}.
\end{equation}

Lemma \ref{lem:gen-contract} uses the Markov transition law to bound resource use at each date and determine how quickly each type’s truthful utility approaches full-information welfare as switching becomes rapid. Employing the RIRM then shows that checking one inequality for each pair of true and reported tastes suffices to rule out every profitable deviation.

\begin{lemma}
\label{lem:gen-contract}
For every $s>0$, the contract \eqref{eq:gen-multiplicative} is
resource feasible. Let:
\begin{equation}\label{eq:gen-v}
 v^s=\left[rI_n-sQ-\operatorname{diag}(\widetilde d^s)\right]^{-1}
                              r(\theta_i a_i^{\mathrm{FI}})_{i=1}^n.
\end{equation}
This inverse exists and $v^s>0$. If
\begin{equation}\label{eq:gen-ic-test}
 r\theta_i(a_i^{\mathrm{FI}}-a_j^{\mathrm{FI}})+(d_i-d_j)v_i^s\geq0
                         \quad\text{for all }i,j,
\end{equation}
the contract is globally incentive compatible and implies welfare
$M_s^{-1/l}\pi v^s$ and initial conditional utilities
$M_s^{-1/l}v_i^s$. Finally, as $s\to\infty$,\footnote{Here, $\mathbf 1$ denotes the $n$-dimensional column vector of ones.}
\[
 M_s=1+O(s^{-1}),\ and \ v^s=F\mathbf 1+O(s^{-1}).
\]

\end{lemma}

\begin{proof}
Under truthful reporting, resource use before rescaling is
$Z_t^l(a_{I_t}^{\mathrm{FI}})^l$. The second factor depends
only on the taste at date $t$, while the first accumulates at rate
$l\widetilde d_i^s$ whenever the taste is $i$. Using the finite-state Feynman-Kac formula to account for this accumulation by adding
$l\operatorname{diag}(\widetilde d^s)$ to the taste generator $sQ$, under initial tastes distributed according to $\pi$, we obtain:\footnote{\cite{HS2009} use the finite-state Feynman-Kac formula to value a future payoff whose weight changes at a rate determined by the current Markov state.
Their example allows the weight to change when the state jumps as well.
Setting that additional change to zero gives exactly the formula used in Lemma~\ref{lem:gen-contract}.
In our proof, the state is the agent's taste, and the formula computes expected resource use under truthful reporting.}
\[
 \E_\pi[Z_t^l (a_{I_t}^{\mathrm{FI}})^l]
 =\pi e^{tT_s}(a^{\mathrm{FI}})^l
 =\varpi_s e^{t\widehat Q_s}((a^{\mathrm{FI}})^l/h_s)\leq M_s,
\]
where the last inequality
uses invariance of $\widehat\pi_s$ and contraction of a Markov
semigroup in the supremum norm. Applying the same Feynman-Kac formula with initial taste $i$ and
the vector $h_s$ in place of $(a^{\mathrm{FI}})^l$ gives:
\[
 \E_i\!\left[Z_t^l h_{s,I_t}\right]
   =(e^{tT_s}h_s)_i=h_{s,i},
\]
where the last equality follows from $T_s h_s=0$.
Since $h_{s,I_t}\geq\min_j h_{s,j}>0$, it follows that:
\[
 \sup_{t\geq0}\E_i[Z_t^l]
 \leq \frac{h_{s,i}}{\min_j h_{s,j}}.
\]
H\"older's inequality implies that
$\E_i\int_0^\infty\rho Z_t\theta_{I_t}a_{I_t}^{\mathrm{FI}}dt$ is finite.
By the Feynman-Kac formula, the $(i,j)$ entry of
$e^{t(sQ+\operatorname{diag}(\widetilde d^s))}$ is
$\E_i[Z_t\ind_{\{I_t=j\}}]$, which is uniformly bounded in $t$ by
the preceding moment bound. Integrating this matrix against
$re^{-rt}\,dt$ gives $r[rI_n-sQ-\operatorname{diag}(\widetilde d^s)]^{-1}$.
Applying it to the flow utility vector
$(\theta_i a_i^{\mathrm{FI}})_{i=1}^n$ yields \eqref{eq:gen-v}.

For the large-$s$ estimates, let $\lambda(\epsilon)$ be the dominant
eigenvalue of $Q+\epsilon\operatorname{diag}(d)$. The zero eigenvalue
of $Q$ is simple, with normalized left and right eigenvectors $\pi$
and $\mathbf 1$. To obtain the right eigenvector $h(\epsilon)$ normalized by $\pi h(\epsilon)=1$ and its eigenvalue $\lambda(\epsilon)$, we apply the analytic implicit function theorem to
$((Q+\epsilon\operatorname{diag}(d))h-\lambda h,\pi h-1)=0$.
At $(\epsilon,h,\lambda)=(0,\mathbf1,0)$, the derivative in
$(h,\lambda)$ maps a direction $(v,\mu)\in\mathbb R^n\times\mathbb R$ to $(Qv-\mu\mathbf1,\pi v)$.
Its kernel is zero since $\pi Q=0$ and
$\ker Q=\operatorname{span}\{\mathbf1\}$. Thus, the normalized
eigenpair is analytic near zero. Its eigenvector remains positive,
so its eigenvalue is dominant by irreducibility.
Differentiating the eigenvector equation at $\epsilon=0$ and using
$h(0)=\mathbf 1$ and $\lambda(0)=0$ gives:
\[
 Qh'(0)+d=\lambda'(0)\mathbf 1.
\]
Taking the stationary mean of both sides and using $\pi Q=0$ and
$\pi\mathbf 1=1$ gives $\lambda'(0)=\pi d$, which vanishes by
\eqref{eq:gen-menu}. Thus, $z_s=s\lambda(l/s)/l=O(s^{-1})$
and $h_s=\mathbf 1+O(s^{-1})$. Equation~\eqref{eq:gen-eigen} gives
$\widehat Q_s/s=Q+O(s^{-1})$. Simplicity of the zero eigenvalue
then implies $\widehat\pi_s=\pi+O(s^{-1})$. Substituting in
\eqref{eq:gen-resource-factor} and using $\sum_i\pi_i (a_i^{\mathrm{FI}})^l=1$ yields
$M_s=1+O(s^{-1})$.

Resource feasibility gives $\pi v^s\leq F M_s^{1/l}$. Since $v^s>0$
and $M_s=1+O(s^{-1})$, each component satisfies
$0<v_i^s\leq F M_s^{1/l}/\pi_i$, so $v^s$ is uniformly bounded for
large $s$. Rearranging \eqref{eq:gen-v} gives:
\[
 sQv^s=(r+z_s)v^s-\operatorname{diag}(d)v^s
       -r(\theta_i a_i^{\mathrm{FI}})_i.
\]
The right-hand side is bounded, so $Qv^s=O(s^{-1})$. Let
$y^s:=v^s-(\pi v^s)\mathbf 1$. Then $\pi y^s=0$ and $Qy^s=Qv^s$.
Since $\pi Q=0$ and irreducibility implies
$\ker Q=\operatorname{span}\{\mathbf 1\}$, the restriction of $Q$ to
$\{x:\pi x=0\}$ is invertible. Its inverse is independent of $s$,
so $y^s=O(s^{-1})$.

Taking the stationary mean of the displayed equation and using
$\pi d=0$ and $\sum_i\pi_i\theta_i a_i^{\mathrm{FI}}=F$ gives:
\[
 (r+z_s)\pi v^s=rF+\sum_i\pi_i d_i y_i^s.
\]
Subtracting $(r+z_s)F$ from both sides gives:
\[
 \pi v^s-F
 =\frac{\sum_i\pi_i d_i y_i^s-z_sF}{r+z_s}.
\]
The numerator is $O(s^{-1})$ because $y^s=O(s^{-1})$ and
$z_s=O(s^{-1})$. Since $r>0$, the denominator is at least $r/2$
for all sufficiently large $s$. Thus, $\pi v^s-F=O(s^{-1})$.
By definition, $y_i^s=v_i^s-\pi v^s$ is the difference between
type $i$'s truthful utility and its stationary mean. Thus,
\[
 \max_i |v_i^s-F|
 \leq \max_i |y_i^s|+|\pi v^s-F|
 =O(s^{-1}),
\]
where the first term is bounded by the estimate for $y^s$ and the
second by the estimate for $\pi v^s$. Hence the rate holds uniformly
over initial types.

For any reporting strategy, define:
\[
 \mathcal S_{ij}=rv_i^s-s(Qv^s)_i-\widetilde d_j^sv_i^s-r\theta_i a_j^{\mathrm{FI}}.
\]
The resolvent equation gives $\mathcal S_{ii}=0$, and
\eqref{eq:gen-ic-test} gives $\mathcal S_{ij}\geq0$. Applying integration by parts to the product $Z_t v^s_{I_t}$
gives the RIRM identity:
\begin{equation}\label{eq:gen-mult-itm}
 v_i^s=
 \E_i\int_0^T\rho(t)\theta_{I_t}Z_ta_{R_t}^{\mathrm{FI}}dt+
 \E_i\int_0^T e^{-rt}Z_t\mathcal S_{I_tR_t}dt+
 \E_i[e^{-rT}Z_Tv^s_{I_T}].
\end{equation}
On $[0,T]$, $Z_t\leq\exp(T\|\widetilde d^s\|_\infty)$.
Since the taste process has finitely many states and bounded transition
rates, the compensated integral over changes in the agent's true taste
is a martingale starting at zero and therefore has mean zero under
every admissible reporting strategy. Dropping the two non-negative terms on the right and letting
$T\to\infty$ bounds its payoff by $v_i^s$. Along the truth-telling path, $\mathcal S_{I_t R_t}=\mathcal S_{I_t I_t}=0$,
and, by H\"older's inequality, the uniform $l$th-moment bound on $Z$ gives
$e^{-rT}\E_i[Z_T v^s_{I_T}]\to0$.
Thus, truth-telling attains the bound. Since flow utility is linear in the utility index,
multiplying the allocation by $M_s^{-1/l}>0$ multiplies the payoff
under every reporting strategy by the same factor. Thus, for each
initial taste, truth-telling remains optimal after rescaling.

\end{proof}

\phantomsection\label{proof:fast-clearing}
\begin{proof}[{Proof of Corollary~\ref{cor:fast-immiseration}}]

Let $A^0$ denote the contract in \eqref{eq:gen-multiplicative}, and let:
\[
 Z_t^R=\exp\!\left(\int_0^t(d_{R_v}-z_s)\,dv\right).
\]
The factor $Z_t^R$ captures the cumulative effect of past reports
on the allocation at date $t$. In the time variable $\tau=rt$, the discount rate is one, the taste
generator is $(s/r)Q$, and the coefficient of report $i$ is
$d_i/r=(\pi k-k_i)/F$, by \eqref{eq:gen-menu}. Dividing the matrix in
the eigenvector equation \eqref{eq:gen-eigen} by $r$ leaves its
normalized eigenvector $h_s$ unchanged and replaces $z_s$ by $z_s/r$.
The change of time preserves discounted payoffs and resource use at the corresponding dates. Thus, the estimates in
Lemma~\ref{lem:gen-contract} and its proof apply with $r/s$ in place
of $1/s$. In particular, for all sufficiently large $s/r$,
Proposition~\ref{th:gen-upper} gives global incentive compatibility
of $A^0$, as well as $0\leq F-W(A^0)=O(r/s)$.

\smallskip

\emph{(1)} To determine the adjustment needed at each date, let
$C_s(t):=\E[(Z_t^I a_{I_t}^{\mathrm{FI}})^l]$ denote aggregate truthful
consumption before normalization. Set
$f_i=(a_i^{\mathrm{FI}})^l/h_{s,i}$. By
Lemma~\ref{lem:gen-contract},
\[
 C_s(t)=\varpi_s e^{t\widehat Q_s}f.
\]
Since $\varpi_s f=1$ and $\widehat\pi_s$ is invariant under
$e^{t\widehat Q_s}$, we have:
\[
 C_s(t)-1=(\varpi_s-\widehat\pi_s)(e^{t\widehat Q_s}f-f).
\]
Each entry of $e^{t\widehat Q_s}f$ is a weighted average of the
entries of $f$. Since $h_s=\mathbf 1+O(r/s)$ and
$\|\varpi_s-\widehat\pi_s\|_1=O(r/s)$, it follows that:
\[
 \sup_{t\geq0}|C_s(t)-1|
 \leq 2\|\varpi_s-\widehat\pi_s\|_1\|f\|_\infty
 =O(r/s).
\]
Set $\phi(t)=C_s(t)^{-1/l}$ and assign
$a^R(t)=\phi(t)Z_t^R a_{R_t}^{\mathrm{FI}}$. Then,
$\E[(a^I(t))^l]=1$ at every date and
$\sup_{t\geq0}|\phi(t)-1|=O(r/s)$.

To verify incentives after this adjustment, let $w_i(t)$ be truthful
continuation utility at date $t$ conditional on taste $i$, with the
current factor $Z_t$ set to one. Let
$B=sQ+\operatorname{diag}(d-z_s\mathbf 1)$ be a matrix combining taste transition rates with the growth rates
of $Z^I$ under truth-telling, 
and
$g_i=\theta_i a_i^{\mathrm{FI}}$ be type $i$'s flow utility
under full information. The Markov property and the
Feynman--Kac formula used in Lemma~\ref{lem:gen-contract} give:
\[
 w(t)=\int_0^\infty re^{-ru}e^{uB}g\,\phi(t+u)\,du.
\]
With $\phi$ replaced by one, this integral equals $v^s$ in
\eqref{eq:gen-v}. Since the integrand is non-negative, we have:
\[
 |w_i(t)-v_i^s|
 \leq v_i^s\sup_{v\geq0}|\phi(v)-1|.
\]
Hence, $w_i(t)=F+O(r/s)$, uniformly in $i$ and $t$. The matrix
$e^{uB}$ is bounded in $u$ by the moment estimate in
Lemma~\ref{lem:gen-contract}, and $\phi$ is continuous. Thus, writing the
integral with lower limit $t$ and then differentiating gives:
\[
 w'(t)+Bw(t)-rw(t)+r\phi(t)g=0.
\]
For a true taste $i$ and report $j$, define:
\[
 S_{ij}(t)
 =r\phi(t)\theta_i(a_i^{\mathrm{FI}}-a_j^{\mathrm{FI}})
  +(d_i-d_j)w_i(t).
\]
Since $F(d_i-d_j)=-r(k_i-k_j)$, the preceding estimates together with
\eqref{eq:gen-menu-margin} imply that, for $i\ne j$,
$S_{ij}(t)/r=m_{ij}+O(r/s)$, uniformly in $t$.
There are finitely many such pairs and every $m_{ij}$ is strictly
positive. Thus, for all sufficiently large $s/r$, we have $S_{ij}(t)>0$
whenever $i\ne j$, while $S_{ii}(t)=0$ at every date.

Fix an initial type $i$, an admissible strategy $R$, and $T<\infty$.
Applying integration by parts to $e^{-rt}Z_t^R w_{I_t}(t)$ and using
the differential equation for $w$ gives:
\[
\begin{aligned}
 w_i(0)
 &=\E_i\int_0^T\theta_{I_t}a^R(t)\,dm(t)
   +\E_i\int_0^T e^{-rt}Z_t^R S_{I_tR_t}(t)\,dt \\
 &\quad+\E_i[e^{-rT}Z_T^R w_{I_T}(T)].
\end{aligned}
\]
As in \eqref{eq:gen-mult-itm}, since $Z^R$ and $w$ are bounded on $[0,T]$, the compensated taste-transition term
has mean zero. The last
two terms above are non-negative, so $w_i(0)$ bounds the
payoff under every strategy as $T\to\infty$. Under truth-telling, the
second term is zero and the last tends to zero, since $w$ is bounded
and $\sup_T\E_i[(Z_T^I)^l]<\infty$. Truth-telling therefore attains
$w_i(0)$. This proves global incentive compatibility. Ex ante welfare
is $\pi w(0)$, so feasibility and the estimate for $w$ give
$0\leq F-\pi w(0)=O(r/s)$.

Under truth-telling,
\[
 c_t=(\phi(t)Z_t^I a_{I_t}^{\mathrm{FI}})^l,\ and \
 U_t=Z_t^I w_{I_t}(t).
\]
The second identity follows by conditioning on the taste history at
each fixed $t$. It holds simultaneously at all rational dates a.s.,
and hence at all dates by right continuity. The factors
$\phi(t)$, $a_{I_t}^{\mathrm{FI}}$, and $w_{I_t}(t)$ are bounded
above and away from zero. Thus, $c_t$ and $U_t$ are positive at every
finite date, and their logarithmic rates are determined by $Z_t^I$.
By the ergodic theorem and $\pi d=0$, we have:
\[
 \frac{\log Z_t^I}{t}
 =\frac1t\int_0^t d_{I_v}\,dv-z_s
 \longrightarrow -z_s \ \text{a.s.}
\]
To verify that $z_s>0$, divide the $i$th eigenvector equation in
\eqref{eq:gen-eigen} by $h_{s,i}$ and average using weights $\pi_i$.
Using $\pi Q\log h_s=0$ gives:
\[
 lz_s=s\sum_i\sum_{j\ne i}\pi_iq_{ij}
 \left(\frac{h_{s,j}}{h_{s,i}}-1
              -\log\frac{h_{s,j}}{h_{s,i}}\right).
\]
Note that each summand is non-negative. Equality would require $h_{s,j}=h_{s,i}$,
whenever $q_{ij}>0$. Irreducibility would then make $h_s$ constant,
and the eigenvector equation would make $d$ constant, thus contradicting 
\eqref{eq:gen-menu}. Therefore, the asserted rates are $-lz_s$ for
consumption and $-z_s$ for continuation utility.

\smallskip

\emph{(2)} We first show that $A^0$ leaves a strictly positive share
of the endowment unused at sufficiently late dates. Irreducibility of
$\widehat Q_s$ gives
\[
 C_s(t)\longrightarrow C_s^\infty:=\widehat\pi_s f.
\]
By \eqref{eq:gen-eigen} and $\pi Q=0$, the $i$th entry of
$\varpi_s\widehat Q_s$ is $l\pi_i h_{s,i}(d_i-z_s)$. Since the
$d_i$ are distinct, this row vector is non-zero. Hence,
$\varpi_s\ne\widehat\pi_s$, and \eqref{eq:gen-resource-factor} gives
$M_s>C_s^\infty$. Aggregate truthful consumption under $A^0$ therefore
converges to $C_s^\infty/M_s<1$.

Let $a_t^0$ denote the truthful allocation under $A^0$. At each date
$t$, choose $b(t)\in[0,1]$ so that
\[
 \E[(a_t^0+b(t))^l]=1.
\]
The left-hand side is continuous and strictly increasing in the
added amount, is at most one at zero, and is at least one at one.
Strict monotonicity of the expectation in the added amount ensures
uniqueness. Moreover, for every rational $x\in[0,1]$,
$b(t)>x$ if and only if $\E[(a_t^0+x)^l]<1$. Since the expectation
is Borel in $t$ for each fixed $x$, so is $b(t)$. Adding $b(t)$ under every report
exhausts the endowment at every date. For each initial type, this
addition gives the same expected payoff under every strategy, so it
preserves global incentive compatibility.

Nest, by Minkowski's inequality, we have:
\[
 b(t)\geq1-\|a_t^0\|_{L^l(\PP)}
      =1-\bigl(C_s(t)/M_s\bigr)^{1/l}.
\]
The right-hand side of the above expression has a strictly positive limit. For each fixed
pair $(r,s)$ under consideration, there are therefore $\delta>0$
and $T<\infty$ such that $b(t)\geq\delta$, for all $t\geq T$.
From time $T$ onward, consumption is at least $\delta^l$ and truthful
continuation utility is at least $\theta_1\delta$ a.s. Finally, adding $b(t)$ in utility units to the allocation under every
report at date $t$ raises ex ante welfare by:
\[
 \int_0^\infty \E[\theta_{I_t}]b(t)\,dm(t)
 =\int_0^\infty b(t)\,dm(t)>0,
\]
where the equality follows from stationarity and $\pi\theta=1$. The full-information welfare
loss is therefore bounded above by $F-W(A^0)=O(r/s)$.
\end{proof}

Lemma~\ref{lem:gen-imitation} bounds the gain from imitating the
highest taste under the full-information allocation and the change
in that gain between two resource-feasible contracts.

\begin{lemma} 
\label{lem:gen-imitation}
Fix $s>0$ and let $H=n$. Suppose $q_{Hj}>0$, for every $j\ne H$, and choose $k<H$, with $q_{kH}>0$. Let $q_i^{\rm out}:=\sum_{j\ne i}q_{ij}$ be
the exit rate from state $i$ under $Q$, and let $d_0=1+q_H^{\rm out}$.
Define:
\begin{align}
 C_Q&:=\frac1{q_{kH}}+
       \sum_{j\ne H}\frac{(d_0+q_{Hj})^2}
                              {q_{kH}^2q_{Hj}},\notag\\
 D_Q&:=\max\left\{\frac1{q_{kH}},
          \max_{j\ne H}\frac{d_0+q_{Hj}}{q_{kH}q_{Hj}}\right\},
 \ \bar q:=\max\{2,q\},\notag\\
 c_{\bar q}^{\rm Tay}&:=\frac{\bar q(\bar q-1)}2(3/2)^{\bar q-2},\
 \kappa_s:=\min\left\{\frac{s}{2D_Q},
                         \sqrt{\frac{rs}{2c_{\bar q}^{\rm Tay}C_Q}}\right\},\notag\\
 and \ L_{\bar q}&:=\theta_H(2^{1/\bar q}+1).
                         \label{eq:gen-deviation-constants}
\end{align}
For the reporting strategy $R$ in the proof of
Proposition~\ref{th:gen-lower}, let $G_s(a)$ be its ex ante gain at
contract $a$. Then, at the full-information rule $a^{\mathrm{FI}}$,
\[
 G_s(a^{\mathrm{FI}})\geq
 \frac{\pi_k\theta_k(a_H^{\mathrm{FI}}-a_k^{\mathrm{FI}})\kappa_s}
      {r+\kappa_s+s(d_0+q_k^{\rm out})}.
\]
For any two resource-feasible contracts $a,\tilde a$,
$|G_s(a)-G_s(\tilde a)|\leq L_{\bar q}\|a-\tilde a\|_{\underline l}$, where
$\underline l:=\bar q/(\bar q-1)=\min\{2,l\}$ and the norm is taken under $\nu_s$.
\end{lemma}

\begin{proof}
Let $\PP^R$ denote the joint law of $(I,S)$ under the deviation.
Then $p_i(t):=\PP^R(I_t=i,S_t=1)$ is the probability that,
at date $t$, the agent's true taste is $i$ and the deviation directs
the agent to report the highest taste $H$. The Kolmogorov forward
equation gives the rate of change of $p_k(t)$ as the flow
of probability into state $(k,1)$ minus the flow out. The agent enters
$(k,1)$ from $(k,0)$ at rate $\kappa_s$ or from $(i,1)$ at rate
$sq_{ik}$ for $i\ne k$. The agent leaves $(k,1)$ when $S$ returns
to zero or the taste changes, at total rate $s(d_0+q_k^{\rm out})$.
Since the true taste has stationary distribution $\pi$,
$\PP^R(I_t=k,S_t=0)=\pi_k-p_k(t)$. Hence:
\begin{equation}\label{eq:gen-imitation-forward}
 p_k'(t)
 =\kappa_s\bigl(\pi_k-p_k(t)\bigr)
  +s\sum_{i\ne k}q_{ik}p_i(t)
  -s(d_0+q_k^{\rm out})p_k(t),
 \ p_k(0)=0.
\end{equation}
Integrating the forward equation against $dm(t)=\rho(t)\,dt$, using
$p_k(0)=0$ and $0\leq p_k\leq1$, gives:
\[
 \int p_k\,dm\ \geq\
 \frac{\pi_k\kappa_s}{r+\kappa_s+s(d_0+q_k^{\rm out})}.
\]
The flow gain under $a^{\mathrm{FI}}$ is non-negative in every state and equals
$\theta_k(a_H^{\mathrm{FI}}-a_k^{\mathrm{FI}})$ in $(k,1)$. This implies the first assertion.

For the second bound, let $f_t$ be the conditional probability of
$S_t=1$ given the reported history under the deviation. This is zero
at date zero and whenever $R_t\ne H$. At a reported transition $k\to H$
it equals $\kappa_s/(s q_{kH}+\kappa_s)$, and at any other
transition into $H$ it is zero. While the report remains $H$, the
conditional intensity of report change is given by:
\[
 \lambda^{R}_t=s q_H^{\rm out}(1-f_{t-})
       +s d_0\PP^R(I_{t-}\ne H,S_{t-}=1\mid R_{[0,t)}).
\]
Between report changes the probability of $S_t=1$
decays at rate $s d_0$, and the conditional probability of
observing no change decays at hazard $\lambda^{R}_t$. Thus,
$f'_t=(-s d_0+\lambda^{R}_t)f_t
\leq-s(d_0-q_H^{\rm out})(1-f_t)f_t\leq0$, implying:
\begin{equation}\label{eq:gen-filter-bound}
 0\leq f_t\leq\frac{\kappa_s}{s q_{kH}+\kappa_s}.
\end{equation}

Whenever the preceding report is $i$, we write $\delta_{ij}(t)$ for the predictable intensity of a report change to $j\ne i$ under the deviation minus its truthful intensity $sq_{ij}$. In particular, $\delta_{kH}(t)=\kappa_s$. For $H\to j$, $j\ne H$,
the intensity increment is:
\[
 \delta_{Hj}(t)=s d_0\PP^R(I_{t-}=j,S_{t-}=1\mid R_{[0,t)})
                 -s q_{Hj}f_{t-}.
\]
All other report intensities equal the truthful intensities.
In particular, off-diagonal edges with $q_{ij}=0$ have zero intensity
under both laws. For each $i$, let $E_i=\{j\ne i:q_{ij}>0\}$.
By \eqref{eq:gen-deviation-constants} and \eqref{eq:gen-filter-bound},
$|\delta_{ij}|/(s q_{ij})\leq1/2$, for $j\in E_i$, and
$\sum_{j\in E_i}\delta_{ij}^2/(s q_{ij})\leq C_Q\kappa_s^2/s$.
The reported and truthful histories have the same initial law, and
the bounded intensity ratios give a likelihood ratio $\Lambda_t$ of the
deviating report law with respect to the truthful report law on histories
through $t$. Under the truthful law, the likelihood formula for changes in reporting
intensities \citep{Bremaud1981} gives the following bound for a.e.\
$t$:\footnote{Suppose the report just before $t$ is $i$, and let
$x_{ij}(t):=\delta_{ij}(t)/(s q_{ij})$, for $j\in E_i$. A change from
$i$ to $j$ multiplies $\Lambda^{\bar q}$ by
$(1+x_{ij}(t))^{\bar q}$. Between report changes, $\Lambda^{\bar q}$
has proportional rate of change equal to $-\bar q\sum_{j\in E_i}\delta_{ij}(t)$.
Since a truthful report changes from $i$ to $j$ at rate $s q_{ij}$,
the conditional drift of $\Lambda^{\bar q}$ is given by:
\[
 \Lambda_{t-}^{\bar q}\sum_{j\in E_i}s q_{ij}
 \bigl[(1+x_{ij}(t))^{\bar q}-1-\bar q x_{ij}(t)\bigr].
\]
For $|x|\leq 1/2$, Taylor's theorem bounds the expression in brackets
by $c_{\bar q}^{\rm Tay}x^2$. Taking expectations and applying the
preceding bound on $\sum_{j\in E_i}\delta_{ij}(t)^2/(s q_{ij})$ gives
the first inequality below. The second follows from the choice of
$\kappa_s$ in \eqref{eq:gen-deviation-constants}.}
\[
 \frac{d}{dt}\E\Lambda_t^{\bar q}
 \leq \frac{c_{\bar q}^{\rm Tay} C_Q\kappa_s^2}{s}\E\Lambda_t^{\bar q}
 \leq \frac r2\E\Lambda_t^{\bar q} .
\]
Since $\Lambda_0=1$, integration gives
$\int_0^\infty\rho(t)\E\Lambda_t^{\bar q}\,dt\leq2$.

Let $\overline\theta_t$ be the conditional mean true taste given
the reported history under the deviation. For each history generated by truth-telling, let
$\xi_t^R:=\Lambda_t\overline\theta_t-\theta_{I_t}$ be the difference
between the likelihood-weighted conditional mean taste under the
deviation and the realized taste. Both tastes are bounded by
$\theta_H$, so the triangle inequality and the preceding moment
bound imply:
\[
 \|\xi^R\|_{\bar q}
 \leq \theta_H\bigl(\|\Lambda\|_{\bar q}+1\bigr)
 \leq \theta_H\bigl(2^{1/\bar q}+1\bigr)=L_{\bar q}.
\] Changing measure at each
date and integrating gives $G_s(a)=\int\xi^R a\,d\nu_s$. Since $\|a\|_{\underline l}\leq\|a\|_l\leq1$, both payoffs
are finite by H\"older's inequality.
The same inequality then bounds the change in the gain from
misreporting by:
\[
 |G_s(a)-G_s(\tilde a)|
 =\left|\int \xi^R(a-\tilde a)\,d\nu_s\right|
 \leq \|\xi^R\|_{\bar q}\,\|a-\tilde a\|_{\underline l}
 \leq L_{\bar q}\,\|a-\tilde a\|_{\underline l}.
\]
\end{proof}

The next Lemma studies the Welfare loss relative to the full information economy.

\begin{lemma}
\label{lem:gen-welfare-distance}
Let $\underline l:=\min\{2,l\}$, $a_{\min}^{\mathrm{FI}}:=\min_i a_i^{\mathrm{FI}}$, and define:
\begin{equation}\label{eq:gen-coercivity-constant}
 c_l:=\begin{cases}
 F(l-1)/2^{3-l},&1<l<2,\\
 3F(l-1)(a_{\min}^{\mathrm{FI}}/2)^{l-2}/8,&l\geq2.
 \end{cases}
\end{equation}
Every resource-feasible allocation $a$ satisfies $F-W(a)\geq c_l\|a-a^{\mathrm{FI}}\|_{\underline l}^2$,
where $a_t^{\mathrm{FI}}=a_{I_t}^{\mathrm{FI}}$.
\end{lemma}

\begin{proof}
Fix a resource-feasible allocation $a$. By \eqref{eq:gen-bregman},
\[
 F-W(a)\geq \frac{F}{l}\int B_l(a,a^{\mathrm{FI}})\,d\nu_s .
\]
For $x\geq0$ and $y=a_i^{\mathrm{FI}}>0$, Taylor's formula gives:
\[
 B_l(x,y)
 =l(l-1)(x-y)^2
   \int_0^1(1-u)\bigl((1-u)y+ux\bigr)^{l-2}\,du .
\]

Suppose first that $l\geq2$. For $0\leq u\leq1/2$,
$(1-u)y+ux\geq y/2\geq a_{\min}^{\mathrm{FI}}/2$. Restricting the integral
to this interval and using $\int_0^{1/2}(1-u)\,du=3/8$ implies:
\[
 B_l(x,y)\geq
 \frac{3l(l-1)}{8}(a_{\min}^{\mathrm{FI}}/2)^{l-2}(x-y)^2 .
\]
Integrating at $(x,y)=(a_t,a_{I_t}^{\mathrm{FI}})$ gives the stated welfare
bound with $\underline l=2$.

For $1<l<2$, we apply Lemma~\ref{lem:power-cost-bounds} to $a$ and $a^{\mathrm{FI}}$.
Combining this estimate with $\|a+a^{\mathrm{FI}}\|_l\leq 2$
and \eqref{eq:gen-bregman} gives the claimed bound for $1<l<2$
with the stated constant.
\end{proof}

Lemma~\ref{lem:slow-estimates} uses the incentive constraints for
imitating another initial type to bound both the welfare gain over
autarky and the expected discounted divergence $B_l(a^{*,s},1)$ of
the optimal allocation from autarky. Both bounds are $O(s)$ as
$s\downarrow0$.

\begin{lemma}
\label{lem:slow-estimates}
For the weights in \eqref{eq:gen-slow-weights}, let
$\sigma_*:=\max_i \sigma_i$, $\varsigma_*:=\max_i \varsigma_i$,
$\Delta_*:=\theta_n-\theta_1$, $q_*:=\max_i(-q_{ii})$, and
$M_*:=\Delta_*(\sigma_*+\varsigma_*)$. Define:
\begin{align}
 \Psi_l(x)&:=\frac{l-1}{2l}(1+2x)_+^{q}
                      -x-\frac{l-1}{2l},\notag\\
 C_*&:=\sup_{0<|x|\leq M_*}\frac{\Psi_l(x)}{x^2},
          \qquad \left.\frac{\Psi_l(x)}{x^2}\right|_{x=0}
                         =\frac1{l-1}.
                                      \label{eq:gen-slow-constant}
\end{align}
For each $s>0$, the constant $C_*$ in \eqref{eq:gen-slow-constant}
is finite and independent of $s$. The conditional mean taste satisfies
$|\theta_i^{\rm av}(t)-\theta_i|\leq\Delta_*\min\{s q_*t,1\}$,
for every initial type $i$ and date $t\geq0$. For the optimal
allocation $a^{*,s}$, we have:
\begin{align}
 1<V_{s,l}&\leq \min\{F,1+C_*K_s\},\notag\\
 \E\int\rho(t)B_l(a_t^{*,s},1)dt&\leq2l C_*K_s,\notag\\
 K_s&\leq2\Delta_*^2(\sigma_*^2+\varsigma_*^2)
                         \min\{s q_*/r,1\}.
                                      \label{eq:gen-slow-bounds}
\end{align}

\end{lemma}

\begin{proof}
To bound $K_s$, let $\epsilon_s(t):=\min\{s q_*t,1\}$. From any initial state,
the probability of at least one transition by $t$ is at most $\epsilon_s(t)$.
Thus, $|\theta_i^{\rm av}(t)-\theta_i|\leq\Delta_*\epsilon_s(t)$ and
$\E_i[(\theta_{I_t}-\theta_i)^2]\leq\Delta_*^2\epsilon_s(t)$. Conditional
on $I_0=i$, subtracting $\varrho_0^{s}=1$ in \eqref{eq:gen-slow-weights} gives:
\[
 \varrho_t^{s}-1=\sigma_i(\theta_{I_t}-\theta_i)
          -\pi_i^{-1}\sum_k\upsilon_{ki}(\theta_k^{\rm av}(t)-\theta_k).
\]
By \eqref{eq:gen-slow-weights},
$\varsigma_i:=\pi_i^{-1}\sum_k\upsilon_{ki}$ is the total weight on
the incentive constraints for imitating type $i$, divided by $\pi_i$.
Since each weight is non-negative and
$|\theta_k^{\rm av}(t)-\theta_k|\leq\Delta_*\epsilon_s(t)$ for every
$k$, the triangle inequality gives:
\[
 \left|\pi_i^{-1}\sum_k\upsilon_{ki}
       \bigl(\theta_k^{\rm av}(t)-\theta_k\bigr)\right|
 \leq \varsigma_i\Delta_*\epsilon_s(t).
\]
Conditional on $I_0=i$, both $\theta_i$ and $\theta_{I_t}$ lie in
$[\theta_1,\theta_n]$, so the change in taste is at most
$\Delta_*=\theta_n-\theta_1$ in absolute value. Thus
$|\sigma_i(\theta_{I_t}-\theta_i)|\leq\sigma_i\Delta_*$. Since $\epsilon_s(t)\leq1$, adding the two
bounds gives $|\varrho_t^s-1|\leq\Delta_*(\sigma_*+\varsigma_*)=M_*$.

For the second moment, applying $(x-y)^2\leq2x^2+2y^2$ to the same
two terms and using that
$\E_i[(\theta_{I_t}-\theta_i)^2]\leq\Delta_*^2\epsilon_s(t)$, gives:
\[
 \E_i[(\varrho_t^s-1)^2]
 \leq 2\Delta_*^2
 \bigl(\sigma_i^2\epsilon_s(t)+\varsigma_i^2\epsilon_s(t)^2\bigr)
 \leq 2\Delta_*^2(\sigma_*^2+\varsigma_*^2)\epsilon_s(t),
\]
where the last inequality uses $\epsilon_s(t)^2\leq\epsilon_s(t)$.
Taking expectations over the initial type and integrating over time
with respect to $m$ yields:
\[
 K_s\leq 2\Delta_*^2(\sigma_*^2+\varsigma_*^2)
          \int_0^\infty\epsilon_s(t)\,dm(t).
\]
Since $\epsilon_s(t)=\min\{s q_*t,1\}$, the remaining integral is
bounded above by the smaller of the integrals of $s q_*t$ and $1$. Since $dm(t)=r e^{-rt}\,dt$ has
total mass one and mean $1/r$, we have:
\[
 \int_0^\infty\epsilon_s(t)\,dm(t)\leq\min\{s q_*/r,1\}.
\]
Using $\int_0^\infty\epsilon_s(t)\,dm(t)\leq\min\{s q_*/r,1\}$
in the preceding upper bound for $K_s$ yields:
\[
 K_s\leq 2\Delta_*^2(\sigma_*^2+\varsigma_*^2)\min\{s q_*/r,1\},
\]
as asserted in \eqref{eq:gen-slow-bounds}.

For $|x|\leq M_*$, maximizing $x(z-1)-B_l(z,1)/(2l)$ over $z\geq0$
gives $\Psi_l(x)$ at $z=(1+2x)_+^{1/(l-1)}$.\footnote{Recall that, for any real number $y$, $y_+:=\max\{y,0\}$ denotes its positive part.} The quotient in
\eqref{eq:gen-slow-constant} extends continuously to zero, so
$\Psi_l(x)\leq C_*x^2$ with $C_*<\infty$ independent of $s$.
Take $a=a^{*,s}$. Resource exhaustion implies
$\int(a-1)\,d\nu_s=-l^{-1}\int B_l(a,1)\,d\nu_s$. Using
$\E \varrho_t^{s}=1$ in \eqref{eq:gen-slow-dual} and applying the scalar
bound with $x=\varrho_t^{s}-1$ and $z=a_t$ yields:
\[
 V_{s,l}-1+\frac{1}{2l}\int B_l(a,1)\,d\nu_s\leq C_*K_s.
\]
The first two bounds in \eqref{eq:gen-slow-bounds} then follow from
$B_l\geq0$ and $1<V_{s,l}\leq F$.
\end{proof}

\section[Technical results for long-run consumption]{\texorpdfstring{\textbf{Technical results for long-run consumption}}{Technical results for long-run consumption}}
\label{app:immiseration}

The lemmas supporting Theorem~\ref{th:immiseration} assume \eqref{eq:imm-report}.
Recall that $k:=\theta_L/\theta_H$,
$q:=l/(l-1)$, and $\gamma:=q-1$. Fix $0<\zeta<1/l$. Identities for consumption hold
in product measure and we evaluate each continuation cost for the planner's problem by discounting future expenditures back to the date the continuation begins. 

Lemma~\ref{lem:imm-dual} establishes existence and uniqueness of the optimal
truthful allocation, while Lemma~\ref{lem:imm-canonical} gives the
continuation equations for the case of two tastes.

\begin{lemma}\label{lem:imm-dual}
Let $\mathcal C_{\rm up}$ be the cone of truthful allocations that are implementable
under \eqref{eq:imm-report}. The planner's problem has a unique optimal
allocation $\bar{a}$ in $L^l(\nu)$. The optimal allocation exhausts the endowment a.e., and has value:
\begin{align}
 V&=\inf_{p\in L^\infty(m),\ p\geq\zeta}\mathcal D(p),
                                \label{eq:imm-duality}\\
 \mathcal D(p)&=\int p\,dm+
       \sup_{a\in\mathcal C_{\rm up}}\left\{W(a)-\E\int p a^l\,dm\right\}.\notag
\end{align}
At each $p$, the individual maximizer $a^{p,\rm up}$ is unique in
$L^l(\nu)$, $W(a^{p,\rm up})=l\E\int p(a^{p,\rm up})^l\,dm$, and
\begin{equation}\label{eq:imm-recovery}
 \zeta\E\int B_l(\bar{a},a^{p,\rm up})\,dm\leq\mathcal D(p)-V .
\end{equation}
For every minimizing price sequence $(p_n)$ in \eqref{eq:imm-duality},
$a^{p_n,\rm up}\to\bar a$ in $L^l(\nu)$.
\end{lemma}

\begin{proof}
Since \eqref{eq:imm-report} depends only on the taste and the report,
the same reporting strategies are admissible under every contract,
and truth-telling is among them. Fix an initial type $i$ and an
admissible strategy $R$. By linearity of utility in the allocation,
a non-negative linear combination of incentive-compatible allocations
gives the same linear combination of their payoff gains from
truth-telling over $R$. Thus, this gain is non-negative. Adding
a deterministic allocation $b(t)\geq0$ on every reported history
preserves the same inequality, since it adds
$\E_i\int_0^\infty\theta_{I_t}b(t)\,dm(t)$ to both payoffs. Take a sequence of implementing contracts whose truthful
allocations converge in $L^l(\nu)$ and choose a subsequence converging
$\nu$-a.e. At each date and reported history, take the lower limit of
the allocations assigned by these contracts (setting it to zero if infinite).
Under truth-telling, this gives the $L^l(\nu)$ limit $\nu$-a.e. As in Lemma~\ref{lem:fixed-cone}, for each
deviation, Fatou's lemma bounds its payoff by the lower limit of its
payoffs along the subsequence. Thus,
$\mathcal C_{\rm up}$ is a closed convex cone with the same deterministic
additions as the unrestricted cone. Its feasible part is weakly compact.
As in Proposition~\ref{prop:gen-exist}, the feasible set of truthful
allocations is non-empty and weakly compact, and $W$ is weakly
continuous. Thus, a maximizer exists. Every maximizer exhausts the
endowment at a.e. date. If two
maximizers differed on a set of positive $\nu$-measure, their
midpoint would also maximize $W$ by convexity of the feasible set
and linearity of $W$. Strict convexity of $x\mapsto x^l$ would then
give resource slack at the midpoint on a set of positive $m$-measure,
contradicting exhaustion. Thus, the optimal truthful allocation is
unique $\nu$-a.e.

Applying the proof of Proposition~\ref{th:fixed-duality} to this cone, coercivity and strict concavity give the unique individual optimum at
$p\geq\zeta$. Differentiation along positive multiples of that optimum
gives the homogeneity identity. The minimax equality and the
deterministic-addition argument of Lemma~\ref{lem:fixed-regularization}
imply \eqref{eq:imm-duality}. Since $\bar a$ exhausts the endowment,
the first-order inequality for the individual objective gives:
\[
 \mathcal D(p)-V\geq \E\int p\,B_l(\bar a,a^{p,\rm up})\,dm
 \geq\zeta\,\E\int B_l(\bar a,a^{p,\rm up})\,dm.
\]
On a minimizing price sequence, the right-hand side tends to zero.
Finally, the uniform $L^l$ bound from coercivity and
Lemma~\ref{lem:power-cost-bounds} give strong convergence.
\end{proof}

Lemma~\ref{lem:imm-canonical} characterizes the cost of delivering
promised utility after each report under \eqref{eq:imm-report},
where only a low type can report low. Let $C_L(t,w)$ denote the infimum
of expected expenditure discounted to date $t$, over continuations
that deliver utility $w$ to a truthful low type after a low report.
Either type can report high, so a continuation after a high report
must also bound what a low type can obtain. Let $C_H(t,x,w_H)$ denote
the corresponding infimum for a truthful high type promised $w_H$,
subject to the requirement that every admissible strategy under which
a low type reports high at $t$ yields utility at most $x$. In each
problem, truth-telling must be optimal for the type whose report at
$t$ is truthful, among all admissible strategies with that same
report at $t$.

\begin{lemma}
\label{lem:imm-canonical}
Fix an entry date $t$ and a bounded price path $p\geq\zeta$.
Under \eqref{eq:imm-report}, the continuation costs
$C_L(t,w)$ and $C_H(t,x,w_H)$ satisfy the following.
\begin{enumerate}
\item Both costs are convex and homogeneous of degree $l$ in their
utility arguments, and each finite minimum is attained. For $w\geq0$,
\begin{equation}\label{eq:imm-low-value}
 C_L(t,w)=A_p(t)w^l,\ and \ A_p(t):=C_L(t,1)\in(0,\infty).
\end{equation}
For $w_H>0$, $C_H(t,x,w_H)<\infty$ if and only if $x>kw_H$.

\item Every finite-cost implementing contract admits a version with the same truthful utilities and expenditure, weakly smaller deviation payoffs, and the following non-negative continuation promises and bounds.
During a low report, let $(x_e,w_{H,e})$ be the low type's bound
and the high type's promise upon a switch to high, respectively. The low type's
truthful promise $w$ satisfies:
\begin{equation}\label{eq:imm-low-state}
 \dot w=(r+\alpha)w-\alpha w_{H,e}-r\theta_L a,
 \ x_e\leq w .
\end{equation}
During a high report, let $x$ denote the low type's continuation bound and $w_H$ the high type's truthful promise. Let $v$ denote the time since the current high report began. Along
the history in which that report continues, $x(v)$ is the limit, as
$u\downarrow v$, of the supremum of continuation utility attainable
by a low type at elapsed time $u$, before the report at $u$ is chosen. Then:
\begin{align}
 dx&=\bigl[(r+\alpha)x-\alpha w_H-r\theta_La\bigr]\,dv-dK,
       \label{eq:imm-high-state}\\
 \dot w_H&=(r+\beta)w_H-\beta x-r\theta_Ha .\notag
\end{align}
Truthful promises are locally absolutely continuous, $x$ is right-continuous and locally of bounded variation, and $dK\geq0$ may have an atom when a high report begins.
At every report history where the plan is used, a switch to high gives the high type promise $w_{H,e}(v)$ and the low type bound $x_e(v)\leq w(v)$, which may be reduced at entry.
A switch to low gives $w_{L,e}(v)\leq x(v)$, with equality for Lebesgue-a.e.\ $v$ along each continuing high report. Here $x(v)$ includes any reduction at $v$ under the outgoing high report.
All promises and bounds are zero under a zero continuation.

\item Consider a measurable recursive plan with nonnegative bounds that
satisfies the dynamics and switch conditions in part~(2) and assigns
zero consumption on irregular histories. Let $j$ be the true type
at entry date $t$, and let $X_T$ denote the utility promised to the
realized type at date $t+T$ under truthful reporting. Let $\kappa:=\frac{\zeta}{\theta_H^l}$. The plan
implements its promises and bounds at finite cost if
\[
 \sup_{T\geq0}\E_j\!\left[
   \int_0^T re^{-rv}p(t+v)a_v^l\,dv
   +\kappa e^{-rT}X_T^l\right]<\infty.
\]
Conversely, every implementing contract of finite cost satisfies this
bound when $X_T$ is the truthful continuation utility at date $t+T$,
evaluated using its right-continuous version.
\end{enumerate}
\end{lemma}

\begin{proof}
\emph{(1) Continuation costs.}
Let $\Omega_{\rm up}$ be the set of regular path pairs $(I,R)$ satisfying
$R_t\geq I_t$, for every $t\geq0$. By right continuity, on the regular path space we have:
\[
 \Omega_{\rm up}=\bigcap_{v\in\mathbb Q\cap[0,\infty)}
             \{(I,R):R_v\geq I_v\}
\]
Each coordinate evaluation is Borel
measurable, so $\Omega_{\rm up}$ is a Borel set and the restriction
$\Pi(\Omega_{\rm up})=1$ is Borel measurable in $\Pi$.

If $(I,R)\in\Omega_{\rm up}$, then for every $s\geq0$ the
continuation path $(I_{s+v},R_{s+v})_{v\geq0}$ also belongs
to $\Omega_{\rm up}$.
Hence, if $\Pi(\Omega_{\rm up})=1$, the conditional continuation law at any
stopping time $\tau$ assigns probability one to $\Omega_{\rm up}$ a.s. on
$\{\tau<\infty\}$. Conversely, suppose the reporting restriction holds a.s. at every
date before $\tau$. On $\{\tau<\infty\}$, suppose the continuation
kernel given the entry data at $\tau$ assigns probability one to
$\Omega_{\rm up}$. By the definition of $\Omega_{\rm up}$, this ensures
that $R_{\tau+v}\geq I_{\tau+v}$ for all $v\geq0$ a.s., including
at $\tau$ itself. On $\{\tau=\infty\}$, the first assumption covers
every finite date. Hence, the resulting law assigns probability one
to $\Omega_{\rm up}$.
Thus, Lemma~\ref{lem:conditional-selection} applies to the
restricted laws at every admissible entry state and report.

For each entry report $j$, the feasible pairs of utility bounds and
truthful allocations form a closed convex cone, with convexity
following from linearity of payoffs in the utility index. For closeness, take a norm-convergent sequence
of pairs and a subsequence whose allocations converge a.e. under
truth-telling. Take the pointwise $\liminf$ (replace infinite values by zero).
By H\"older's inequality, convergence of the truthful allocations in
$L^l$ implies convergence of truthful expected utility, so the limiting
contract delivers the promised utility. For each admissible deviation,
Fatou's lemma bounds its payoff under the limiting contract by the
$\liminf$ of its payoffs along the chosen subsequence. Since each payoff
satisfies its corresponding bound and the bounds converge, the limiting
contract satisfies the deviation bound as well.

Conditional on truthful entry in state $j$ at date $t$, expected
discounted expenditure is given by:
\[
 \E_j\int_0^\infty p(t+v)a_v^l\,dm(v),
\]
where $v$ is time elapsed since entry. Since $p$ is bounded, this functional is convex
and norm-continuous in $a$, hence weakly
lower semi-continuous. The price floor gives the lower bound
$\zeta\|a\|_l^l$.
Fix entry bounds for which the cost infimum is finite. The price floor bounds a minimizing sequence in
$L^l$, so a subsequence converges weakly. Its limit is feasible by closedness
and convexity and attains the infimum by weak lower semi-continuity
of expenditure. Taking a convex combination of two contracts' utility indices implements
the same convex combination of their entry bounds, so convexity of
expenditure implies convexity of cost. For $\lambda>0$, scaling by
$\lambda$ maps contracts feasible at the original bounds bijectively
onto those feasible at the scaled bounds and multiplies expenditure
by $\lambda^l$. Hence, cost is homogeneous of degree $l$.

For a unit low-type promise, H\"older's inequality gives
$1\leq\theta_H\|a\|_l$. Thus, $C_L(t,1)\geq\zeta/\theta_H^l>0$.
Since
$p$ is bounded, a constant report-independent allocation (scaled to deliver one
unit of utility to an initial low type) has finite cost. Homogeneity then gives \eqref{eq:imm-low-value}
with $A_p(t)=C_L(t,1)$.

As in Lemma~\ref{lem:inner-operator}, the feasible graph is a Borel
set and expenditure is Borel measurable. For fixed entry data and
any finite $M$, the feasible truthful allocations with expenditure
at most $M$ form a weakly compact subset of $L^l$. Fix an entry report $j$. For each entry date $t$ and vector of
utility bounds $u$ with finite continuation cost, the measurable
selection argument in Lemma~\ref{lem:inner-operator} gives a
minimizing truthful allocation $a(t,u)$ that is Borel measurable
in $(t,u)$. Given report $j$, the feasible
bound--allocation pairs are then independent of $t$ and form a
separable set under the product norm $\|(u,a)\|=|u|+\|a\|_l$.
Thus, we can choose a countable dense sequence of such pairs. Fix one
implementing contract for each. For each $N\geq1$, select the first
pair $(u_N,a_N)$ within $2^{-N}$ of $(u,a(t,u))$. Its index is
Borel measurable in $(t,u)$. For each fixed $(t,u)$, we have:
\[
 \sum_{N\geq1}\|a_N-a(t,u)\|_l^l
 \leq \sum_{N\geq1}2^{-Nl}<\infty .
\]
Tonelli's theorem thus implies $a_N\to a(t,u)$ a.e. under the
product of the discount measure and the truthful path law from $j$.

On each reported history, take the pointwise lower limit of the
selected contracts (again, replacing infinite values by zero). The resulting
contract is jointly measurable in the entry data and the reported
history. Its truthful allocation equals $a(t,u)$ a.e., so it delivers
the truthful promise. For each admissible deviation, Fatou's lemma
bounds its payoff by the lower limit of its payoffs under the selected
contracts. Since $u_N\to u$, this payoff satisfies the corresponding
bound in $u$.

To characterize the domain on which $C_H$ is finite, fix an entry
date $t$ and condition on $I_t=L$. Let $\eta$ be an exponential
random variable with rate $\beta$, independent of the taste process,
and set $\tau:=\min\{\eta,\inf\{v>0:I_{t+v}=H\}\}$. Consider the
strategy that reports $H$ on $[t,t+\tau)$ and reports truthfully
from $t+\tau$ onward.
The report process has the law of the taste process started at $H$.
When the report first changes from high to low, the agent’s true taste is low, and they report truthfully thereafter. Conditional on no
reported fall by $v$, the probability that they still differ is
$e^{-(\alpha+\beta)v}/e^{-\beta v}=e^{-\alpha v}$. Evaluating this
admissible deviation gives:
\begin{equation}\label{eq:imm-coupling-domain}
 x-kw_H\geq(1-k)\E_H\int_0^\infty re^{-rv}
 (1-e^{-\alpha v})\theta_{I_v}a_v\,dv>0.
\end{equation}
The strict inequality follows because the truthful payoff is $w_H>0$.
Under a common cost bound $C$, the payoff delivered by date $d$ is
at most $\theta_H(C/\zeta)^{1/l}(1-e^{-rd})^{1/q}$. If
$w_H\geq\epsilon>0$, choose $d$ so that this is at most $\epsilon/2$.
Then \eqref{eq:imm-coupling-domain} bounds $x-kw_H$ below by
$(1-k)(1-e^{-\alpha d})\epsilon/2$ uniformly.

Conversely, let $\Phi_i(d):=\E_i\int_0^d re^{-rv}\theta_{I_v}\,dv$.
Assigning the utility index $w_H/\Phi_H(d)$ on $[0,d]$, independently
of reports, and zero thereafter delivers $w_H$ to the high type.
Since $\Phi_L(d)/\Phi_H(d)\to k$ as $d\downarrow0$, the low type's
payoff is below $x$, for some $d>0$, whenever $x>kw_H$. This contract
has finite cost. Fix $x>0$ and choose $d>0$ independently of $w_H$. Under this
contract, the low type receives $w_H\Phi_L(d)/\Phi_H(d)$ under
every reporting strategy. This payoff is at most $x$ for all
sufficiently small $w_H>0$. The contract is therefore feasible
for $C_H(t,x,w_H)$ and gives the bound:
\[
 0\leq C_H(t,x,w_H)
 \leq \frac{w_H^l}{\Phi_H(d)^l}\int_0^d p(t+v)\,dm(v).
\]
Since $p$ is bounded and $\Phi_H(d)>0$, the coefficient of $w_H^l$
is finite and independent of $w_H$. Thus,
$C_H(t,x,w_H)=O(w_H^l)$ as $w_H\downarrow0$.

\smallskip

\emph{(2) Continuation dynamics.}
We first consider regular reports and use part~(1) to choose
continuation reporting strategies measurably subject to
\eqref{eq:imm-report}. As in Lemma~\ref{lem:inner-canonical}, at a.e. truthful entry, a measurable improving continuation for the truthful type would violate its initial incentive constraint. Fix such an entry and an elapsed time $v>0$. Conditional on entry,
the event of no taste change before $v$ has positive probability.
If a deviation at $v$ increased expected continuation utility on
that event, the agent could report truthfully up to $v$, adopt the
deviation on that event, and continue truthfully otherwise. This
strategy would strictly increase expected utility at entry,
contradicting the optimality of truthful reporting.

During a high report either true type can retain $H$ for any deterministic interval and then choose its continuation. For each true type, the supremum of continuation payoffs before the
current report is chosen is therefore at least the value of retaining
$H$ for the given interval and choosing subsequent reports optimally.
This gives the inequality \eqref{eq:inner-delay}. For each true type $i$, the supremum of continuation payoffs attainable
while the report remains $H$ is locally bounded in elapsed time.
Indeed, the agent can retain $H$ until time $v$. Conditional on type $i$ at entry, the probability of no taste change
before elapsed time $v$ is $e^{-\lambda_i v}$, where $\lambda_L=\alpha$
and $\lambda_H=\beta$. On that event, the agent can pursue any
admissible continuation available to type $i$ at $v$. Since utility
before $v$ and on the complementary event is nonnegative, the entry
bound is at least the supremum of these continuation payoffs multiplied
by $e^{-rv}e^{-\lambda_i v}$.

Along a continuing high report, the right-limit construction in
Lemma~\ref{lem:inner-canonical} yields a right-continuous low-type
bound $x$ of locally bounded variation and a nonnegative measure $dK$
satisfying \eqref{eq:imm-high-state}. By optimality of truth-telling, the
high type's value equals its truthful continuation utility until its
first taste change. At entry, $x(0)$ equals the incoming bound for the low type minus
the mass that $dK$ assigns to $\{0\}$.

At each fixed elapsed time $v$, a low type who retains the high report
can obtain continuation utility of at most $x(v)$. This bound holds
even if the supremum attainable before choosing the report at $v$
exceeds its right limit $x(v)$. Indeed, for a regular strategy retaining $H$, its first subsequent report change has elapsed time $\sigma>0$ a.s. For $d\downarrow0$, the payoff from time $d$ onward on $\{\sigma>d\}$ increases to its full payoff. Conditional on the history through $d$, the expected remaining payoff
is at most the supremum of continuation payoffs available to type
$I_d$ before the report at $d$ is chosen. Starting from a low taste at elapsed time $v$, the probability of a
taste change before $v+d$ is $1-e^{-\alpha d}$. Since both types'
continuation values along the unchanged high report are locally
bounded, the contribution of this event to the preceding upper bound
tends to zero as $d\downarrow0$. On the event of no taste change, the
low type's supremum at $v+d$ tends to $x(v)$ by definition. Hence
every regular strategy retaining $H$ at $v$ has payoff at most $x(v)$.

Conversely, fix $\varepsilon>0$ and retain $H$ until $v+d$. If the
taste has remained low, choose a continuation within $\varepsilon$
of the low type's supremum at $v+d$ and report truthfully otherwise.
Since all payoffs are nonnegative and
$e^{-rd}e^{-\alpha d}\to1$, the $\liminf$ of these payoffs as
$d\downarrow0$ is at least $x(v)-\varepsilon$. Letting
$\varepsilon\downarrow0$ gives the reverse inequality.

Following a truthful high report, the first transition from $H$ to $L$
has density $\beta e^{-\beta v}$ at elapsed time $v>0$. At that
transition, reporting $L$ and continuing truthfully gives
$w_{L,e}(v)$. If the supremum attainable by the low type before
choosing their report exceeded $w_{L,e}(v)$ on a set of positive
transition probability, the gain would exceed some $\varepsilon>0$
on a subset of positive probability. By part~(1), the agent could
measurably choose an admissible continuation gaining at least
$\varepsilon/2$ on that subset and report truthfully otherwise.
This would strictly increase expected utility at entry. Thus,
$w_{L,e}(v)$ equals the supremum a.s. at the transition. Since the
transition density is strictly positive and the supremum agrees with
$x(v)$ for a.e. $v$, it follows that $w_{L,e}(v)=x(v)$
for a.e. $v$ along the high report.

Following a truthful low report, fix $v>0$. With probability
$e^{-\alpha v}>0$, the taste remains low through $v$. On this event,
the agent can switch their report to $H$ at $v$. If any admissible
continuation after that switch yielded more than $w(v)$, switching
on this event and reporting truthfully otherwise would strictly
increase expected utility at entry. Thus, for each $v>0$ along the unchanged low report, $w(v)$ bounds
the supremum of continuation payoffs attainable by a type who remains
low and reports $H$ at $v$. In particular, if $\tau$ is the elapsed
time of the first true transition from $L$ to $H$, then $w(\tau)$
is a.s.\ an admissible bound on the payoff a low type could obtain
by making the same high report at $\tau$.

Conditioning on the first true transition after elapsed time $z$
gives, on the respective constant-report histories:
\[
\begin{aligned}
 w_H(z)&=\int_z^\infty e^{-(r+\beta)(v-z)}
              \bigl[r\theta_H a(v)+\beta x(v)\bigr]\,dv,\\
 w(z)&=\int_z^\infty e^{-(r+\alpha)(v-z)}
              \bigl[r\theta_L a(v)+\alpha w_{H,e}(v)\bigr]\,dv .
\end{aligned}
\]
These integrals are finite and locally absolutely continuous in $z$.
Differentiation a.e. gives the equations for $\dot w_H$ and $\dot w$
in \eqref{eq:imm-high-state} and \eqref{eq:imm-low-state},
respectively. By the right-limit construction and the measurable selection argument
in Lemma~\ref{lem:inner-canonical}, these identities hold simultaneously
for a.e.\ truthful entry history and, conditional on each such history,
for a.e.\ history at the next truthful transition, under the respective probability laws.

An agent may switch reports at a date that has probability zero under
truthful reporting, so we must also specify the contract at those
histories. For each $m\geq0$, consider the history $h$ through the
$m$th truthful transition, with $m=0$ denoting initial entry. Choose
Borel versions of the continuation data under the law of $h$, using
the values of the right-continuous states at rational times and the
representation of the flow and loss measures in
Lemma~\ref{lem:inner-operator}. Choose Borel versions of the promises
at the next transition under the joint law of $(h,v)$, where $v$ is
the time from entry to that transition. For each $m$, take a Borel
null set of histories $h$ containing all failures of the continuation
identities and a Borel null set of pairs $(h,v)$ containing all
failures of the matching equalities proved above. Discard the exceptional histories at each $m$. In addition, at each subsequent
step, discard any history $h$ for which the conditional probability
is positive that $(h,v)$ is exceptional, or that the history through
the next transition was discarded at an earlier step. By
\eqref{eq:selection-child-law}, this conditional probability is Borel
in $h$ and has integral zero under the law of $h$. Thus, each step
discards only a Borel null set. Thus, after countably many steps, the
discarded histories still form a null set for each $m$. Conditional
on any remaining history, the next truthful transition therefore
satisfies the matching equalities and leads to a remaining history
a.s. The fixed initial history is retained because its entry law
assigns it probability one.

Next, we construct a version of the given finite-cost implementing contract
that satisfies the switch conditions at every report date and preserves
truthful continuation utilities and expected expenditures. On each
retained history, keep the original Borel allocation until the next
report change. If the switch date is discarded for that history, or
the history after the switch is discarded, set consumption, promises,
and bounds to zero from the switch onward. At every retained switch
from $L$ to $H$ at elapsed time $v$, let $w_{H,e}(v)$ equal the
truthful high promise after the switch and set $x_e(v)=w(v)$.
At every retained switch from $H$ to $L$, set $w_{L,e}(v)=x(v)$,
which equals the truthful low promise after the switch. These
assignments imply $x_e(v)\leq w(v)$ and $w_{L,e}(v)\leq x(v)$
at every applicable switch, even when the agent changes the report while their taste remains unchanged.

Given any history along which the original contract still applies, the conditional probability that either the next truthful switch date or the resulting history is discarded is zero. Since the time to the next taste change has a strictly
positive density, for each such history the discarded switch dates form a null
set. Fix such a history and, for each $n\geq0$, condition on the history
after the next $n$ truthful switches. If none of the first $n$ switches has been discarded,
the conditional probability that the next switch is discarded is zero.
The tower property therefore gives probability zero to the event that
the first discarded switch is the $(n+1)$st. Taking the union over
$n$, a discarded switch is never reached a.s. For every finite $v\geq0$, if the current
type is $i$, the probability of no taste change over the next $v$ units
of time is $e^{-\lambda_i v}>0$. Therefore, conditional
on this event, the probability of reaching a discarded switch
is zero. Thus, the integral
equations, truthful continuation utilities, and expected continuation
expenditures are preserved at every such time.

It remains to verify that $x(v)$ is the supremum available to a low type who continues to report $H$ at elapsed time $v$. It remains an upper bound
because the only change in consumption along any reported history
is to set it to zero after a discarded switch. For the reverse
inequality, choose $d_n\downarrow0$ so that the original continuation applies after the switch from $H$ to $L$ at $v+d_n$ and $w_{L,e}(v+d_n)=x(v+d_n)$. Such
dates exist because both conditions hold for a.e. switch
date. The low type reports $H$ through the intervening interval. If the
taste has remained low, the agent reports $L$ at $v+d_n$ and
reports truthfully thereafter. Otherwise, the agent continues to report $H$. Since the probability of no taste
change is $e^{-\alpha d_n}$, this
strategy yields at least $e^{-(r+\alpha)d_n}x(v+d_n)$ in utility
discounted to $v$. Since $d_n\downarrow0$ and $x$ is right-continuous at $v$,
\[
 \lim_{n\to\infty} e^{-(r+\alpha)d_n}x(v+d_n)=x(v).
\]

\smallskip

\emph{(3) Verification and truthful delivery.}
Fix the entry date $t$, the incoming utility bounds, and a regular admissible reporting strategy. Let $X^L_{0-}$ be the low type's utility bound before any entry
reduction. This equals the truthful promise $w$ if the entry report
is low and the upper bound $x$ if the entry report is high. Let $X^L_0$ be the bound after any entry
reduction. Thus $X^L_0=X^L_{0-}$ at low entry, and $X^L_0=x(0)\leq X^L_{0-}$
at high entry. At elapsed time $v$, let $a_v$ be the utility index assigned by the contract
under the agent's reporting strategy and let:
\[
 (X^L_v,X^H_v)=
 \begin{cases}
 (w(v),w_{H,e}(v)), & R_v=L,\\
 (x(v),w_H(v)),      & R_v=H.
 \end{cases}
\]
At a low-to-high report change the new low bound is at most $x_e\leq w$. At a high-to-low report change the new low promise is at most $x(v)$ (which includes the reduction at an outgoing loss atom). Thus, $X^L$ weakly decreases at every switch. Integrating \eqref{eq:imm-low-state} and \eqref{eq:imm-high-state} over successive report intervals and using $dK\geq0$ gives:
\[
 e^{-(r+\alpha)v}X^L_v+
 \int_0^v e^{-(r+\alpha)u}
       \bigl(\alpha X^H_u+r\theta_La_u\bigr)\,du
 \leq X^L_{0-}.
\]
Consequently, on each $[0,T]$, both $\sup_{v\leq T}X^L_v$ and
$\alpha\int_0^T X^H_v\,dv$ are bounded by
$e^{(r+\alpha)T}X^L_{0-}$. For a canonical finite-cost continuation,
part~(1) gives $w_H\leq x/k$ after a high report.

Let $X_{0-}$ be the incoming bound for the agent's true entry type,
and let $X_v=X^L_v$, when $I_v=L$, and $X_v=w_H(v)$, when $I_v=H$.
The RIRM then implies:
\[
 e^{-rv}X_v+\int_0^v re^{-ru}\theta_{I_u}a_u\,du
 =X_{0-}+M_v-D_v,
\]
where $M$ is the compensated integral over changes in the agent's true
taste and $D$ is the discounted sum of all reductions in the continuation
bound for the type realized at the time of each reduction, including
any reduction at entry. Let $\tau$ be the time at which the current report began and $\sigma$
the next report change. If the agent's taste changes at $u\in(\tau,\sigma]$, let $v=u-\tau$
denote the time elapsed since the current report began. We evaluate the change in the continuation bound using the agent's report
immediately before $u$.
If that report is low, the change before discounting is
$w_{H,e}(v)-w(v)$, since the true type changes from $L$ to $H$.
If the report is high, we use $x(v-)$ for type $L$ and $w_H(v-)$ for
type $H$, subtracting the bound for the previous type from that for
the new type.

For each specified transition, the integrand on $(\tau,\sigma]$ is
a Borel function of the history at $\tau$ and the elapsed time
$u-\tau$. Let $h_\tau$ denote the history at $\tau$. For any Borel set $A$ of
entry histories and $0\leq b<c<\infty$, consider the process:
\[
 Y_u=\ind_{\{h_\tau\in A\}}
     \ind_{\{\tau+b<u\leq(\tau+c)\wedge\sigma\}}.
\]
Since $\{h_\tau\in A\}$ is measurable at $\tau$ and $\tau+b$,
$\tau+c$, and $\sigma$ are stopping times, $Y$ is adapted. Its paths
are left-continuous, so $Y$ is predictable. The rectangles
$A\times(b,c]$ generate the product Borel $\sigma$-algebra on entry
histories and positive elapsed times. The monotone class theorem
therefore gives the same measurability for the indicator of every
Borel set in this product space. By simple-function approximation,
for every real-valued Borel function $g$, the process that equals 
$g(h_\tau,u-\tau)$ on $(\tau,\sigma]$ and zero elsewhere is predictable.
If the taste and report both change at $u$, we evaluate the bounds for
the old and new tastes using the report immediately before $u$.
The change in $M$ is the discounted difference between these bounds. Any reduction at $u$ applies to the bound for the new
taste and enters $D$ at its discounted value. The pointwise switch bounds make $D$ non-decreasing. Let $Z_v$ be the discounted continuation bound plus accrued
discounted utility, and let $(\mathcal G_v)$ be the
filtration in the RIRM identity. Choose stopping times
$\tau_n\uparrow\infty$ a.s. such that $M$ stopped at $\tau_n$ is a
martingale. Since $D$ is non-decreasing and $Z\geq0$, for $0\leq s\leq v$, we have:
\[
 \E[Z_{v\wedge\tau_n}\mid\mathcal G_s]\leq Z_{s\wedge\tau_n}.
\]
Indeed, the stopped increment of $M$ has conditional mean zero,
whereas the stopped increment of $D$ is non-negative. 
Fatou's lemma then gives:
\[
 \E[Z_v\mid\mathcal G_s]
 \leq\liminf_{n\to\infty}
       \E[Z_{v\wedge\tau_n}\mid\mathcal G_s]
 \leq Z_s .
\]
Since $Z_0\leq X_{0-}<\infty$, taking $s=0$ also gives
integrability of $Z_v$. Thus, $Z$ is a supermartingale. Letting $v\to\infty$ bounds the payoff of each regular strategy by $X_{0-}$. Under \eqref{eq:imm-report}, Lemma~\ref{lem:regular-report-comparison} bounds every admissible reporting payoff by the same quantity.

Under truthful reporting, the agent's taste is high whenever the report
is high. Since $dK$ can reduce only the low type's bound during a high
report, it never reduces the promise to the true type between taste
transitions. Conditional on the entry history, the current plan is fixed, and the time until the next change in the agent’s true taste is exponentially distributed. The probability that it coincides with a jump time
of $K$ is therefore zero, since $K$ has at most countably many
jumps. At a truthful transition from $H$ to $L$, the low type's continuation
promise equals $x(v)$ a.s., since equality holds for a.e.
time $v$ since the high report began, and the transition time has a density. A truthful upward transition receives its scheduled high promise, which is unaffected by a high-entry cap reduction. Since there are a.s. only countably many transitions, $D_v=0$ for every
$v\geq0$ on a single event of probability one. On a low-report interval the
true-transition integrand before discounting is $w_{H,e}-w$,
and on a high-report interval it is $x-w_H$ (up to sets of zero
transition intensity measure). Its absolute value is therefore
bounded by $X^L+X^H$. The finite-horizon estimate above and the bounded
transition rates imply integrability against the compensator, so
$M$ is a martingale on each $[0,T]$. Taking expectations conditional
on truthful entry in state $j$ gives:
\[
 X_{0-}=\E_j\!\left[
   \int_0^T re^{-rv}\theta_{I_v}a_v\,dv+e^{-rT}X_T
 \right].
\]

If the supremum in part~(3) is bounded by $C$, expected expenditure
is finite and H\"older's inequality gives:
$\E_j[e^{-rT}X_T]\leq(C/\kappa)^{1/l}e^{-rT/q}$.
As $T\to\infty$, the expected discounted terminal promise vanishes.
Therefore, by monotone convergence, expected lifetime utility under
truth-telling equals the entry promise $X_{0-}$. Conversely, for
the canonical truthful promise of an implementing contract,
conditional H\"older's inequality and $p\geq\zeta$ imply:
\[
 \kappa X_T^l
 \leq \E_j\!\left[
   \int_T^\infty re^{-r(v-T)}p(t+v)a_v^l\,dv
   \,\middle|\,\mathcal F_T\right].
\]
Discounting, taking expectations, and adding expenditure
through $T$ bounds the expression in part~(3) by total expected
expenditure, uniformly in $T$.
\end{proof}

Next, Lemma~\ref{lem:imm-adjoints} characterizes marginal costs at a fixed
price, while Lemma~\ref{lem:imm-bounds} bounds prices and marginal
costs along a minimizing sequence on each finite interval.

\begin{lemma}\label{lem:imm-adjoints}
Fix a price path $p\in L^\infty(m)$ with $p\geq\zeta$ and set
$k:=\theta_L/\theta_H$. Along the truthful path of an individual
optimum at these prices, there exist processes $P$ and $\eta$,
adapted to the taste history, with the following properties.

\begin{enumerate}
\item While the taste is $L$ and the low type's promised utility $w$
is positive, $\eta=0$ and $P=lA_p(t)w^{l-1}$. There is a measurable
multiplier $\chi$ with $0\leq k\chi<P$ such that, at a.e.
date on each such interval:
\begin{equation}\label{eq:imm-low-adjoint}
 \dot P=\alpha\chi,\ and \ lp(t)a^{l-1}=\theta_LP .
\end{equation}

\item While the taste is $H$ and the high type's promised utility
$w_H$ is positive, let $x$ denote the bound on the low type's
continuation payoff and set $\psi=lA_p(t)x^{l-1}$. On each such
interval, $P$ and $\eta$ are locally absolutely continuous and satisfy:
\begin{align}
 (-\eta,P)&\in\partial C_H(t,x,w_H), \ 0\leq k\eta<P,
 \label{eq:imm-high-adjoint}
 \intertext{where the subdifferential is taken with respect to
 $(x,w_H)$. At a.e. date on the interval,}
 \dot P&=-\alpha\eta, \
 \dot\eta=(\beta-\alpha)\eta-\beta(P-\psi),\notag \ and \ \\
 lp(t)a^{l-1}&=\theta_HP-\theta_L\eta .\notag
\end{align}
If $w_H$ reaches zero during a high report, part~(3) applies from
that date onward. At a transition from $L$ to $H$, $P$ is continuous
and $\eta$ equals the value of $\chi$ specified by the preceding
low-report plan. At a transition from $H$ to $L$, $P$ equals the
left limit of $\psi$. If the initial taste is $H$, then
\begin{equation}\label{eq:imm-root-adjoint}
 P_H(0)=1 .
\end{equation}

\item Let $\Gamma_t$ denote discounted expected remaining expenditure under
truth-telling, conditional on the truthful history through $t$. If truthful continuation utility reaches zero,
set $P=\eta=0$ from that date onward. Define:
\begin{equation}\label{eq:imm-Y}
 Y=
 \begin{cases}
  (P-k\eta)P^{k-1}, & P>0,\\
  0,                & P=0 .
 \end{cases}
\end{equation}
Then:
\begin{equation}\label{eq:imm-Gamma}
 l\Gamma=Pw \ \text{in state }L,\ and \
 l\Gamma=Pw_H-\eta x \ \text{in state }H.
\end{equation}
The process
$e^{-rt}\Gamma_t+\int_0^t p(v)a_v^l\,dm(v)$ is a martingale.
\end{enumerate}
\end{lemma}

In state $L$, $P=\partial_w C_L(t,w)$ is the
marginal cost of increasing the low type's promised utility. In
state $H$, the subgradient $(-\eta,P)$ gives the corresponding
interpretation for each argument of $C_H$. Holding $x$ fixed, $P$
is a marginal cost of increasing the high type's promised utility.
Holding $w_H$ fixed, $\eta$ is a marginal saving from relaxing the
low type's payoff bound.

\begin{proof}
Fix $m\geq1$. If the continuation after the $m$th truthful transition
failed to minimize cost with positive probability, there would be a
Borel set of entry histories of positive truthful probability on which
the switch conditions hold and the conditional expenditure strictly
exceeds the minimum. At those histories, we could replace the continuation by
a measurable minimizer from part~(1) of Lemma~\ref{lem:imm-canonical}
with the same truthful promise and incoming bounds while preserving
truthful utility. For regular reports, the new continuation payoff
is bounded by the incoming bound for the realized type. Applying the
payoff inequality in part~(3) up to the $m$th report change or time
$T$ (whichever comes first) and letting $T\to\infty$ therefore
preserves the initial incentive bounds, and Lemma~\ref{lem:regular-report-comparison}
extends them to all admissible reports. Each history encounters at
most one replacement, so the expected discounted cost saving is
strictly positive, contradicting individual optimality. Thus
continuations minimize cost a.s.\ simultaneously for all $m$.

Now fix a cost-minimizing entry of type $j$ and an elapsed time $v>0$.
Under truthful reporting, the probability of no transition through
$v$ is $e^{-\lambda_j v}$. If the continuation after the unchanged
report at $v$ admitted a cost saving $\delta>0$ at the same promise
and bounds, replacing it there would save
$e^{-(r+\lambda_j)v}\delta$ at entry. A report change exactly at $v$
still receives its original continuation, so the same incentive
argument applies. This contradicts cost minimality at entry.

\smallskip

\emph{(1) Low report.}
By homogeneity, at a low promise $w>0$ the choice of a high
successor promise reduces to the choice of $z=w_{H,e}/w$.
Since $C_H$ is non-increasing in the low type's bound, the incoming low bound can be set equal to $w$. The scalar continuation equation is:
\begin{equation}\label{eq:imm-A-ode}
 A_p'=-(l-1)(r+\alpha)A_p
 +\frac r q(lp)^{-\gamma}(l\theta_L A_p)^q
 -\alpha\min_{0\leq z<1/k}\{C_H(t,1,z)-lA_pz\}.
\end{equation}
To verify the equation, fix $T$ and solve backward from $A_p(T)$.
The right side is measurable in $t$ and locally Lipschitz in its
scalar argument, uniformly in $t$. Uniqueness at zero and the bound
$A'\geq-(l-1)(r+\alpha)A$ imply that the backward solution $A$ is positive
and finite on $[0,T]$. With the low type's utility bound fixed at one, Lemma~\ref{lem:imm-canonical}
implies that $C_H(t,1,z)\to\infty$ as the high type's promise $z$
approaches $1/k$ from below. For small $z>0$, a report-independent
allocation delivers $z$ at cost $O(z^l)$ while respecting the low
type's bound. Since $l>1$ and the candidate coefficient $A(t)>0$, the objective
$C_H(t,1,z)-lA(t)z$ is then strictly below its value at zero
for all sufficiently small $z>0$. Thus, the minimum is attained in $(0,1/k)$ and
admits a measurable selector.

Next, fix $t<T$ and a low-entry promise $w(t)>0$. Along any feasible
low-report plan, differentiating $e^{-(r+\alpha)(v-t)}A(v)w(v)^l$
using \eqref{eq:imm-low-state}, integrating from $t$ to $T$, and
using $A(T)=A_p(T)$ gives:
\[
\begin{aligned}
 A(t)w(t)^l
 &\leq \int_t^T e^{-(r+\alpha)(v-t)}
 \bigl[rp(v)a(v)^l+\alpha C_H(v,x_e(v),w_{H,e}(v))\bigr]\,dv\\
 &\quad +e^{-(r+\alpha)(T-t)}A_p(T)w(T)^l .
\end{aligned}
\]
The last term
is the continuation cost if the taste remains low through $T$. Equality holds when $a(v)=w(v)(\theta_L A(v)/p(v))^\gamma$,
$x_e(v)=w(v)$, and $w_{H,e}(v)=w(v)z(v)$, where $z(v)$ minimizes
the expression in \eqref{eq:imm-A-ode} with coefficient $A(v)$.
Under these controls, $\dot w/w$ is bounded on $[t,T]$, so the promise remains positive until the report changes or $T$. At every switch to $H$ before $T$, we use the measurable minimizing high continuation with incoming cap $w(v)$ and promise utility $w(v)z(v)$. At $T$ we use the minimizing low continuation if the report remains low, and give zero after a switch to high exactly at $T$ (the last event has zero probability at a truthful transition). Up to the first reported switch or $T$, the low-state equation gives the stopped payoff bound in part (3) of Lemma~\ref{lem:imm-canonical}. The selected continuations respect it at every possible exit and deliver the truthful successor promises a.s. This verifies the assembled plan and gives equality. Hence,
$A(t)w(t)^l=C_L(t,w(t))=A_p(t)w(t)^l$, which implies $A(t)=A_p(t)$.

Next, fix $w>0$ and let $P=lA_p(t)w^{l-1}$. By homogeneity, the optimal
choice of $z$ implies that $w_{H,e}=wz$ is an interior minimizer of
$h\mapsto C_H(t,w,h)-Ph$. Thus, $P$ is a supporting slope of the
cost as a function of the high promise $h$, holding the low type's
bound $w$ fixed. Since $C_H$ is finite and convex in a neighborhood
of $(w,w_{H,e})$, this slope is the second component of a
subgradient in the two utility arguments. Hence, there exists
$\chi$ such that $(-\chi,P)\in\partial C_H(t,w,w_{H,e})$. Monotonicity in the bound gives $\chi\geq0$.
Euler's identity for a convex function homogeneous of degree $l$
gives:
\[
 Pw_{H,e}-\chi w=lC_H(t,w,w_{H,e})>0 .
\]
This determines $\chi$ and, since
$w_{H,e}<w/k$, it implies $k\chi<P$. If the actual entry bound is $x_e\leq w$, optimality
requires the same continuation cost at $x_e$ and $w$. The supporting
inequality then gives $\chi(w-x_e)=0$, so the same vector supports
the cost at $x_e$. While the report is low and $w>0$, the minimizing allocation is
$a=w(\theta_L A_p(t)/p(t))^{1/(l-1)}$. Raising this identity to
the power $l-1$ and using $P=lA_p(t)w^{l-1}$ gives:
\[
 lp(t)a^{l-1}=\theta_L P.
\]
At the minimizing choice $z=w_{H,e}/w$, homogeneity gives
$w^l C_H(t,1,z)=C_H(t,w,w_{H,e})$. Substituting into
\eqref{eq:imm-A-ode} and using the preceding identity yields:
\[
 w^l A_p'(t)
 =-(l-1)(r+\alpha)A_p(t)w^l
   +r\bigl(\theta_L P a-p(t)a^l\bigr)
   +\alpha\bigl(Pw_{H,e}-C_H(t,w,w_{H,e})\bigr).
\]
Differentiating $P=lA_p(t)w^{l-1}$ and substituting for $\dot w$
from \eqref{eq:imm-low-state}, we obtain, a.e.,
\[
\begin{aligned}
 w\dot P
 &=l w^l A_p'(t)+(l-1)P\dot w\\
 &=r\bigl(\theta_L P a-lp(t)a^l\bigr)
   +\alpha\bigl(Pw_{H,e}-lC_H(t,w,w_{H,e})\bigr)
 =\alpha\chi w.
\end{aligned}
\]
The first term vanishes by the minimizing allocation identity, and
the second equals $\alpha\chi w$ by Euler's identity above. Dividing
by $w>0$ gives $\dot P=\alpha\chi$, as asserted in
\eqref{eq:imm-low-adjoint}.

\smallskip

\emph{(2) High report and transitions.}
Starting from a subgradient of $C_H$ at entry, we solve for $(-\eta,P)$
while the report remains high and the truthful promise is positive.
Varying the low type's bound and the high type's promise at a later
date verifies the subgradient inequality there. Varying the allocation
before that date gives the consumption identity in \eqref{eq:imm-high-adjoint}.

Fix a high entry at date $t_0$ with a positive truthful promise. Let
$z=(x,w_H)^\top$ be the state along an optimal plan while the report
remains high, with $z(t_0)$ evaluated after any entry reduction.
Fix $g(t_0)\in\partial C_H(t_0,z(t_0))$. Let $r_H=r+\beta$ and $\psi(v)=lA_p(v)x(v)^{l-1}$. Under this initial condition, let $g=(-\eta,P)^\top$ be the absolutely continuous solution of:
\[
 \dot{g}=r_H g-F_0^\top g-(\beta\psi,0)^\top,\ where \
 F_0=\begin{pmatrix}r+\alpha&-\alpha\\-\beta&r+\beta\end{pmatrix}.
\]

Fix $s>t_0$ before $w_H$ reaches zero. On $[t_0,s]$, $w_H$ is
continuous and bounded away from zero. Conditional on no downward
transition by $v$, the remaining cost is at most
$e^{r_H(v-t_0)}C_H(t_0,z(t_0))$. The state bounds in
Lemma~\ref{lem:imm-canonical} and the estimate following
\eqref{eq:imm-coupling-domain} imply that $z([t_0,s])$ lies in a
compact subset of $\{(x,w_H):x>kw_H>0\}$.

To verify the support and consumption conditions, hold the increments
of $K$ fixed, let $b$ be a bounded measurable variation of $a$ such
that $a+\varepsilon b\geq0$, for all sufficiently small
$\varepsilon>0$, and let $d\in\mathbb R^2$ be a terminal state
variation. Let $z^\varepsilon$ denote the state path obtained by replacing $a$
with $a+\varepsilon b$, keeping the increments of $K$ fixed, and
setting $z^\varepsilon(s)=z(s)+\varepsilon d$. Subtracting
\eqref{eq:imm-high-state} for $z$ from the same equations for
$z^\varepsilon$ cancels the loss measure $dK$. Thus, the difference
$z^\varepsilon-z$ is absolutely continuous, and
$h:=(z^\varepsilon-z)/\varepsilon$ satisfies:
\[
 \dot h(v)=F_0h(v)-r(\theta_L,\theta_H)^\top b(v),
 \ \text{for a.e. }v\in[t_0,s],\ where \ h(s)=d.
\]
This linear equation has a unique solution backward from $s$ and
does not depend on $\varepsilon$. Hence the perturbed state is exactly
$z(v)+\varepsilon h(v)$ throughout $[t_0,s]$, with initial state
$z(t_0)+\varepsilon h(t_0)$.

Since the state path lies in a compact subset of the finite-cost domain and $h$ is bounded,
$z(v)+\varepsilon h(v)$ remains in this domain for every
$v\in[t_0,s]$ and all sufficiently small $\varepsilon>0$.
If the first switch from a high to a low report occurs at
$v\in(t_0,s]$, the contract assigns a cost-minimizing continuation
that delivers $x(v)+\varepsilon h_1(v)$ to the low type, where $h_1$
is the first component of $h$. Here $x(v)$ is the low type's bound
under the preceding high report after any reduction at $v$. Since
$h_1$ is continuous, the perturbed bound has the same reduction at $v$. If the report remains high through $s$, the contract assigns a
cost-minimizing continuation for $z(s)+\varepsilon d$. Writing
$d=(d_1,d_2)^\top$, this continuation delivers $w_H(s)+\varepsilon d_2$
to a truthful high type. A low type who continues to report high at
$s$ can obtain at most $x(s)+\varepsilon d_1$ under any admissible
subsequent strategy. If the report instead switches to low at some
$v\in(t_0,s]$, then \eqref{eq:imm-report} implies that the agent's
taste at $v$ is low. The continuation therefore delivers the perturbed
low bound even when the agent chooses to switch without a taste change.
For each report, the proof of part~(1) of Lemma~\ref{lem:imm-canonical}
gives a cost-minimizing continuation that depends measurably on the
entry date and the incoming promises and bounds.

Next, let $\tau$ be the earlier of $s$ and the first date after $t_0$ at
which the agent reports low. For each regular reporting strategy,
part~(3) of Lemma~\ref{lem:imm-canonical}, applied at $\tau$, bounds
the expected discounted sum of utility received before $\tau$ and
the continuation bound for type $I_\tau$ by the bound at entry.
The contract assigned at $\tau$ respects that continuation bound. Thus, the expected payoff from any regular deviation is at most the bound assigned at entry to the agent’s true type. Lemma~\ref{lem:regular-report-comparison} extends this bound to every admissible deviation when the contract assigns zero on irregular histories. Under truthful reporting, a transition from high to low preserves the low type’s continuation promise a.s., and the continuation contract delivers that promise. The constructed plan therefore bounds $C_H(t_0,z(t_0)+\varepsilon h(t_0))$ from above. For $\varepsilon=0$, if the report remains high through $s$, the
original continuation contract delivers $w_H(s)$ to the truthful high
type. By the right-limit argument in part~(2) of the Lemma, a low type
who continues to report high at $s$ can obtain at most $x(s)$. At a truthful transition from high to low, the original continuation
contract delivers $x(v)$ to the low type a.s., where $v$ is the time
elapsed since the high report began. At $\varepsilon=0$, replacing the original continuations by the
selected cost-minimizing contracts cannot increase expected expenditure
under truthful reporting. The resulting contract implements the same
promise and bound at $t_0$, so its cost is at least $C_H(t_0,z(t_0))$.
Since the original contract attains this minimum, the replacement
contract attains it as well.
Subtract the unperturbed cost $C_H(t_0,z(t_0))$ from the expected
expenditure of the perturbed plan and divide the difference by
$\varepsilon>0$. The entry sub-gradient bounds this quotient below by
$g(t_0)\cdot h(t_0)$. Letting $\varepsilon\downarrow0$ gives the same
lower bound for the right derivative of the plan's expenditure at zero. Integrating the derivative of
$e^{-r_H(v-t_0)}g(v)\cdot h(v)$ gives:
\[
\begin{aligned}
 0\leq{}&
 e^{-r_H(s-t_0)}
 \bigl[C_H'(s,z(s);d)-g(s)\cdot d\bigr]\\
 &+\int_{t_0}^s re^{-r_H(v-t_0)}
 \bigl[lp(v)a(v)^{l-1}-\theta_HP(v)+\theta_L\eta(v)\bigr]b(v)\,dv ,
\end{aligned}
\]
where $C_H'$ is the one-sided directional derivative in the utility
arguments. Taking $b=0$ gives the subgradient inequality in every
direction $d$, hence $g(s)\in\partial C_H(s,z(s))$. Monotonicity
in $x$ gives $\eta\geq0$. Homogeneity gives
$Pw_H-\eta x=lC_H(s,z(s))>0$, thus, $P>k\eta$.

Set $d=0$ and let
$g_a(v)=lp(v)a(v)^{l-1}-\theta_HP(v)+\theta_L\eta(v)$.
For every measurable $E\subseteq[t_0,s]$, the variation
$b=\ind_E$ is feasible. Setting $d=0$ and $b=\ind_E$ in the preceding inequality gives:
\[
 \int_E r e^{-r_H(v-t_0)}g_a(v)\,dv\geq0,
 \ \text{for every measurable }E\subseteq[t_0,s].
\]
Taking $E=\{v\in[t_0,s]:g_a(v)<0\}$, the integral would be strictly
negative if $E$ had positive measure, since the discount weight is
strictly positive. Hence, $g_a\geq0$ a.e. on $[t_0,s]$.
If $E\subseteq\{a\geq1/n\}$, then $b=-\ind_E$ is also feasible
for $0<\varepsilon\leq1/n$. Hence, $g_a=0$ a.e. on each such set
$\{a\geq1/n\}$ and therefore on their union $\{a>0\}$.
On $\{a=0\}$, however, $g_a=-\theta_H(P-k\eta)<0$. Thus,
$\{a=0\}$ has Lebesgue measure zero, proving the consumption
identity in \eqref{eq:imm-high-adjoint}. Writing the adjoint equation in terms of $g=(-\eta,P)^\top$ gives
$\dot\eta=(\beta-\alpha)\eta-\beta(P-\psi)$ and
$\dot P=-\alpha\eta$, as asserted in \eqref{eq:imm-high-adjoint}.

If the high promise reaches zero at a finite date $s_0$ while the
report is unchanged, the preceding argument applies on each compact
subinterval before $s_0$. In fact, $\dot P\geq-(\alpha/k)P$ there,
so $P(s_0-)\geq P(t_0)e^{-\alpha(s_0-t_0)/k}>0$ after a positive
high entry at $t_0$. At $s_0$ the truthful continuation has zero cost
and part~(3) assigns $P=\eta=0$. We integrate the high-state differential identities only up to dates
$s<s_0$, while $w_H$ is positive. At $s_0$, the promise reaches zero,
and part (3) sets $P=\eta=0$ from that date onward.

At an upward transition, part~(1) gives the high-entry support
$(-\chi,P_-)$. At a downward transition, the new low promise is
$x_-$ a.s., since the transition time has a conditional density
and $x$ has at most countably many jumps. The new marginal cost is
therefore $\psi_-$. At date zero the planner maximizes:
\[
 \pi_L[w-C_L(0,w)]+\pi_H[w_H-C_H(0,w,w_H)] .
\]
A sufficiently small positive constant allocation gives a positive
objective, so $w>0$. Holding $w$ fixed, the bound
$C_H(0,w,h)=O(h^l)$ as $h\downarrow0$ implies that $w_H=0$ cannot be
a maximizer. Thus, $0<w_H<w/k$. Holding $w$ fixed, the planner chooses $w_H$ to maximize
$h-C_H(0,w,h)$. Thus, for every feasible $h$,
\[
 C_H(0,w,h)\geq C_H(0,w,w_H)+(h-w_H).
\]
This implies that $1$ is a subgradient of the cost with respect to the high
type's promise at $w_H$. As in part~(1), this slope extends to a subgradient in both
utility arguments, giving \eqref{eq:imm-root-adjoint}. If the low bound is reduced at entry, the cost is unchanged, so the same support applies as in part (1). Let $\tau_0=0$ and let $\tau_m$ be the time of the $m$th truthful
taste transition for $m\geq1$. Fix $t\geq0$. On
$\{\tau_m\leq t<\tau_{m+1}\}$, the measurable choices at $\tau_m$
and the integral form of the differential equations that govern the marginal costs between successive taste transitions express $(P_t,\eta_t)$
as a measurable function of the history through $\tau_m$ and the elapsed
time $t-\tau_m$. Since only finitely many transitions occur
by $t$ a.s., these events belong to $\F_t$ and cover the sample
space up to a null set. Thus, $(P_t,\eta_t)$ is $\F_t$-measurable for every $t$,
and both processes are adapted to the truthful history.

\smallskip

\emph{(3) Expenditure.}
Conditional on the truthful history at $t$, the continuation attains
the minimum cost of delivering the current promise subject to the
current utility bounds. Recall that $\Gamma_t$ is expected expenditure from date $t$ onward,
discounted to $t$ and conditional on the truthful history through $t$.
In state $L$, \eqref{eq:imm-low-value} gives
$\Gamma_t=C_L(t,w)=A_p(t)w^l$. Since $P=lA_p(t)w^{l-1}$, it follows
that $l\Gamma_t=Pw$. In state $H$, homogeneity gives
$C_H(t,\lambda x,\lambda w_H)=\lambda^l C_H(t,x,w_H)$, for
$\lambda>0$. For each $\lambda>0$, applying the sub-gradient inequality at $(x,w_H)$
to $(\lambda x,\lambda w_H)$ and using homogeneity gives:
\[
 (\lambda^l-1)\Gamma_t\geq(\lambda-1)(Pw_H-\eta x).
\]
Dividing by $\lambda-1$ and taking limits at
$\lambda=1$ yields $l\Gamma_t=Pw_H-\eta x$. This proves \eqref{eq:imm-Gamma} at
positive truthful utility. At zero utility, the zero continuation
is feasible and attains the minimum cost of zero.

Since $\Gamma_t$ discounts remaining expenditure to date $t$,
\[
 e^{-rt}\Gamma_t+\int_0^t p(v)a_v^l\,dm(v)
 =\E_t\!\left[\int_0^\infty p(v)a_v^l\,dm(v)\right].
\]
Since $p$ is bounded and
$a\in L^l(\nu)$, total expenditure is integrable. For $0\leq s\leq t$, conditioning the preceding identity on $\F_s$
and using $\F_s\subseteq\F_t$ gives:
\[
 \E_s\!\left[e^{-rt}\Gamma_t+\int_0^t p(v)a_v^l\,dm(v)\right]
 =\E_s\!\left[\int_0^\infty p(v)a_v^l\,dm(v)\right]
 =e^{-rs}\Gamma_s+\int_0^s p(v)a_v^l\,dm(v).
\]
The first equality uses the law of iterated expectations, and the
second uses the same identity at date $s$. Since the process is the
conditional expectation of an integrable random variable at each
date, it is adapted and integrable. The above equality thus
establishes the martingale property.
\end{proof}

\begin{lemma}\label{lem:imm-bounds}
A minimizing sequence for \eqref{eq:imm-duality} can be chosen with
a deterministic locally bounded ceiling $p_{\max}$ such that:
\begin{equation}\label{eq:imm-price-bounds}
 \zeta\leq p_j(t)\leq p_{\max}(t).
\end{equation}
Let $C_L^j,C_H^j$ be the continuation costs at $p_j$. The associated
truthful utilities, utility indices, and
marginal costs are uniformly bounded on every finite interval. Let $A_j=A_{p_j}$ and $B_j=(lA_j)^{-\gamma}$. Along a subsequence,
$B_j$ converges uniformly on compact intervals to a bounded, locally
Lipschitz function $B:[0,\infty)\to(0,\infty)$. On each finite interval,
$p_j$ converges in the weak-* topology to $p$, with $p\geq\zeta$ and $\int p\,dm<\infty$.
\end{lemma}

\begin{proof}
Fix $D_0>V$ and consider prices $p$ satisfying $\mathcal D(p)< D_0$.
Since $\mathcal D(p_n)\to V$ along any minimizing price sequence,
$\mathcal D(p_n)<D_0$, for all sufficiently large $n$. The zero allocation gives the individual planner a payoff of zero.
Thus $\mathcal D(p)\geq\int p\,dm$, and $\mathcal D(p)\leq D_0$
implies $\int p\,dm\leq D_0$. Homogeneity and H\"older's inequality imply
$l\zeta\|a^{p,\rm up}\|_l^l\leq W(a^{p,\rm up})\leq\theta_H\|a^{p,\rm up}\|_l$.
Since $\pi_L>0$, initial low utility is uniformly bounded.
The initial high cap is at most the low promise. Thus, the path bound in
Lemma~\ref{lem:imm-canonical} bounds both
utility coordinates on each finite interval. The price floor and H\"older's inequality give a lower bound on
$A_p(t)=C_L(t,1)$. For an upper bound, consider the contract that
assigns the utility index $1/\Phi_L(1)$ on $[t,t+1)$ and zero thereafter,
independently of reports. This contract delivers exactly one unit of
continuation utility to a low type at date $t$. Hence,

\begin{equation}\label{eq:imm-A-bound}
 \frac{\zeta}{\theta_H^l}\leq A_p(t)
 \leq C\int_0^1 re^{-ru}p(t+u)\,du\leq C D_0 e^{rt}.
\end{equation}
Consequently both the low marginal cost and $\psi=lA_p x^{l-1}$
are bounded by a deterministic increasing function $K_0(t)\geq1$.
If the initial report is high, then 
\eqref{eq:imm-root-adjoint} implies that $P_H(0)=1$. At each subsequent transition from
$L$ to $H$ at date $\tau$, $P_\tau=P_{\tau-}\leq K_0(\tau)$.
During a high report $P$ is non-increasing while utility is positive
and is set to zero once truthful continuation utility reaches zero. Since $K_0$ is
non-decreasing and $K_0(0)\geq1$, it follows that
$0\leq P_t\leq K_0(t)$ in either state. Moreover,
$0\leq\eta_t\leq K_0(t)/k$. The consumption rule therefore implies:
\[
 lp(t)(a_t^{p,\rm up})^{l-1}
 =\theta_{I_t}P_t-\theta_L\eta_t
 \leq \theta_H K_0(t)
 \ \nu\text{-a.e.}
\]
The same $K_0$ applies to every price path satisfying
$\mathcal D(p)\leq D_0$.

Let $p_{\max}(t):=\max\{\zeta,2\theta_H K_0(t)/l\}$ and
$\delta p:=\min\{p,p_{\max}\}-p$.Fix $u\in[0,1]$ and set $p_u:=p+u\,\delta p$. Then:
\[
 \frac{d}{du}\mathcal D(p_u)=
 \int \delta p(t)\{1-\E[(a_t^{p_u,\rm up})^l]\}\,dm(t).
\]
For prices $p,p'$, optimality bounds
the loss from using $a^{p',\rm up}$ at $p$ by
$\|p-p'\|_\infty(\|a^{p,\rm up}\|_l^l+\|a^{p',\rm up}\|_l^l)$. The price floor, the inequality in
Proposition~\ref{th:fixed-duality}, and Lemma~\ref{lem:power-cost-bounds}
then give strong $L^l$ continuity of the maximizer. For $m$-a.e.\ $t$ such that $\delta p(t)<0$, we have
$p_u(t)\geq p_{\max}(t)\geq 2\theta_H K_0(t)/l$. Hence, whenever
$\mathcal D(p_u)\leq D_0$, the consumption bound gives
$(a_t^{p_u,\rm up})^{l-1}\leq 1/2$ a.s., and thus
$\E[(a_t^{p_u,\rm up})^l]\leq 2^{-q}$.Fix $u\in(0,1)$ with $\mathcal D(p_u)\leq D_0$. Since $\delta p\leq0$,
only dates with $\delta p(t)<0$ contribute to the derivative. At
$m$-a.e.\ such date, the preceding bound gives
$1-\E[(a_t^{p_u,\rm up})^l]\geq 1-2^{-q}>0$. Multiplying by
$\delta p(t)<0$ reverses the inequality, so the envelope formula gives:
\[
 \frac{d}{du}\mathcal D(p_u)
 \leq (1-2^{-q})\int_{\{\delta p<0\}}\delta p(t)\,dm(t)
 \leq 0.
\]

Since $\mathcal D(p_0)=\mathcal D(p)<D_0$, continuity and the
derivative bound imply that $\mathcal D(p_u)<D_0$, for all
$u\in[0,1]$. Suppose $u_*$ is the first point at which $\mathcal D(p_{u_*})=D_0$.
Since $\mathcal D(p_0)<D_0$, the mean value theorem gives
$v\in(0,u_*)$ such that:
\[
 \left.\frac{d}{du}\mathcal D(p_u)\right|_{u=v}
 =\frac{D_0-\mathcal D(p_0)}{u_*}>0.
\]
By continuity and the choice of $u_*$, we have $\mathcal D(p_v)<D_0$; a contradiction. Thus, $\mathcal D(p_u)$ is
non-increasing on $[0,1]$, and $ \mathcal D(\min\{p,p_{\max}\})=\mathcal D(p_1)\leq\mathcal D(p)$.
Truncation therefore preserves convergence to the dual infimum
and gives the price bounds in \eqref{eq:imm-price-bounds}.

On a positive low interval, we have $w=B_jP_j^\gamma$. Differentiating and
using the promise and marginal-cost equations gives:
\begin{equation}\label{eq:imm-B-identity}
 B_j'=(r+\alpha)B_j-\alpha\frac{w_{H,e,j}}{P_j^\gamma}
       -r\theta_L^q d_{p_j}-\gamma\alpha B_j\frac{\chi_j}{P_j},
 \qquad d_{p_j}=(lp_j)^{-\gamma}.
\end{equation}
This identity can be evaluated at any positive low promise.
Since $w_{H,e,j}/w<1/k$ and $\chi_j/P_j<1/k$,
\eqref{eq:imm-A-bound} gives a common Lipschitz bound, a global
upper bound for $B_j$, and a positive lower bound on each compact
interval. On each $[0,T]$, by the Arzel\`a--Ascoli Theorem, the uniform bounds and equicontinuity of $(B_j)$
give a uniformly convergent subsequence.
The common price ceiling bounds $(p_j)$ in $L^\infty(0,T)$, so
the Banach--Alaoglu Theorem and separability of $L^1(0,T)$ give a further weak-$*$ convergent
subsequence. A diagonal choice over
$T$ gives a single subsequence with both convergences on
every finite interval. Let $p$ be the resulting price limit.
Testing weak-$*$ convergence against the discount density $re^{-rt}$
on $[0,T]$ gives:
\[
 \int_0^T p\,dm
 =\lim_{j\to\infty}\int_0^T p_j\,dm
 \leq D_0 .
\]
Since $p\geq\zeta$ a.e., monotone convergence as $T\to\infty$
yields $\int_0^\infty p\,dm\leq D_0$.
\end{proof}

Next, Lemma~\ref{lem:imm-boundary} bounds marginal costs and remaining
expenditure near zero promised utility, and Lemma~\ref{lem:imm-limit}
uses these bounds and convergence of prices in the Mackey topology to obtain the
continuation-cost identity at bounded stopping times for the optimum.

For the individual optimum at price $p_j$, let $\Gamma_j$ be the expected remaining expenditure conditional on the truthful history and discounted to the current
date, $P_j$ be the marginal cost of the truthful promise, and $\eta_j$ be the multiplier on the low type's continuation bound, with
$Z_j:=\theta_I P_j-\theta_L\eta_j$ and $Y_j$ defined by
\eqref{eq:imm-Y}.

\begin{lemma}\label{lem:imm-boundary}
Suppose $U^j$ is the truthful continuation utility for the optimum at the prices of Lemma~\ref{lem:imm-bounds}. On every $[0,T]$ there is a
deterministic $C_T$ independent of $j$ such that:
\begin{equation}\label{eq:imm-boundary-modulus}
 0\leq Z_j\leq C_T(U^j)^{1/(q+1)},\
 0\leq Y_j\leq C_T(U^j)^{k/(q+1)},\ and \
 0\leq\Gamma_j\leq C_T U^j .
\end{equation}
Furthermore, each $Y_j$ is a non-negative supermartingale.
\end{lemma}
\begin{proof}
Fix a high report and let $w_H=U^j$. The finite-state transition law gives
$\Phi_L(v)/\Phi_H(v)=k+O(v)$ as $v\downarrow0$, with $\Phi_i$
defined in Lemma~\ref{lem:imm-canonical}. Therefore, for small $d>0$, a
report-independent allocation over an interval of length $c_0d$
delivers any high promise $y>0$ with low utility at most
$(k+d)y$, for fixed $c_0>0$. Since $\Phi_H(c_0d)$ is bounded
below by a constant times $d$ and prices have a common local ceiling,
$C_H^j(t,(k+d)y,y)\leq C_T y^l d^{1-l}$, for $t\leq T$.
The supporting inequality at the optimum and homogeneity then give:
\[
 y[P_j-(k+d)\eta_j]\leq C_T y^l d^{1-l}+(l-1)\Gamma_j .
\]
By \eqref{eq:imm-Gamma}, $l\Gamma_j\leq P_j w_H$. In addition, the local bounds on
$P_j,\eta_j$ imply $0\leq P_j-k\eta_j\leq
C_T[d+(y/d)^{l-1}+w_H/y]$. Choosing $d=w_H^{1/(q+1)}$ and $y=d^q$
gives the asserted bound on $Z_j$ for small $w_H$ and hence, by local boundedness, on the
entire interval. Since $Y_j\leq(P_j-k\eta_j)^k$,
this also bounds $Y_j$. In the low state, let:
$P_j=lA_j(U^j)^{l-1}$, $Y_j=P_j^k$, and $l-1>1/(q+1)$.
When the truthful promise is zero, assigning zero consumption after
every report delivers that promise at zero cost. Set $Y=0$ on this
continuation, fix $j$, and throughout the remainder of the proof, let
$(P,\eta,U,Y,\Gamma)$ denote the processes associated with $p_j$.

In state $L$, $Y=P^k$ and $\dot P=\alpha\chi$. Therefore, between transitions,
$Y$ increases at rate $\alpha k\chi P^{k-1}$. At an
upward transition, $P$ is unchanged and $\eta$ increases from zero to
$\chi$. Thus, $Y$ declines by $k\chi P^{k-1}$. Since the transition rate
is $\alpha$, the predictable drift in state $L$ is zero. In state
$H$, differentiating $Y=(P-k\eta)P^{k-1}$ using
\eqref{eq:imm-high-adjoint}, and adding $\beta(\psi^k-Y)$ gives
the predictable drift:
\begin{equation}\label{eq:imm-Y-drift}
 -P^k\left[\alpha k(1-k)(\eta/P)^2+
      \beta\{1-k+k(\psi/P)-(\psi/P)^k\}\right]dt\leq0,
\end{equation}
where the inequality follows from $0<k<1$ and the tangent bound
$y^k\leq1-k+ky$ for $y\geq0$.

To establish the supermartingale inequality for $Y$ on all of $[0,T]$, fix $T<\infty$ and let
$\tau_n=\inf\{v\geq0:U_v<1/n\}$. Before $\tau_n$,
$\kappa U^l\leq\Gamma\leq PU/l$ gives
$P\geq l\kappa n^{1-l}>0$. In addition, the lower bound on $P$ and the upper bounds in
Lemma~\ref{lem:imm-bounds} keep the first derivatives of
$(P-k\eta)P^{k-1}$ bounded on $[0,T]$. The same lemma bounds $Y$
on both sides of each taste transition. Since the transition rates
are bounded, the compensated jump integrals stopped at $\tau_n$
are square-integrable martingales on $[0,T]$. Thus $Y$ stopped at
$\tau_n$ is a supermartingale on $[0,T]$.

For $t\leq T$, non-negativity of flow utility and the definition of
continuation utility imply:
\[
 \E\!\left[\ind_{\{\tau_n\leq t\}}U_t\right]
 \leq e^{rT}\E\!\left[\ind_{\{\tau_n\leq t\}}U_{\tau_n}\right]
 \leq e^{rT}/n .
\]
By \eqref{eq:imm-boundary-modulus}, $Y\leq C_T U^{k/(q+1)}$.
Since $k/(q+1)\in(0,1)$, Jensen's inequality gives
$Y_{t\wedge\tau_n}\to Y_t$ in $L^1$, for each $t\leq T$.

Finally, fix $0\leq s\leq t\leq T$ and $A\in\F_s$. By $L^1$ convergence at
both $s$ and $t$, the stopped supermartingale inequality implies:
\[
 \E[\ind_A Y_t]
 =\lim_{n\to\infty}\E[\ind_A Y_{t\wedge\tau_n}]
 \leq\lim_{n\to\infty}\E[\ind_A Y_{s\wedge\tau_n}]
 =\E[\ind_A Y_s].
\]
Since this holds for every $A\in\F_s$, it follows that
$\E[Y_t\mid\F_s]\leq Y_s$ a.s. As $T$ is arbitrary and $Y$ is
adapted and integrable at each date, $Y$ is a supermartingale.
\end{proof}

\begin{lemma}
\label{lem:imm-limit}
Let $B,p$ be the limits in Lemma~\ref{lem:imm-bounds}. Let
$A_\infty:=l^{-1}B^{-(l-1)}$, $d_p=(lp)^{-\gamma}$, and 
\begin{equation}\label{eq:imm-J}
 \overline d_p(t):=\int_0^\infty re^{-ru}d_p(t+u)\,du .
\end{equation}
Under \eqref{eq:imm-report}, the optimal truthful allocation $\bar{a}$
and its continuation utility $U$ satisfy the following.
\begin{enumerate}
\item Along a common subsequence, $p_j\to p$ in the Mackey topology
$\mathcal T(L^\infty(0,T),L^1(0,T))$, for every $0<T<\infty$.
There exist non-negative, adapted, right-continuous
processes $P$ and $\eta$ (that equal zero after truthful continuation
utility $U$ reaches zero) admitting representations $P(t,y)$ and
$\eta(t,y)$ that are jointly Borel measurable in the date $t$ and the
regular report path $y$. Their values at $t$ depend only on the
reported history up to and including $t$. Along the truthful path,
$(P(t,I),\eta(t,I))=(P_t,\eta_t)$ a.s., simultaneously, for all
$t\geq0$. The processes $P$ and $\eta$ satisfy:
\begin{equation}\label{eq:imm-limit-flow}
 lp(t)(\bar{a}_t)^{l-1}=\theta_{I_t}P_t-\theta_L\eta_t,
 \ \nu\text{-a.e.}
\end{equation}
In state $L$, $P=(U/B)^{l-1}$ and $\eta=0$. During a high report
with positive utility, $k\eta\leq P$ and $P$ is non-increasing,
with $P_\tau=P_{\tau-}$ at an upward transition into positive utility.

\item Let $\Gamma_t$ be the expected discounted remaining expenditure at price $p$. For bounded stopping times $\tau\leq\sigma$,
\begin{equation}\label{eq:imm-cost-stop}
 \Gamma_\tau=\E_\tau\!\left[
 \int_\tau^\sigma re^{-r(v-\tau)}p(v)(\bar{a}_v)^l\,dv
 +e^{-r(\sigma-\tau)}\Gamma_\sigma\right].
\end{equation}
The following bounds hold:
\begin{align}
 l\Gamma_t&\leq P_tU_t,
 \ P_tU_t=B(t)P_t^q \ \text{in state }L,
                                      \label{eq:imm-low-cost-limit}\\
 B'&\leq(r+\alpha)B-r\theta_L^q d_p \ \text{a.e.},
 \ B\leq\theta_H^q\overline d_p, \label{eq:imm-scale-bounds}\\
 U_t&\leq\theta_H^q\overline d_p(t)P_t^\gamma, \ and
 \ \int_0^\infty e^{-rt}A_\infty(t)\,dt<\infty .
                                      \label{eq:imm-utility-control}
\end{align}

\item The process $Y$ defined in \eqref{eq:imm-Y} is a non-negative
right-continuous supermartingale. Its a.s. limit $Y_\infty$ satisfies:
\begin{equation}\label{eq:imm-P-limit}
 P_t\longrightarrow P_\infty:=Y_\infty^{1/k},
 \ and \ \eta_t\longrightarrow0
 \ \text{a.s. as }t\to\infty .
\end{equation}
\end{enumerate}
\end{lemma}

\begin{proof}
\emph{(1) Marginal costs and prices.}
Let $a^j,U^j,P_j,\eta_j$ be the processes at price $p_j$.
By Lemma~\ref{lem:imm-dual}, $a^j\to \bar{a}$ in $L^l(\nu)$.
Applying H\"older's inequality to lifetime utility and Doob's
inequality to its conditional expectation in \eqref{eq:imm-U} gives:
\[
 \left\|\sup_{t\leq T}|U_t^j-U_t|\right\|_{L^l(\PP)}
 \leq e^{rT}(q+1)\theta_H\|a^j-\bar{a}\|_{L^l(\nu)} .
\]
After passing to a subsequence, $U^j\to U$ uniformly and
$a^j\to \bar{a}$ in $L^l(0,T)$ along a.e. truthful path, for every
finite $T$. For any finite stopping time $\tau$ and any $h\geq0$, non-negativity
of flow utility and the definition of continuation utility give:
\[
 0\leq e^{-rh}\E[U_{\tau+h}\mid\F_\tau]\leq U_\tau.
\]
Thus, on $\{U_\tau=0\}$, the nonnegative random variable $U_{\tau+h}$
has conditional expectation zero and is therefore zero a.s. Since the set of non-negative rationals is countable, we may exclude a
single null set so that $U$ is right-continuous and, whenever
$U_\tau=0$, we have $U_{\tau+q}=0$ for every nonnegative rational $q$.
On this event, fix a path with $U_\tau=0$ and any real $h\geq0$ and choose nonnegative rationals $q_n\downarrow h$. Right continuity at
$\tau+h$ gives $U_{\tau+h}=\lim_{n\to\infty}U_{\tau+q_n}=0$.
Hence, truthful continuation utility is
zero a.s.\ on $\{U_\tau=0\}$, at every date from $\tau$ onward.

During a low report, $P_j=(U^j/B_j)^{l-1}$ converges locally
uniformly because $B_j\to B$ locally uniformly and $B>0$.
Consider a high report beginning at $\tau$. On each compact
interval from entry through which $U$ remains positive, $U^j$ is
eventually bounded away from zero. Equations
\eqref{eq:imm-high-adjoint} then give:
\begin{equation}\label{eq:imm-v-integral}
 P_j(t)=e^{-\alpha(t-\tau)/k}P_j(\tau)
 +\frac{\alpha}{\theta_L}\int_\tau^t e^{-\alpha(t-v)/k}
             lp_j(v)(a_v^j)^{l-1}\,dv .
\end{equation}
If the initial taste is high, then $P_j(0)=1$. If the taste changes
from low to high at $\tau$, the marginal cost is continuous at the
transition, so $P_j(\tau)=P_j(\tau-)$. For each such path,
$(a^j)^{l-1}\to(\bar{a})^{l-1}$ in $L^1(0,T)$. The local price
ceiling allows for this substitution in the integral, after which
weak-$*$ convergence of $p_j$ gives its limit at each $t$.
The local bounds in Lemma~\ref{lem:imm-bounds} give equicontinuity,
so $P_j\to P$ uniformly on the interval. Equation
\eqref{eq:imm-high-adjoint} also bounds $\dot\eta_j$ there.
Every uniform accumulation point of $\eta_j$ satisfies
$\dot P=-\alpha\eta$ and is continuous, so it is unique.
This proves the asserted transition and monotonicity properties.

Set $P=\eta=0$ once $U$ reaches zero. These processes are adapted
and right-continuous. Next, fix $X\in\{P,\eta\}$. On the space $D_E$ of regular report paths, let
$\mathcal G_t=\sigma\bigl(y\mapsto y(v):0\leq v\leq t\bigr)$ be the
$\sigma$-algebra generated by the reported history up to and including
$t$, without adjoining subsets of null sets. For each $t\geq0$, let $y^t(v)=y(v\wedge t)$, so that $y^t$ agrees
with $y$ through $t$ and equals $y(t)$ thereafter. This filtration is
right-continuous. Indeed, if $A\in\bigcap_m\mathcal G_{t+1/m}$,
then $\ind_A(y)=\ind_A(y^t)$, since each path is constant immediately
to the right of $t$. The stopped path $y^t$ is $\mathcal G_t$-measurable.
If an event belongs to every $\mathcal G_{t+1/m}$ after completion
under the truthful law, choose $A_m\in\mathcal G_{t+1/m}$ agreeing
with it a.s. Then $\limsup_m A_m$ belongs to $\mathcal G_t$ and agrees
with the event a.s. For each
non-negative rational, $q$, choose a $\mathcal G_q$-measurable function,
$f_q$, such that $X_q=f_q(I)$ a.s. With
$q_m(t)=2^{-m}(\lfloor 2^m t\rfloor+1)$, define $X(t,y)$ as the
finite limit of $f_{q_m(t)}(y^t)$ (when it exists, and as zero otherwise).
This is jointly Borel and depends only on reports through $t$. On the
single event where $X$ is right-continuous and all rational evaluations
agree, $I$ and $I^t$ coincide through $q_m(t)$, for all sufficiently
large $m$ at each $t$. Hence, $X(t,I)=X_t$ for every $t$ on that
event.

Let $Z_j=\theta_I P_j-\theta_L\eta_j$, and define $Z$
from $P,\eta$ in the same way. The preceding convergence applies
where $U>0$. For the case where $U=0$, \eqref{eq:imm-boundary-modulus} gives
$Z_j\to0$ and $Y_j\to0$. The local deterministic bounds therefore
give, on each finite interval:
\[
 Z_j\to Z\ \text{in }L^q(dt\,d\PP),\ and \
 Y_j\to Y\ \text{in }L^1(dt\,d\PP),
\]
where $Y$ is given by \eqref{eq:imm-Y}.

Resource exhaustion and strong allocation convergence give
$\E[(a_t^j)^l]\to1$ in $L^1(0,T)$. Since
$\E[Z_j^q]=l^qp_j^q\E[(a^j)^l]$ and $p_j$ is uniformly bounded
on $[0,T]$, it follows that
$p_j^q\to l^{-q}\E[Z^q]$ in $L^1(0,T)$. Taking roots and using
the weak-$*$ limit gives $p$ as the strong $L^q(0,T)$ limit.
Passing to the limit in $Z_j=lp_j(a^j)^{l-1}$ gives
\eqref{eq:imm-limit-flow}. Finally, every weakly compact subset
of $L^1(0,T)$ is uniformly integrable. Local boundedness of the
prices and convergence in measure thus give uniform convergence
of $g\mapsto\int_0^T(p_j-p)g\,dt$ on each such set, implying the
claimed Mackey convergence.

\smallskip

\emph{(2) Expenditure and utility.}
Since $\bar a$ is resource feasible and $p\in L^1_+(m)$, Tonelli's
theorem implies:
\[
 \E\int_0^\infty p(v)(\bar a_v)^l\,dm(v)
 =\int_0^\infty p(v)\E[(\bar a_v)^l]\,dm(v)
 \leq\int_0^\infty p(v)\,dm(v)<\infty.
\]
Thus,
\[
 M_t=\E_t\!\left[\int_0^\infty p(v)(\bar a_v)^l\,dm(v)\right]
\]
is a uniformly integrable martingale, since it is the conditional
expectation of a single integrable random variable. The truthful
filtration $(\F_t)$ is complete and right-continuous, so Doob's
regularization theorem gives a version of $M$ with right-continuous
paths and left limits. Using this version, let:
\[
 \Gamma_t=e^{rt}\left(M_t-\int_0^t p(v)(\bar{a}_v)^l\,dm(v)\right).
\]
Accrued expenditure is continuous and adapted, so $\Gamma$ is a
right-continuous version of expected remaining expenditure discounted
to date $t$. For bounded stopping times $\tau\leq\sigma$, optional
sampling gives $M_\tau=\E_\tau[M_\sigma]$. Subtracting expenditure
accrued through $\tau$ and multiplying by $e^{r\tau}$ yields
\eqref{eq:imm-cost-stop}.

To bound $\Gamma$, fix $S<\infty$. By Lemma~\ref{lem:imm-bounds}, the functions
$\rho\,\operatorname{sgn}(p_j-p)\E[(a^j)^l]$ are uniformly integrable
on $[0,S]$. Mackey convergence
therefore gives $\E\int_0^S|p_j-p|(a^j)^l\,dm\to0$.
Since $(a^j)^l\to(\bar{a})^l$ in $L^1(\nu)$ and $p$ is locally
bounded, expenditure on $[0,S]$ converges in $L^1(\PP)$.
For $t\leq S$, \eqref{eq:imm-Gamma} gives:
\[
 l\E_t\int_t^S re^{-r(v-t)}p_j(v)(a_v^j)^l\,dv
 \leq l\Gamma_t^j\leq P_j(t)U_t^j .
\]
The conditional integrals converge in $L^1(\PP)$. For a.e. $t$, the right side converges in $L^1(\PP)$ to $P_tU_t$ by part~(1) on $\{U_t>0\}$ and the uniform local bounds on $\{U_t=0\}$. Letting $S\uparrow\infty$ along the
integers gives $l\Gamma_t\leq P_tU_t$ on a dense set of dates,
a.s. Right continuity extends the inequality to all dates on one
event of probability one. In state $L$, $U=BP^\gamma$, which gives
\eqref{eq:imm-low-cost-limit}.

The price floor and local price convergence give:
$d_{p_j}\to d_p$ in $L^1(0,T)$. Since $B$ is locally Lipschitz, dropping the two non-positive
terms in \eqref{eq:imm-B-identity} and passing to the limit gives the derivative inequality in
\eqref{eq:imm-scale-bounds}.
For a unit low promise, a weighted H\"older's inequality gives
$1\leq\theta_H(lA_j(t))^{1/l}\overline d_{p_j}(t)^{1/q}$, thus,
$B_j\leq\theta_H^q\overline d_{p_j}$. The discounted averages
converge locally uniformly by local $L^1$ convergence and the
common bound $d_{p_j}\leq(l\zeta)^{-\gamma}$. This proves the
second scale bound. Passing to the limit in \eqref{eq:imm-A-bound}, integrating against $e^{-rt}dt$, and using Fubini's theorem and $\int p\,dm<\infty$ gives the integrability of
$A_\infty$.

Finally, at every bounded stopping time $\tau$, a conditional H\"older's
inequality applied to \eqref{eq:imm-U} gives:
\[
 U_\tau\leq
 \theta_H(l\Gamma_\tau)^{1/l}\overline d_p(\tau)^{1/q}.
\]
Combining this bound with $l\Gamma_\tau\leq P_\tau U_\tau$ gives
\eqref{eq:imm-utility-control}.

\smallskip

\emph{(3) Long-run convergence.}
At each $t$ with $P_t>0$, \eqref{eq:imm-Y} and the right continuity
of $P$ and $\eta$ from part~(1) give $Y_s\to Y_t$, as $s\downarrow t$.
If $P_t=0$, the same conclusion follows from $0\leq Y_s\leq P_s^k$
and $Y_t=0$. Passing to a subsequence,
the local $L^1(dt\,d\PP)$ convergence in part~(1) gives
$Y_j(t)\to Y_t$ in $L^1(\PP)$ on a dense set of dates. For two
such dates $s<t$, when passing to the limit, Lemma~\ref{lem:imm-boundary} gives
$\E_sY_t\leq Y_s$. Right continuity and
the local deterministic bounds extend the inequality to every
$s<t$. Hence, $Y$ is a non-negative supermartingale and thus converges
a.s. to a finite $Y_\infty$.

Whenever $I_t=L$, we have $\eta_t=0$, hence, $P_t=Y_t^{1/k}$.
For $I_t=H$, after the first transition from $L$ to $H$, let
$\tau_{LH}(t)$ be the most recent such transition at or before $t$.
By part~(1), $P$ cannot increase between $\tau_{LH}(t)$ and $t$, and
its value at entry is at most $P_{\tau_{LH}(t)-}$. Thus,
\[
 Y_t^{1/k}\leq P_t\leq P_{\tau_{LH}(t)-}=Y_{\tau_{LH}(t)-}^{1/k}.
\]
Recurrence of both tastes implies that transitions from $L$ to $H$
occur at arbitrarily late dates a.s. Hence, the time $\tau_{LH}(t)$
of the most recent such transition tends to infinity as $t\to\infty$
along dates with $I_t=H$. On every such path for which
$Y_t\to Y_\infty$, the two bounds converge to $Y_\infty^{1/k}$.
Together with the equality when $I_t=L$, this gives
$P_t\to Y_\infty^{1/k}$ a.s. Finally,
$k\eta_t=P_t-Y_tP_t^{1-k}$ also holds at $P_t=0$. Taking limits
gives $\eta_t\to0$ a.s., which implies \eqref{eq:imm-P-limit}.
\end{proof}

The proof of Theorem~\ref{th:immiseration} uses
Lemma~\ref{lem:imm-windows} to select the dates of the deviation,
Lemma~\ref{rem:imm-version} to bound consumption along truthful paths,
and Lemma~\ref{lem:imm-zero} to compare the payoffs from misreporting
and truth-telling.

\begin{lemma}
\label{lem:imm-windows}
Let $B,A_\infty,d_p,\overline d_p$ satisfy
\eqref{eq:imm-scale-bounds}--\eqref{eq:imm-utility-control} and fix $\delta>0$. There exist $t_n\to\infty$, numbers $\mathcal H_n>0$,
and constants $C_J,c_D,T_0>0$ such that, for $u\geq t_n$ and $T\geq T_0$:
\begin{equation}\label{eq:imm-windows}
 B(u)\leq \mathcal H_n,\ \overline d_p(u)\leq C_J\mathcal H_n,
 \ and \
 \int_\delta^T re^{-ru}d_p(t_n+u)du\geq c_D\mathcal H_n.
\end{equation}
The constants are independent of $n$ and $T\geq T_0$.
\end{lemma}

\begin{proof}
Let $\mathcal H(t)=\sup_{v\geq t}B(v)$. Since $B$ is locally
absolutely continuous and bounded, we can integrate the differential
inequality in \eqref{eq:imm-scale-bounds} after multiplying by
$e^{-ru}$. The terminal term $e^{-ru}B(t+u)$ tends to zero, giving:
\[
 \theta_L^q\overline d_p(t)
 \leq B(t)+\alpha\int_0^\infty e^{-ru}B(t+u)\,du
 \leq (1+\alpha/r)\mathcal H(t).
\]
Next, let $C_J=(1+\alpha/r)/\theta_L^q$ and fix $\chi_{\rm decay}>r/(l-1)$. There are arbitrarily large $a$
such that $\mathcal H(a+\delta)\geq e^{-\chi_{\rm decay}\delta}\mathcal H(a)$. To see this note that, otherwise, iterating the reverse inequality in steps of $\delta$
and using monotonicity of $\mathcal H$ between successive steps
would give $B(t)\leq\mathcal H(t)\leq Ce^{-\chi_{\rm decay}t}$,
for all sufficiently large $t$. Since $A_\infty=l^{-1}B^{-(l-1)}$,
this would imply $\int_0^\infty e^{-rt}A_\infty(t)\,dt=\infty$,
contradicting \eqref{eq:imm-utility-control}.

Choose such dates $a_n\to\infty$ and let $\mathcal H_n=\mathcal H(a_n)$.
By the definition of the supremum, there is an $s_n\geq a_n+\delta$
with $B(s_n)\geq\mathcal H(a_n+\delta)/2$. Let $t_n=s_n-\delta$
and $c_B=e^{-\chi_{\rm decay}\delta}/2$. Then,
$B(t_n+\delta)\geq c_B\mathcal H_n$. Since $t_n\geq a_n$, every
$v\geq t_n$ satisfies $B(v)\leq\mathcal H_n$ and
$\overline d_p(v)\leq C_J\mathcal H_n$.

Finally, splitting the integral in \eqref{eq:imm-J} and using
$B(s_n)\leq\theta_H^q\overline d_p(s_n)$ gives, for $T>\delta$:
\[
 \int_\delta^T re^{-ru}d_p(t_n+u)\,du
 =e^{-r\delta}\overline d_p(s_n)-e^{-rT}\overline d_p(t_n+T)
 \geq\left(\frac{e^{-r\delta}c_B}{\theta_H^q}
                 -e^{-rT}C_J\right)\mathcal H_n.
\]
Letting $c_D=e^{-r\delta}c_B/(2\theta_H^q)$ and choosing $T_0>\delta$
so that $e^{-rT_0}C_J\leq c_D$, the integral is at least $c_D\mathcal H_n$, for every $n$ and
every $T\geq T_0$, as required by \eqref{eq:imm-windows}.
\end{proof}

\begin{lemma}\label{rem:imm-version}
There exists a globally incentive-compatible contract $\hat a$ whose
allocation under truth-telling equals $\bar{a}$ $\nu$-a.e. With probability
one, consumption under this contract satisfies:
\[
 [\hat a^I(t)]^l
 \leq \left(\frac{\theta_H}{l\zeta}
            \sup_{t-1\leq v\leq t}P_v\right)^q,
 \ \text{for every }t\geq1.
\]
Consequently, consumption converges to zero a.s.\ on
$\{\lim_{t\to\infty}P_t=0\}$.
\end{lemma}

\begin{proof}
By Lemma~\ref{lem:regular-report-comparison}, we may choose a contract $a$
implementing $\bar a$ that assigns zero on irregular histories. Set
$\hat a^R(0)=0$ and assign zero on irregular reported histories.
For each $t>0$ and each regular reported history on $[0,t]$, define:
\[
 \hat a^R(t):=\min\left\{a^R(t),\
   \liminf_{d\to\infty}d\int_{\max\{0,t-1/d\}}^t a^R(v)\,dv
   \right\}.
\]
On regular histories each integral is jointly Borel in the date and
the finite history through that date. For each admissible strategy $R$ and initial type $i$,
Lemma~\ref{lem:regular-report-comparison} gives measurability of
$(t,\omega)\mapsto\hat a^R(t,\omega)$ under the completion of the
product $\sigma$-algebra for $m\otimes\PP_i$.

Since $a^I\in L^l(\nu)$, its paths are locally integrable a.s.
The Lebesgue differentiation theorem therefore gives
$\hat a^I=a^I$ $\nu$-a.e. Truthful utility is unchanged for each
initial type because each has positive probability. Moreover,
$\hat a^R(t)\leq a^R(t)$, for every $R$ and $t$, so resource
feasibility is preserved and, for every initial type $i$ and
admissible strategy $R$,
\[
 J_i(\hat a,R)\leq J_i(a,R)\leq J_i(a,I)=J_i(\hat a,I).
\]
Thus $\hat a$ implements $\bar{a}$.

By \eqref{eq:imm-limit-flow}, the price floor, and Fubini's theorem,
there is an event of probability one on which:
\[
 a^I(v)\leq\left(\frac{\theta_H}{l\zeta}P_v\right)^{\gamma},
 \ \text{for a.e. }v\geq0.
\]
We fix any realization $\omega$ for which the displayed inequality holds
for a.e. $v\geq0$, and evaluate $a^I$ and $P$ along this
realization. For every $t\geq1$ and $d\geq1$,
the interval $[t-1/d,t]$ lies in $[t-1,t]$. Hence,
\[
 d\int_{t-1/d}^t a^I(v)\,dv
 \leq\left(\frac{\theta_H}{l\zeta}
           \sup_{t-1\leq v\leq t}P_v\right)^\gamma.
\]
Taking the lower limit and using $l\gamma=q$ gives the stated
consumption bound simultaneously for all $t\geq1$. If $P_t\to0$,
the supremum on the right tends to zero.
\end{proof}

\begin{lemma}\label{lem:imm-zero}
Suppose $\PP(P_\infty>0)>0$. Fix $\delta,\lambda>0$, and let
$t_n,\mathcal H_n,T_0,c_D$ be as in Lemma~\ref{lem:imm-windows}.
There exist $0<b_1<b_2$ and $p_E,d,C>0$ such that the following hold.
\begin{enumerate}
\item The events $E_n=\{I_{t_n}=L,\ b_1\leq P_{t_n}\leq b_2\}$
satisfy $\PP(E_n)\geq p_E$, for all sufficiently large $n$.

\item For each $T\geq T_0$, the deviation in the proof of
Theorem~\ref{th:immiseration} admits a finite cutoff $N(T)$ such
that, conditional on the entry history on $E_n$,
\[
 \PP(I_{t_n+u}=L,\ R_{t_n+u}=H\mid\F_{t_n})\geq d,
 \ \text{for every }u\in[\delta,T].
\]

\item Let $\Delta_{n,T}$ be the ex ante utility gain from this
deviation, discounted to date zero, and let
$g=\theta_L b_1^\gamma(\theta_H^\gamma-\theta_L^\gamma)$.
Then, for every $T\geq T_0$,
\[
 \liminf_{n\to\infty}
 \frac{e^{rt_n}\Delta_{n,T}}{\mathcal H_n}
 \geq p_E d g c_D-Ce^{-rT/q}.
\]
\end{enumerate}
\end{lemma}

\begin{proof}
\emph{(1) Entry histories.}
Choose $0<b_1<b_2$ so that
$E_\infty=\{b_1<P_\infty<b_2\}$ has positive probability.
For each fixed $S$, the Markov property and irreducibility give
$\PP(I_{t_n}=L\mid\F_S)\to\pi_L$ a.s. Since
$\E[\ind_{E_\infty}\mid\F_S]\to\ind_{E_\infty}$ in $L^1$
as $S\to\infty$, it follows that
$\PP(E_\infty,I_{t_n}=L)\to\pi_L\PP(E_\infty)$.
By \eqref{eq:imm-P-limit}, for $\PP$-a.e.\ $\omega\in E_\infty$
there exists $N(\omega)\in\mathbb N$ such that, for every $n\geq N(\omega)$,
$b_1\leq P_{t_n}(\omega)\leq b_2$. Hence,
$\liminf_n\PP(E_n)\geq\pi_L\PP(E_\infty)>0$.

\smallskip

\emph{(2) Report probabilities.}
On $E_n$, the true taste at $t_n$ is $L$, and truthful reporting
through $t_n$ gives $R_{t_n}=L$. Consider the reporting rule without
a cutoff, under which the agent continues to initiate false high
reports at rate $\lambda$ whenever $(I,R)=(L,L)$. By the Markov
property of the taste process and the independence of the agent's
private randomization, the pair $(I,R)$ evolves after $t_n$ as a
continuous-time Markov chain starting from $(L,L)$. Let $G^{I,R}$
denote its generator. Ordering the states as $(L,L),(L,H),(H,H)$ gives:
\[
 G^{I,R}=
 \begin{pmatrix}
  -(\lambda+\alpha) & \lambda & \alpha\\
  \beta & -(\beta+\alpha) & \alpha\\
  \beta & 0 & -\beta
 \end{pmatrix}.
\]
From $(L,L)$, a false high report leads to $(L,H)$ at rate $\lambda$,
and a change in taste leads to $(H,H)$ at rate $\alpha$. From $(L,H)$,
the agent resumes reporting low at rate $\beta$, while a change in
taste leads to $(H,H)$ at rate $\alpha$. From $(H,H)$, the taste
changes to $L$ at rate $\beta$ and the agent reports $L$. Thus, both
other states communicate with $(L,L)$, so the chain is irreducible. The probability of being in $(L,H)$
is continuous and strictly positive at every elapsed time $u>0$
and converges to its positive stationary probability. Thus, under the reporting rule without a cutoff, the probability of
a low taste and a high report is at least $2d$ at every elapsed
time $u\geq\delta$, for some $d>0$. The upward report
intensity is at most $\alpha+\lambda$, so the probability of
reaching the $N$th upward report by $T$ is at most
$(\alpha+\lambda)T/N$. Choosing $N=N(T)$ to make this at most $d$, the two reporting rules agree until that report, proving (2).

\smallskip

\emph{(3) Payoff comparison.}
Fix $T\geq T_0$ and let $N=N(T)$ be the cutoff from part~(2).
On $E_n$, let $z=P_{t_n}$. If the marginal costs are held at
$(z,0)$, the gain in flow utility from reporting $R_t$ rather
than $I_t$ is given by:
\[
 d_p(t)z^\gamma\theta_{I_t}
       \bigl(\theta_{R_t}^\gamma-\theta_{I_t}^\gamma\bigr).
\]
This gain is non-negative and is at least $g\,d_p(t)$ whenever
$(I_t,R_t)=(L,H)$. Thus, by parts~(1) and~(2), using \eqref{eq:imm-windows}, for all sufficiently large $n$, its expected
discounted integral on $E_n$, measured from $t_n$, is at least:
\[
 p_E d g\int_\delta^T re^{-ru}d_p(t_n+u)\,du
 \geq p_E d g c_D\mathcal H_n,
\].

Fix $\varepsilon>0$. The stopping rule defined below gives the stopping
time $\sigma_n(I)$ under truth-telling and $\sigma_n(R)$ under the
deviation. For each regular report path $y$, set $z(y)=P(t_n,y)$. The condition
$E_n(y)$ holds precisely when $y(t_n)=L$ and $b_1\leq z(y)\leq b_2$. On $E_n(y)$, set $\sigma_n(y)$ equal to the
infimum of the rational dates $q\in(t_n,t_n+T)$ for which
$|P(q,y)-z(y)|>\varepsilon$ or $\eta(q,y)>\varepsilon$, capped at
$t_n+T$. If no such rational date exists or $E_n(y)$ does not hold, set
$\sigma_n(y)=t_n+T$. For each $t$, the event $\{y:\sigma_n(y)<t\}$ is determined by
the reported history up to $t$. Right continuity of $(\mathcal G_t)$
therefore makes $\sigma_n$ a reported-history stopping time. Under truth-telling, right continuity
and \eqref{eq:imm-P-limit} imply
$e_n:=\PP(E_n(I),\,\sigma_n(I)<t_n+T)\to0$, for each fixed
$\varepsilon,T$. On $E_n(I)$, right continuity implies that, for every
$t\in[t_n,\sigma_n(I))$, $|P_t-P_{t_n}|\leq\varepsilon$ and
$\eta_t\leq\varepsilon$.

To apply the same rule to deviating reports, let $\PP_R$ and
$\PP_I$ be the laws of the report path through $t_n+T$ under
the deviation and truth-telling, respectively, conditional on the same entry
history in $E_n$. Both laws have downward intensity $\beta$.
The deviation raises the upward intensity from $\alpha$ to
$\alpha+\lambda$ until the $N$th upward report. Thus, at most $N$
jumps contribute a likelihood factor $1+\lambda/\alpha$, and the
exponential factor from the integrated excess intensity is at
most one. Hence:
\begin{equation}\label{eq:imm-density}
 \frac{d\PP_R}{d\PP_I}\leq K_N,\ where \
 K_N=(1+\lambda/\alpha)^N .
\end{equation}
The reports under $I$ and $R$ coincide through $t_n$, so
$z(I)=z(R)=P_{t_n}$. Integrating \eqref{eq:imm-density} over $E_n$ bounds the probability of
$\{\sigma_n(R)<t_n+T\}$ on $E_n$ by $K_Ne_n$. Fix an implementing contract whose allocation $a(t,y)$ is jointly
Borel measurable in the date $t$ and the regular reported history $y$
up to and including $t$.
Under truth-telling, $a(t,I)=\bar a_t$ $\nu$-a.e., so the consumption
identity gives:
\[
 lp(t)a(t,y)^{l-1}
 =\theta_{y(t)}P(t,y)-\theta_L\eta(t,y)
\]
at a.e. date a.s. when $y=I$. By joint Borel
measurability, the measure of the dates in $[t_n,t_n+T]$
at which this equality fails is a Borel function of $y$ and is zero
a.s.\ under truth-telling.

Likewise, define a function of $y$ by the total time in
$[t_n,\sigma_n(y))$ during which either $|P(t,y)-z(y)|$ or
$\eta(t,y)$ exceeds $\varepsilon$ on paths satisfying $E_n(y)$, and set its value to zero on all other paths. This is Borel in $y$ and vanishes a.s. under truth-telling. By \eqref{eq:imm-density}, the law of the reported history through
$t_n+T$ under the deviation (restricted to $E_n$) is absolutely
continuous with respect to its law under truth-telling. Thus,  the deviating report path $R$ satisfies a.s. on $E_n$:
\[
 lp(t)a(t,R)^{l-1}
 =\theta_{R_t}P(t,R)-\theta_L\eta(t,R)
 \ \text{for a.e. }t\in[t_n,t_n+T].
\]
For a.e. $t\in[t_n,\sigma_n(R))$, the marginal cost
$P(t,R)$ is also within $\varepsilon$ of its initial value $P(t_n,R)$,
and the multiplier $\eta(t,R)$ is at most $\varepsilon$. Thus, before the respective stopping times,
the argument in the allocation formula differs from $\theta_{y(t)}z$
by at most $(\theta_H+\theta_L)\varepsilon$ at a.e.\ date, for each
of $y\in\{I,R$\}. Since $b_1\leq z\leq b_2$ on $E_n$, both arguments
lie in a fixed compact subset of $(0,\infty)$, for all sufficiently
small $\varepsilon$. The map $y\mapsto y^\gamma$ is Lipschitz on that interval. Thus, the flow utility under either strategy differs from
its value at $(z,0)$ by at most $C\varepsilon d_p(t)$ before
stopping. The flow evaluated at $(z,0)$ is itself bounded by
$C d_p(t)$. Since $d_p$ is deterministic, omitting these flows
between an early stop and $t_n+T$ changes the expected comparison
gain by at most $C(1+K_N)e_n\overline d_p(t_n)$.

Discard the nonnegative utility under the deviation after
$\sigma_n(R)$. The remaining payoff under truth-telling is the continuation utility
$U_{\sigma_n(I)}$, valued at $\sigma_n(I)$.
In the rest of the estimate, let $\sigma_n=\sigma_n(I)$ and $\delta_n=e^{-r(\sigma_n-t_n)}$. By
\eqref{eq:imm-cost-stop}, \eqref{eq:imm-low-cost-limit}, and the
definition of $E_n$, we have:
\[
 l\E[\ind_{E_n}\delta_n\Gamma_{\sigma_n}]
 \leq l\E[\ind_{E_n}\Gamma_{t_n}]
 \leq \mathcal H_n b_2^q .
\]
As in Lemma~\ref{lem:imm-limit}, H\"older's inequality then gives:
$U_{\sigma_n}\leq\theta_H(l\Gamma_{\sigma_n})^{1/l}
\overline d_p(\sigma_n)^{1/q}$. Since
$\overline d_p(\sigma_n)\leq C_J\mathcal H_n$ and
$\E[\ind_{E_n}\delta_n]\leq e_n+e^{-rT}$, a further application of
H\"older's inequality yields:
\begin{equation}\label{eq:imm-stopped-tail}
 \E[\ind_{E_n}\delta_n U_{\sigma_n}]
 \leq C\mathcal H_n(e_n+e^{-rT})^{1/q}.
\end{equation}

Combining these estimates and using
$\overline d_p(t_n)\leq C_J\mathcal H_n$ gives:
\[
 \frac{e^{rt_n}\Delta_{n,T}}{\mathcal H_n}
 \geq p_E d g c_D
 -C\bigl[\varepsilon+(1+K_N)e_n+(e_n+e^{-rT})^{1/q}\bigr],
\]
where $C$ is independent of $n$, $T$, and $\varepsilon$.
For fixed $T$ and $\varepsilon$, $K_N$ is fixed and $e_n\to0$.
Taking the lower limit in $n$ and then letting
$\varepsilon\downarrow0$ proves part~(3).
\end{proof}

The remaining lemmas allow for any finite number of taste states and
permit an agent of any true taste to report any state.
Lemma~\ref{lem:immval-horizon} shows that the optimum on $[0,T)$
exists, that its truthful allocation is unique in $L^l(\nu)$, and
that it exhausts the endowment at a.e.\ date before $T$.
Lemma~\ref{lem:immval-menu} constructs the continuation in Theorem~\ref{th:immval} under which an agent's consumption eventually becomes permanently zero. These allocations
exhaust the endowment at every date from $T$ onward. At each decision
date, the lowest type strictly prefers to continue, while every higher
type strictly prefers the allocation that gives more consumption
initially and zero consumption from the next decision date onward.

\begin{lemma}\label{lem:immval-horizon}
For each $T>0$, the finite-horizon value $V_T$ is
attained. The optimal truthful allocation is unique up to $\nu$-null
sets and exhausts the endowment at a.e.\ date before $T$.
For $T'\geq T$, $V_T\leq V_{T'}\leq V$.
\end{lemma}

\begin{proof}
We restrict the infinite-horizon feasible set of Lemma~\ref{lem:fixed-cone}
to truthful allocations that vanish $\nu$-a.e.\ on $[T,\infty)$.
This restriction amounts to intersecting a weakly compact set with
the kernel of the bounded linear operator
$a\mapsto a\ind_{[T,\infty)}$. The resulting set is therefore weakly
compact and contains the zero allocation. Since $W$ is weakly
continuous, it attains its maximum on this set.

We will show that this maximum equals $V_T$. Extending any contract in
$\mathcal A_T$ by zero from $T$ onward preserves all reporting payoffs,
so the maximum is at least $V_T$. Conversely, let $A$ implement a
maximizing allocation and let $B$ be its restriction to $[0,T)$.
Since the truthful allocation under $A$ vanishes $\nu$-a.e.\ from
$T$ onward and $\pi_i>0$ for every $i$, each initial type receives
zero expected truthful utility from $T$ onward.

Fix an initial type $i$, an admissible reporting strategy $R$ on
$[0,T)$, and let $\widetilde R$ agree with $R$ before $T$ and report
truthfully thereafter. Non-negativity of consumption and incentive
compatibility of $A$ give:
\[
 J_i^T(B,R)\leq J_i(A,\widetilde R)
 \leq J_i(A,I)=J_i^T(B,I),
\]
where $J_i^T$ denotes expected discounted utility on $[0,T)$.
Thus, $B$ satisfies the finite-horizon incentive constraints. Since
it also inherits feasibility from $A$ and delivers the same truthful
welfare, it attains $V_T$.

To establish resource exhaustion, let $a_t$ denote the truthful
allocation under any finite-horizon optimum. As in
Proposition~\ref{prop:gen-exist}, adding
$(1-\|a_t\|_{L^l(\PP)})_+$ in utility units to the allocation on
every reported history at each $t<T$ preserves feasibility by
Minkowski's inequality and leaves every incentive inequality
unchanged. If the resource constraint were slack on a set of positive
$m$-measure, this addition would strictly raise welfare. Hence, every
optimum exhausts the endowment at a.e.\ date prior to $T$.

If two optimal truthful allocations differed on a set of positive
$\nu$-measure, their average in utility units would remain optimal
by linearity of utility and convexity of the feasible set. Strict
convexity of $x^l$ would then imply resource slack on a set of
positive $m$-measure, contradicting exhaustion. This proves uniqueness.

Finally, extending a contract by zero to any longer horizon preserves
feasibility, incentive compatibility, and welfare. Consequently,
$V_T\leq V_{T'}\leq V$, whenever $T'\geq T$.
\end{proof}

\begin{lemma}\label{lem:immval-menu}
Let $P_t=e^{Gt}$ denote the taste transition matrix over an interval
of length $t$ and let $p:=(P_D)_{11}$. There exists $D>0$ such that,
for each $\omega\in\{\pi_1,p\}$, there are two bounded, strictly
positive allocations in utility units, $b_C^\omega$ and $b_E^\omega$
on $[0,D)$, satisfying, for every $t\in[0,D)$:
\begin{equation}\label{eq:immval-clearing}
 \omega\bigl(b_C^\omega(t)\bigr)^l
 +(1-\omega)\bigl(b_E^\omega(t)\bigr)^l=1.
\end{equation}

Measure time from the first decision date, and set
$\omega_0=\pi_1$,
$\omega_k=p$, for $k\geq1$, and $M_0=1$, with
$M_{k+1}=\omega_k M_k$. At date $kD$, an agent who has chosen $C$
at every preceding decision date chooses between $C$ and $E$.
For $0\leq t<D$, either choice $j\in\{C,E\}$ gives the allocation
$M_k^{-1/l}b_j^{\omega_k}(t)$ at date $kD+t$.
Choosing $C$ allows the agent to choose again at $(k+1)D$ while
choosing $E$ gives zero consumption from $(k+1)D$ onward.

For each initial taste $i$, the maximal expected discounted utility
$u_{0,i}$ is finite and strictly positive. At each date when
the agent faces a choice, $C$ is strictly optimal in state $1$, while $E$ is strictly optimal in every other state.
\end{lemma}

\begin{proof}
For $d>0$, let $f_d:=\int_0^d P_t\theta\,dm(t)$. Since $P_t\to I_n$
as $t\downarrow0$ and $m([0,d])=1-e^{-rd}$, we have
$f_d/(1-e^{-rd})\to\theta$ componentwise. As
$0<\theta_1<\min_{i>1}\theta_i$, we can fix $\epsilon>0$ such that
$h:=f_\epsilon$ satisfies $0<h_1<\min_{i>1}h_i$. In addition, choose $\lambda$
so that:
\[
 \frac{1}{\min_{i>1}h_i}<\lambda<\frac{1}{h_1}.
\]

For each $D>\epsilon$, let $p=(P_D)_{11}$. Irreducibility of the
finite-state taste process gives $P_D\to\mathbf 1\pi$ as
$D\to\infty$, where $\mathbf 1$ is the column vector of ones.
In particular, $p\to\pi_1>0$. For $\omega\in\{\pi_1,p\}$, define:
\[
 d_\omega:=e^{-rD}\omega^{-1/l},
 \ and \ z_\omega:=\lambda d_\omega.
\]
For all sufficiently large $D$, both $d_\omega$ and $z_\omega$
belong to $(0,1)$ for both values of $\omega$. For such $D$, define:
\[
 b_\omega:=\bigl[1-\omega+\omega(1-z_\omega)^l\bigr]^{-1/l},
 \ and \
 (b_C^\omega(t),b_E^\omega(t)):=
 \begin{cases}
  \bigl(b_\omega(1-z_\omega),b_\omega\bigr),&0\leq t<\epsilon,\\
  (1,1),&\epsilon\leq t<D.
 \end{cases}
\]
These allocations are bounded and strictly positive. On $[0,\epsilon)$,
the left side of \eqref{eq:immval-clearing} equals
$b_\omega^l[\omega(1-z_\omega)^l+1-\omega]=1$. On $[\epsilon,D)$,
both allocations equal one.

To evaluate the two choices, fix an allocation $b$ on $[0,D)$
and a continuation utility vector $\xi$ at $D$. Reports between
decision dates do not affect the allocation. Integrating
\eqref{eq:inner-state} with $K=0$ and $x(D)=\xi$ gives:
\[
 x(0)=\int_0^D P_t\theta\,b(t)\,dm(t)+e^{-rD}P_D\xi.
\]
Indeed, the derivative of $e^{-rt}P_t x(t)$ is
$-re^{-rt}P_t\theta\,b(t)$ a.e. Thus the expected utilities received
during the current interval, before multiplication by $M_k^{-1/l}$,
are:
\[
 g_E^\omega=f_D+(b_\omega-1)h,
 \ and \
 g_C^\omega=g_E^\omega-b_\omega z_\omega h.
\]
Discounting the next allocation factor $M_{k+1}^{-1/l}$ to date $kD$
and dividing by the current factor $M_k^{-1/l}$, the discounted
factor for utility at the next decision date is:
\[
 e^{-rD}\frac{M_{k+1}^{-1/l}}{M_k^{-1/l}}
 =e^{-rD}\omega_k^{-1/l}=d_{\omega_k}.
\]

At each decision after the first, $\omega_k=p$. For $y\in\mathbb R^n$
define $\mathcal B_D y:=\max\{g_E^p,g_C^p+d_pP_Dy\}$ componentwise.
Since $P_D$ is a transition matrix and the maximum is $1$-Lipschitz
in the supremum norm,
$\|\mathcal B_D y-\mathcal B_D y'\|_\infty\le d_p\|y-y'\|_\infty$.
As $d_p<1$, the operator has a unique fixed point, $v_D$.

With $N$ intervals left, let $v^{(N)}$ be the maximal remaining
utility by current taste, discounted to the current decision date and
divided by $M_k^{-1/l}$. For zero intervals it is zero. At any private
history with current taste $i$, exit gives $g_{E,i}^p$ and continuation
gives $g_{C,i}^p+d_p(P_Dv^{(N)})_i$, if $N$ subsequent intervals
remain. 
Conditional on the agent’s private history, randomizing between continuation and exit yields a weighted average of their payoffs. The agent therefore attains the maximum by choosing an allocation with the higher payoff, or either allocation in case of a tie. Induction then gives
$v^{(N)}=\mathcal B_D^N0$ at every such history, where $\mathcal B_D^N0$ denotes $N$ iterations of applying $\mathcal B_D$ to the zero vector.
Letting $B_D:=\max_{j=C,E}\sup_{0\leq t<D}b_j^p(t)$, the forgone
utility under any strategy is at most
$\theta_n B_D d_p^N/(1-d_p)$. Hence, $v_D$ is the
infinite-horizon value. Repeatedly choosing a maximizer at $v_D$ attains
it, since the remaining term after $N$ decisions is bounded by
$d_p^N\|v_D\|_\infty$.

It remains to choose a single $D$ that gives the stated strict
preferences. Let $f:=\int_0^\infty P_t\theta\,dm(t)$. As
$D\to\infty$, $f_D\to f$, $d_\omega,z_\omega\to0$, and
$b_\omega\to1$ for both $\omega=\pi_1$ and $\omega=p$. Consequently,
$\mathcal B_Df\to f$, and the contraction inequality gives:
\[
 \|v_D-f\|_\infty
 \leq\frac{\|\mathcal B_Df-f\|_\infty}{1-d_p}\longrightarrow0.
\]
Stationarity and $\pi\theta=1$ give $\pi f=1$. Hence,
$P_Dv_D\to\mathbf 1$, since $P_D\to\mathbf 1\pi$ and
$\|P_D(v_D-f)\|_\infty\leq\|v_D-f\|_\infty$. The relevant weight is $\pi_1$ at the first decision date and $p$
at each subsequent decision date. In either case, the normalized gain
from choosing $C$ over $E$ in state $i$, with optimal choices
thereafter, is given by:
\[
 g_{C,i}^\omega+d_\omega(P_Dv_D)_i-g_{E,i}^\omega
 =d_\omega\bigl[(P_Dv_D)_i-\lambda b_\omega h_i\bigr].
\]
The expression in brackets converges to $1-\lambda h_i$, which is
strictly positive for $i=1$ and strictly negative for every $i>1$.
Since there are finitely many states, one sufficiently large finite
$D$ gives these signs in every state for both values of $\omega$.
Finally, $M_0=1$, so the vector of maximal utilities at the first
decision date is: 
\[
 u_0=\max\{g_E^{\pi_1},\ g_C^{\pi_1}+d_{\pi_1}P_Dv_D\}.
\]
Since $v_D$ is
finite and choosing $E$ gives strictly positive utility, $u_0$ is finite and strictly positive in every state.
\end{proof}

\begin{lemma}\label{lem:immval-recovery}
Let $(A_m)$ be a sequence of feasible contracts satisfying
\eqref{eq:ic} with $W(A_m)\to V$. Under truthful reporting, the
allocations in utility units $a^{A_m}$ converge strongly to $\bar a$
in $L^l(\nu)$, and consumption $c^{A_m}$ converges strongly to
$\bar c$ in $L^1(\nu)$. For the right-continuous truthful continuation
utilities $U^{A_m}$, we have:
\begin{equation}\label{eq:immval-promises}
 \left\|\sup_{t\geq0} e^{-rt}|U^{A_m}_t-\bar U_t|\right\|_{L^l(\PP)}
 \longrightarrow 0.
\end{equation}
\end{lemma}

\begin{proof}
Let $a_m:=a^{A_m}$ denote the allocation in utility units under
truthful reporting. By weak compactness of the feasible set, every
subsequence of $(a_m)$ has a further subsequence converging weakly
to a feasible allocation $a$. Since $W$ is weakly continuous and
$W(a_m)=W(A_m)\to V$, we have $W(a)=V$. Uniqueness in
Proposition~\ref{prop:gen-exist} implies $a=\bar a$. Thus,
$a_m\rightharpoonup\bar a$ in $L^l(\nu)$.

Feasibility gives $\|a_m\|_l\leq1$, and resource exhaustion at the
optimum gives $\|\bar a\|_l=1$. By the weak lower semicontinuity of the norm, we have:
\[
 1=\|\bar a\|_l
 \leq\liminf_{m\to\infty}\|a_m\|_l
 \leq\limsup_{m\to\infty}\|a_m\|_l\leq1.
\]
Since $L^l(\nu)$ is uniformly convex for $l>1$, weak convergence
together with convergence of the norms gives $\|a_m-\bar a\|_l\to0$.
For consumption, the inequality
$|x^l-y^l|\leq l(x+y)^{l-1}|x-y|$ for $x,y\geq0$ together with
H\"older's inequality yield:
\[
 \|c^{A_m}-\bar c\|_1
 =\|a_m^l-\bar a^l\|_1
 \leq l\,\|a_m+\bar a\|_l^{l-1}\|a_m-\bar a\|_l
 \leq l\,2^{l-1}\|a_m-\bar a\|_l\longrightarrow0.
\]

For the continuation utilities, let
$Z_m:=\theta_n\int_0^\infty|a_m(v)-\bar a_v|\,dm(v)$.
Jensen's inequality gives:
$\|Z_m\|_{L^l(\PP)}\leq\theta_n\|a_m-\bar a\|_l$.
In addition, at each fixed date $t$, the definition of truthful continuation
utility gives:
\[
 e^{-rt}|U^{A_m}_t-\bar U_t|
 \leq\E_t\!\left[\int_t^\infty
       \theta_{I_v}|a_m(v)-\bar a_v|\,dm(v)\right]
 \leq\E_t Z_m \ a.s.
\]
Using the right-continuous versions of the continuation utilities and
of the martingale $(\E_t Z_m)_{t\geq0}$, the inequality holds
simultaneously at all non-negative rational dates a.s., and hence, by right continuity, at
all dates. Finally, Doob's $L^l$ maximal inequality gives:
\[
 \left\|\sup_{t\geq0}e^{-rt}|U^{A_m}_t-\bar U_t|\right\|_{L^l(\PP)}
 \leq \frac{l}{l-1}\|Z_m\|_{L^l(\PP)}
 \leq \frac{l}{l-1}\theta_n\|a_m-\bar a\|_l
 \longrightarrow0,
\]
which proves \eqref{eq:immval-promises}.
\end{proof}

The next three lemmas build towards the finite-horizon approximation result in Theorem~\ref{th:immval}. The first approximates the optimal contract using reports at finitely many dates. The second controls resource use on any given interval. The third gives bounded contracts that satisfy the resource constraint at a.e. date, and that approach optimal welfare. Here, a bounded contract of deterministic finite duration has an allocation that is bounded on every reported history by a common constant and vanishes from a common finite date onward.

\begin{lemma}\label{lem:fh-grid}
Suppose $A$ implements the unrestricted optimum. Let $a_t:=A^I(t)$, 
$z_i(v)=(e^{Gv}\theta)_i$ be the expected taste $v$ units of time after observing state $i$, and $\Lambda:=\max_i(-g_{ii})$. We have the following.

\begin{enumerate}
\item Fix $H,L>0$ and an integer $N\geq1$. Divide $[0,H)$ into $N$
intervals of length $\Delta=H/N$, with endpoints $t_k=k\Delta$.
At the start of each interval, the agent reports a state $j_k\in E$.
There exists an allocation that assigns $x(t,j_0,\ldots,j_k)\in[0,L]$
at each $t\in[t_k,t_{k+1})$ and is zero from $H$ onward.
Every reporting strategy gives ex ante utility at most $V$. For every
$\xi>0$, truthful reporting gives ex ante utility at least $V-\xi$,
when $H$ and $L$ are sufficiently large and (given $H$ and $L$)
$\Delta$ is sufficiently small.
Under truthful reporting, the allocation is
$x_t^I=x(t,I_{t_0},\ldots,I_{t_k})$ on $[t_k,t_{k+1})$, and
$x_t^I=0$, from $H$ onward. For every $t\geq 0$, and every increasing
convex function $\Phi\geq0$ with $\Phi(0)=0$, it satisfies:
\[
 \E[\Phi(x_t^I)]\leq e^{\Lambda\Delta}\E[\Phi(a_t)].
\]

\item There is a finite $D>0$ and, for each report $j\in E$, a bounded non-negative allocation $b_j$ supported on $[0,D]$ such that, for $i,j\in E$:
\[
 \int z_i(v)\bigl(b_i(v)-b_j(v)\bigr)\,dm(v)
 =\tfrac12(\theta_i-\theta_j)^2.
\]
\end{enumerate}
\end{lemma}

\begin{proof}[\textbf{Proof}]

(1) For $t_k\leq t<t_{k+1}$, define $x(t,j_0,\ldots,j_k)$ as the
conditional mean of $\min\{a_t,L\}$, given $I_0=j_0$, no taste change
through $\Delta$, and $I_{t_{d+1}}=j_d$, for $1\leq d\leq k$. Set $x=0$
from $H$ onward. The initial taste is $j_0$ with probability $\pi_{j_0}>0$ and,
conditional on that taste, remains unchanged through $\Delta$ with
probability $e^{g_{j_0j_0}\Delta}>0$. At each subsequent grid date,
the prescribed state has positive probability conditional on the
preceding state, since every entry of $e^{G\Delta}$ is positive.
The Markov property therefore gives positive probability to the
entire conditioning event.

Any strategy for reporting at the grid dates induces a reporting strategy in $A$ as follows. The agent reports $j_0$ to $A$ throughout $[0,t_1)$. At each $t_k$
with $1\leq k<N$, after choosing the grid report $j_k$, the agent
privately draws a path of the taste process starting from $j_{k-1}$
and conditioned to be in state $j_k$ after $\Delta$ units of time.
At each $t_k+v$ with $0\leq v<\Delta$, the agent reports to $A$ the
state of that path at elapsed time $v$. From $H$ onward, the agent reports
truthfully. The rule for choosing the grid reports uses the actual private history and its
own randomization. 
Since the agent knows $j_{k-1}$ and $j_k$ at $t_k$, the entire path
can be drawn at that date using independent private randomization.
Reporting its successive states on $[t_k,t_{k+1})$ is therefore
non-anticipating and admissible.
Conditional on the actual tastes and the grid reports $j_0,\ldots,j_k$,
the agent draws the successive path segments independently, each with
its prescribed endpoints. By the Markov property, the resulting report
path on $[0,t_{k+1})$ has the law used to define $x(t,j_0,\ldots,j_k)$,
namely the law of the taste path starting at $j_0$, conditional on no
taste change through $\Delta$ and on $I_{t_{d+1}}=j_d$, for
$1\leq d\leq k$. Thus, the capped allocation up to $H$ has conditional mean $x$.
Taking expectations, the ex ante payoff under $x$ equals the payoff
from the induced strategy in $A$ when the allocation is capped at $L$
before $H$ and set to zero thereafter. Removing the cap and restoring
the non-negative allocation from $H$ onward can only raise this payoff.
By \eqref{eq:ic}, the induced strategy in $A$ yields at most the
truthful ex ante payoff $V$.

Under truthful reporting at the grid dates, conditional on the initial type $i$ and no change through
$\Delta$, the chain $(I_{t+\Delta})_{t\ge0}$ has the original law
starting from $i$. For $t_k\le t<t_{k+1}$, the Markov property makes
$I_{t+\Delta}$ conditionally independent of $a_t$, given the taste at
$t_{k+1}$ and the preceding grid observations. Thus, the expected flow
payoff under truthful reporting at the grid dates equals the mean of
$\theta_{I_{t+\Delta}}\min\{a_t,L\}$ conditional on initial taste $i$
and no change through $\Delta$.
Replacing $\theta_{I_{t+\Delta}}$ by $\theta_{I_t}$ and removing the
conditioning changes discounted utility by at most
$L(2\theta_n-\theta_1)\Lambda\Delta$. As $H,L\uparrow\infty$, the allocation
$\ind_{[0,H)}(t)\min\{a_t,L\}$ increases to $a_t$. The monotone
convergence theorem therefore impies convergence of its truthful
ex ante utility to $W(A)=V$.

Let $F_\Delta$ denote the event of no taste change through $\Delta$.
For $t<H$, applying Jensen's inequality to the definition
of $x$ and averaging over the truthful grid reports given $I_0=i$ gives:
\[
 \E_i[\Phi(x_t^I)]
 \leq \E_i[\Phi(\min\{a_t,L\})\mid F_\Delta]
 \leq e^{\Lambda\Delta}\E_i[\Phi(a_t)].
\]
The second inequality uses $\PP_i(F_\Delta)\geq e^{-\Lambda\Delta}$
and the fact that $\Phi$ is non-negative and increasing. Weighting the inequality for each initial type $i$ by $\pi_i$ and
summing over $i$ gives the bound for $t<H$. For $t\geq H$, its
left-hand side equals $\Phi(0)=0$, while its right-hand side is
non-negative.

\smallskip

(2) For bounded signed Borel $f$ of compact support, the vectors $\int e^{Gv}\theta f(v)\,dm(v)$ form a linear subspace of $\mathbb R^n$. Hence, they are closed under limits. Taking $f=\ind_{[t,t+h]}/m([t,t+h])$ and letting $h\downarrow0$ implies by continuity that this subspace contains $e^{Gt}\theta$, for each $t\ge0$. It therefore contains $\theta$ and, by irreducibility and $\pi\theta=1$, the limit $\lim_{t\to\infty}e^{Gt}\theta=\mathbf 1$. Choose bounded Borel functions $f$ and $g$, both supported on some
$[0,D]$, such that for every type $i$,
\[
 \int z_i(v)f(v)\,dm(v)=\theta_i,\ and \
 \int z_i(v)g(v)\,dm(v)=1.
\]
For each report $j$, set:
\[
 b_j(v)=\theta_j f(v)-\tfrac12\theta_j^2 g(v)
        +M\ind_{[0,D]}(v).
\]
Since $f$ and $g$ are bounded and there are finitely many reports,
a single $M\geq0$ makes every $b_j$ non-negative. Canceling the common addition in $b_i-b_j$, we obtain:
\[
 \int z_i(v)(b_i(v)-b_j(v))\,dm(v)
 =\theta_i(\theta_i-\theta_j)-\tfrac12(\theta_i^2-\theta_j^2)
 =\tfrac12(\theta_i-\theta_j)^2.
\]
\end{proof}

\begin{lemma}\label{lem:fh-local}
There is $C<\infty$ such that for every $S>0$ and $0<\eta<1$ a bounded
contract of deterministic finite duration satisfies \eqref{eq:ic},
gives welfare at least $V-\eta$, and has truthful allocation $b$ such that $\|b_t\|_{L^l(\PP)}\le1+\eta$, for $0\le t\le S$, and $ \|b_t\|_{L^l(\PP)}\le C$, for $t\ge0$.
\end{lemma}

\begin{proof}[\textbf{Proof}]
Fix $S>0$ and $0<\eta<1$. We use a price for each interval to
control expected consumption averaged over that interval. Averaging
the resulting contract over starting dates then gives the bound at
each date.

Take the grid allocation $x$ of Lemma~\ref{lem:fh-grid}(1) with
truthful welfare at least $V-\xi$, where $\xi>0$ will be chosen below.
Partition $[0,H)$ into intervals $J$ of length $h$, with $H>S+2h$
a multiple of $h$, and $h$ a multiple of $\Delta\leq1$. Let
$m_k:=m([t_k,t_{k+1}))$ and $R_\theta:=\theta_n/\theta_1$.

Each report $j_k$ at $t_k$ contributes
$\alpha(1-e^{-r\Delta})b_{j_k}(t-t_k)$ to the allocation at
$t\geq t_k$, where $\alpha>0$ and $b_j$ is given by
Lemma~\ref{lem:fh-grid}(2). These contributions make a false report
costly. If $Z$ is their expected utility under truthful reporting,
conditioning on the true taste and report at each $t_k$ implies that
any reporting strategy earns at most:
\[
 Z-\alpha c\sum_{k<N}m_k\,\PP(j_k\ne I_{t_k}),
 \ where \ c=\tfrac12\min_{i\ne j}(\theta_i-\theta_j)^2>0 .
\]
At any date $t$, the total contribution from the grid reports is
bounded by:
\[
 \alpha(1-e^{-r\Delta})\sum_{k<N:\,t_k\leq t} b_{j_k}(t-t_k)
 \leq \alpha M,\ where \ M=r(D+1)\max_j\|b_j\|_\infty .
\]
To see this, note that only reports made in $[t-D,t]$ can contribute, so at most
$D/\Delta+1$ terms are positive. The bound then follows from
$1-e^{-r\Delta}\leq r\Delta$ and $\Delta\leq1$.

A false report can also change the agent's valuation of a price
adjustment. To control resource use through $S$, we assign greater
weight to large allocations on intervals starting by $S$. On those
intervals, set $k_J(x)=R_\theta$, for $x>B$ and $k_J(x)=1$, otherwise.
On later intervals, set $k_J=1$. For each $0<d<1$, we may choose $B$
and then take $\Delta$ sufficiently small so that, for every $J$:
\[
 \int_J\E[k_J(x_t^I)(x_t^I)^l]\,dm(t)
 \leq (1+d/2)m(J).
\]
To see this, note that Lemma~\ref{lem:fh-grid}(1), together with $\Phi(y)=y^l$ and resource
feasibility imply $\E[(x_t^I)^l]\leq e^{\Lambda\Delta}$ at
$m$-a.e.\ date. With $\Phi(y)=(y-B/2)_+^l$, the same lemma gives:
\[
 \E[(x_t^I)^l\ind_{\{x_t^I>B\}}]
 \leq 2^l e^{\Lambda\Delta}\E[a_t^l\ind_{\{a_t>B/2\}}].
\]
The integral on the right tends to zero as $B\to\infty$ on each of
the finitely many intervals starting by $S$, uniformly for
$\Delta\leq1$. Thus, $B$ can be chosen independently of $H$ and $L$.

Assign a price $p_J\geq0$ to each interval. At $t=t_k+v\in J$, let
$j=j_k$ and $x=x(t,j_0,\ldots,j_k)$ and replace $x$ by:
\[
 \beta(p_J)
 =x\exp\!\left(-\frac{p_J k_J(x)x^{l-1}}{z_j(v)}\right),
\]
leaving the contributions from the grid reports unchanged. The
denominator, $z_j(v)$, in the above expression is the expected taste at $t$ if the report at
$t_k$ is truthful. Thus, under truth-telling, the marginal utility
loss at price zero is exactly $k_J(x)x^l$.
Since $\beta$ is convex in the price, its tangent at zero bounds the
loss on $J$ by $(1+d/2)m(J)p_J$.

Next, let $\mathcal L(p)$ be the maximal ex ante utility from the resulting
allocation over all reporting strategies at the grid dates.
Conditional on the private history at $t_k$, the current taste
determines the distribution of future tastes. Backward induction
therefore gives $\mathcal L(p)$ as the maximum over finitely many
deterministic rules depending on the current taste and earlier grid
reports. Truth-telling
gives the lower bound:\footnote{Recall that backward induction starts at $t_{N-1}=H-\Delta$, the last date at
which the agent chooses a report. At that date, each possible report
is evaluated by its expected remaining utility, including any
allocations paid after $H$. All allocations are zero from $H+D$
onward. Working back to $t_0=0$, the Markov property allows each
report to be evaluated given the current taste and earlier grid
reports. At each step, randomization gives a weighted average of
the payoffs from the available reports, so a deterministic report
attains the maximum. Thus, $\mathcal L(p)$ is the maximum over the
finitely many deterministic rules of this form.}
\[
 \mathcal L(p)\geq V-\xi+Z-(1+d/2)\sum_Jm(J)p_J .
\]
At zero prices, Lemma~\ref{lem:fh-grid}(1) and the bound on the
report contributions give $\mathcal L(0)\leq V+Z$. Consequently,
$\mathcal L(p)+(1+d)\sum_Jm(J)p_J$ is continuous and coercive on
$p\geq0$. Comparing its minimum at $p^*$ with its value at zero gives:
\[
 \sum_Jm(J)p_J^*\leq 2\xi/d, \ and \
 \mathcal L(p^*)\geq V+Z-K_d\xi,\ where \ K_d=2+2/d .
\]

The minimizing prices yield the required resource bounds. Each fixed
rule has a differentiable convex payoff in $p$.
The subdifferential of a finite maximum is the convex hull of the
gradients of its maximizing rules. First-order optimality conditions on $p\geq0$
therefore give a single set of weights on these rules for which the
weighted marginal utility loss on each $J$ is at most $(1+d)m(J)$.
In deriving the next two bounds, expectations and probabilities involving
$j_k$ will use these weights. Let $\beta_t=\beta(p_J^*)$ and
$q_t=z_{I_{t_k}}(v)/z_{j_k}(v)$, for $t=t_k+v\in J$. Since 
$-z_j(v)\beta'(p_J^*)=k_J(x)x^{l-1}\beta_t
\geq k_J(x)\beta_t^l$, conditioning
the price derivative on the history at $t_k$ gives:
\[
 \int_J\E[q_t k_J(x)\beta_t^l]\,dm(t)\leq(1+d)m(J).
\]
Moreover, $\beta_t\leq x$, and every rule
earns at most $V$ from $x$. The bound on the report contributions
and the lower bound on $\mathcal L(p^*)$ therefore give:
\[
 \sum_{k<N}m_k\,\PP(j_k\ne I_{t_k})\leq K_d\xi/(\alpha c).
\]

For each maximizing rule, define a direct contract by applying the
rule at $t_k$ to the reported taste $R_{t_k}$ and the states
$j_0,\ldots,j_{k-1}$ previously selected by the rule. Truth-telling
implements that rule, and any deviation induces an admissible strategy
in the grid construction. A profitable deviation for one initial type
would increase ex ante utility if used only by that type. Thus, each direct contract satisfies \eqref{eq:ic}, and by linearity so does
the weighted average of their allocations. This average
gives welfare $\mathcal L(p^*)$.

Next, average the direct allocation uniformly over starting dates
$u\in[0,\gamma]$, assigning zero and ignoring reports
before $u$. For each fixed $u$, conditional on $I_u$, the preceding
private history is independent of future tastes and can serve as
private randomization. The incentive inequality therefore holds for
each start. Progressiveness makes the shifted reports $R_{u+t_k}$
jointly measurable in $u$ and the outcome, so integration preserves
\eqref{eq:ic}. On regular histories, the shifted evaluations are
Borel. By Lemma~\ref{lem:regular-report-comparison}, assigning zero after an irregular history preserves the payoff
bound. The resulting
contract is bounded and pays zero from $H+D+\gamma$ onward. By
stationarity, its welfare is at least $e^{-r\gamma}(V-K_d\xi)$
whenever $K_d\xi<V$.

It remains to bound its truthful allocation $b_t$. For a contract starting at $u\leq t$, the elapsed time at date $t$
is $t-u$. By stationarity, the weighted average across rules of
expected consumption from the price-adjusted allocation at that date
is $\E[\beta_{t-u}^l]$. The contract averages the allocations across
rules and starting dates before raising them to the power $l$.
Jensen's inequality therefore bounds expected consumption from this
part of the contract by:
\[
 \frac{1}{\gamma}\int_0^{\min\{t,\gamma\}}\E[\beta_{t-u}^l]\,du
 =\frac{1}{\gamma}\int_{(t-\gamma)_+}^{t}\E[\beta_v^l]\,dv ,
\]
where $\beta_v=0$, for $v\geq H$. The intervals $J$ meeting this window have total
length at most $\gamma+2h$. On every $J$, we have $q_t k_J(x)\geq1/R_\theta$.
On intervals starting by $S$, the sharper bound
\[
 \beta_t^l\leq q_t k_J(x)\beta_t^l
              +B^l\ind_{\{j_k\ne I_{t_k}\}}
\]
holds because the first term covers $\beta_t^l$ whenever the report
is truthful or $x>B$. The density $re^{-rt}$ varies by a factor of
at most $e^{rh}$ on each $J$, and is at least $re^{-r(S+h)}$ on
intervals starting by $S$. Let $A_{h,\gamma}=e^{rh}(1+2h/\gamma)$. Applying the two integral bounds above
and adding the contribution $\alpha M$ by Minkowski's inequality
gives:
\[
 \|b_t\|_{L^l(\PP)}\leq
 \begin{cases}
 \displaystyle
 \left[A_{h,\gamma}(1+d)
 +\frac{e^{r(S+h)}B^lK_d\xi}{r\gamma\alpha c}\right]^{1/l}
 +\alpha M, & 0\leq t\leq S,\\[6pt]
 \big[A_{h,\gamma}R_\theta(1+d)\big]^{1/l}+\alpha M, & t>S .
 \end{cases}
\]

Now choose $\alpha,d,\gamma>0$ so that $\alpha M\leq1$, $d<1$,
$(1+d)^{1/l}+\alpha M<1+\eta$, and $e^{-r\gamma}V>V-\eta$.
Next, choose $h$ small enough so that $A_{h,\gamma}\leq2$ and the
bound through $S$ at $\xi=0$ is strictly below $1+\eta$. With $B$
thus fixed, choose $\xi>0$ small enough to meet both the welfare bound
and the bound through $S$. Lemma~\ref{lem:fh-grid}(1) then provides
$H,L$ sufficiently large and $\Delta$ sufficiently small to satisfy the
stated divisibility conditions. The bound at all later dates holds
with $C=(4R_\theta)^{1/l}+1$, independently of $S$ and $\eta$.
\end{proof}

\begin{lemma}\label{lem:fh-density}
For every $\varepsilon>0$ there is a bounded, globally
incentive-compatible, feasible contract of deterministic finite duration
with welfare at least $V-\varepsilon$. In particular, as $T\to\infty$, finite-horizon optimal welfare $V_T$
increases to $V$, the planner's optimal infinite-horizon welfare
under unrestricted reporting and a unit endowment at every date.
\end{lemma}

\begin{proof}[\textbf{Proof}]
Lemma~\ref{lem:fh-local} gives a sharp resource bound up to any
prescribed date $S$ and a common bound $C$ thereafter. To obtain a
sharp bound at every date, fix $0<\eta<1$ and construct $m_0$ contracts
from that lemma, all starting at zero. For $j=2,\ldots,m_0$, apply Lemma~\ref{lem:fh-local} with $S=S_j$, choosing $S_j$
strictly beyond the deterministic horizons of the first $j-1$ contracts. Thus, at any date $t$, at most
one contract can still assign positive consumption after its own
date $S$. If $b_t^j$ is the truthful allocation of contract $j$,
Minkowski's inequality gives:
\[
 \left\|\frac{1}{m_0}\sum_{j=1}^{m_0}b_t^j\right\|_{L^l(\PP)}
 \leq 1+\eta+\frac{C}{m_0}.
\]
By linearity of utility, the average satisfies \eqref{eq:ic} and has
welfare at least $V-\eta$. Dividing the average allocation by
$1+\eta+C/m_0$ therefore gives a feasible contract with welfare at
least $(V-\eta)/(1+\eta+C/m_0)$. It is bounded and has finite
deterministic duration because the average involves only finitely many
contracts. Given $\varepsilon>0$, first choose $\eta>0$ small enough and then
$m_0$ large enough that $(V-\eta)/(1+\eta+C/m_0)>V-\varepsilon$.
Let $H$ be a deterministic date from which the resulting contract
assigns zero on every reported history. For every $T\geq H$,
restricting the contract to $[0,T)$ preserves all reporting payoffs
and hence its incentive compatibility and welfare. Thus,
$V_T\geq V-\varepsilon$ for every $T\geq H$. Finally, Lemma~\ref{lem:immval-horizon} gives
$V_T\leq V_{T'}\leq V$ for $T'\geq T$. Thus, $V_T\uparrow V$.

\end{proof}

\begin{lemma}\label{lem:extension-levels}
Let $X_v$ denote the truthful allocation in
Lemma~\ref{lem:immval-menu} at elapsed time $v$, with initial taste
distribution $\pi$. For each $\gamma\in[0,1]$, there exists a unique
Borel function $b:[0,\infty)\to[0,1]$ such that, for every $v\geq0$:
\[
 \E[(\gamma X_v+b(v))^l]=1,\ and \ b(v)\geq1-\gamma.
 \]
Moreover, $b(v)^l\to1-\gamma^l$, as $v\to\infty$.
\end{lemma}

\begin{proof}[\textbf{Proof}]
Fix $\gamma\in[0,1]$ and let $v=kD+t$, where $k\geq0$ is an
integer and $0\leq t<D$. Under truth-telling, a fraction $M_k$ of
agents receive positive consumption at $v$. Of these, a fraction
$\omega_k$ choose to continue at $kD$, while the remainder choose
to exit. By \eqref{eq:immval-clearing}, we have:
\[
 \E[X_v^l]
 =M_k M_k^{-1}\left[
 \omega_k\bigl(b_C^{\omega_k}(t)\bigr)^l
 +(1-\omega_k)\bigl(b_E^{\omega_k}(t)\bigr)^l
 \right]=1.
\]

For each $v\geq0$, the function $x\mapsto\E[(\gamma X_v+x)^l]$
is continuous and strictly increasing on $[0,1]$. It takes value
$\gamma^l\leq1$ at zero and value at least one at one. Hence, there is
a unique $b(v)\in[0,1]$ that exhausts the endowment. Since the expectation is strictly increasing in $x$ and equals one
at $x=b(v)$, for every rational $x\in[0,1]$ we have $b(v)>x$ if and
only if $\E[(\gamma X_v+x)^l]<1$. Since the expectation is Borel in $v$
for each fixed $x$, so is $b(v)$. Applying Minkowski's inequality in $L^l(\PP)$ to the random
variable $\gamma X_v$ and the constant $b(v)$ gives:
\[
 1=\|\gamma X_v+b(v)\|_{L^l(\PP)}
 \leq\gamma\|X_v\|_{L^l(\PP)}+b(v)=\gamma+b(v).
\]
This provides the lower bound.

To establish the limit, let $S_v:=\{X_v>0\}$. Since
$\PP(S_v)=M_k$, and $X_v$ vanishes outside $S_v$, non-negativity
and Minkowski's inequality imply:
\[
 \gamma\leq\|(\gamma X_v+b(v))\ind_{S_v}\|_{L^l(\PP)}
 \leq\gamma+b(v)M_k^{1/l}.
\]
Since $k=\lfloor v/D\rfloor\to\infty$ as $v\to\infty$ and $p<1$,
the fraction $M_k=\pi_1p^{k-1}$ tends to zero. Thus, since
$b(v)\leq1$, aggregate consumption by agents in $S_v$
converges to $\gamma^l$. Every agent outside $S_v$ consumes
$b(v)^l$. Resource exhaustion then implies:
\[
 (1-M_k)b(v)^l
 =1-\E\!\left[(\gamma X_v+b(v))^l\ind_{S_v}\right]
 \longrightarrow 1-\gamma^l.
\]
Since $1-M_k\to1$, the asserted limit follows.
\end{proof}

\end{document}